\documentclass[aps,pre,onecolumn,11pt,superscriptaddress,longbibliography,nofootinbib,floatfix]{revtex4-2}
\usepackage[T1]{fontenc}
\usepackage{lmodern,microtype}
\usepackage{amsmath,amssymb,amsthm,bm}
\usepackage{graphicx,booktabs}
\usepackage{xcolor,hyperref}
\hypersetup{colorlinks=true,linkcolor=blue!45!black,citecolor=blue!45!black,
urlcolor=blue!45!black,pdftitle={Inertial reversal of Brownian transport driven by a single thermal wave},
pdfauthor={Mesfin Asfaw Taye}}
\newcommand{\kb}{k_{\mathrm B}}
\newcommand{\dd}{\mathrm d}
\newcommand{\E}{\mathbb E}
\newcommand{\ep}{\dot e_p}
\newcommand{\hd}{\dot h_d}
\newcommand{\Jir}{J_v^{\mathrm{ir}}}
\newcommand{\He}{\operatorname{He}}
\newcommand{\ii}{\mathrm i}
\newtheorem{theorem}{Theorem}
\allowdisplaybreaks[2]
\begin{document}
\title{Inertial reversal of Brownian transport driven by a single thermal wave}
\author{Mesfin Asfaw Taye}
\affiliation{Science Division, West Los Angeles College, Culver City, California, USA}
\date{November 2026}
\begin{abstract}
We study Brownian transport driven by a single traveling temperature
field on a flat mechanical landscape. The temperature dependence of
viscosity supplies the friction and mobility variations; they need no
independent drive. Within a stationary-medium Langevin model, exact
no-current conditions show why a thermal wave with fixed friction
cannot pump, whereas a temperature-dependent friction can.
An exact momentum identity relates the laboratory drift to the
friction averaged over the particle's occupation probability.
For an affine increasing mobility, this identity and the overdamped
stationary equation fix transport against the wave at every allowed
amplitude. For a general smooth decreasing viscosity, we derive the
leading current, quadratic in temperature amplitude, from explicit
Gaussian velocity and displacement correlations. At every positive
mass its low- and high-frequency signs are opposite.
At small dimensionless inertia, reversal occurs near
$\omega_{\rm rev}\sim k\sqrt{2\kb T_0/(3m)}$; a faster downstream
response exceeds the largest aligned overdamped response by about
$26.3\%$. Stationary and trajectory calculations verify finite-amplitude
reversal for an affine constitutive benchmark, and a full
water-viscosity calculation retains it. We derive kinetic heat
transfer, entropy production, entropy extraction, and mechanical output.
The entropic anomaly gives a finite leading overdamped entropy cost
whose optimum is constrained by the viscosity law. Results for an
independently adjustable phase serve only as comparison bounds,
because such a phase is not a control supplied by the thermal wave. Dimensional liquid and gas
estimates expose limits from small drift, fluid memory, thermal forces,
and solvent motion; a measurable material realization remains to be
established.
\end{abstract}

\maketitle
\raggedbottom

\section{Introduction}

A temperature wave changes both thermal fluctuations and the material
properties of the surrounding medium. In liquid water near room
temperature, viscosity decreases as temperature rises
\cite{Patek2009,IAPWS2011LiquidWater}. A hotter region therefore has
lower Stokes friction and higher particle mobility. One prescribed
thermal field can supply both variations; an independently driven
friction profile is not required. Can this single field sustain
Brownian transport around a ring with no mechanical potential or
applied force? Can inertia reverse the resulting current? What is the
thermodynamic cost of the resulting motion? These questions lie at the
heart of nonequilibrium statistical physics and of the theory of
Brownian motors and Brownian heat engines, in which thermal fluctuations
are rectified into directed motion
\cite{Buttiker1987,Reimann1996,AsfawBekele2002,AsfawBekele2004,AsfawBekele2005,AsfawBekele2007,TayeBook2026}.

We address these questions with a local, memoryless Langevin model
in a stationary medium. Temperature sets the thermal noise, and a
constitutive viscosity law sets the friction. The moving thermal
pattern is the external drive and supplies a direction even though
the mechanical landscape is flat. We derive the current, its exact
obstructions, and the heat and entropy rates within this model.
Uniform heating of the medium is a different protocol and does not
produce a directed current under the same assumptions.

The relevant precedents must be distinguished by their driving mechanisms.
State-dependent diffusion is an established source of nonequilibrium
transport \cite{Buttiker1987}, while the temperature-oscillation motor of
Reimann \emph{et al.} and the underdamped thermal ratchet of Blanter and
B\"uttiker retain a spatially periodic mechanical potential
\cite{Reimann1996,Blanter1998}.
Luchsinger's overdamped two-state mechanism uses position-dependent
mobility and a phase difference relative to the potential or switching
rates \cite{Luchsinger2000}.
The particularly close flat-potential model of Kharkongor \emph{et al.}
combines traveling friction with an applied sinusoidal force at constant
temperature \cite{Kharkongor2021}.
Inertia-induced reversals are likewise established: Lindner \emph{et al.}
study a spatially asymmetric potential driven by colored noise, and
Mateos relates reversal to deterministic dynamics in a periodically
driven ratchet potential \cite{Lindner1999,Mateos2000}.
These studies establish potential-free transport and inertial reversal
as existing mechanisms.

In our previous studies, we analytically explored Brownian heat engines
and Brownian motors that operate in sawtooth and ratchet potentials
coupled with alternating, piecewise constant, linearly decreasing,
quadratically decreasing, or exponentially decreasing temperature
profiles
\cite{AsfawBekele2002,AsfawBekele2004,AsfawBekele2005,AsfawBekele2007,AsfawEPJB2008,AsfawEPJB2013,AsfawPRE2014,TayePRE2015,TayeJSP2017,TayeEPJB2021,TayeEPJB2023,TayeExp2025,TayePRE2025a,TayePhysicaA2025,TayeHybrid2026,TayeBook2026}.
We showed that the irreversible heat flow carried by the kinetic energy
keeps such engines below the Carnot efficiency even in the quasistatic
limit \cite{AsfawEPJB2008,TayeJSP2017}, and that the temperature
dependence of the viscosity modifies the velocity and the efficiency
of the engine \cite{TayeDuki2015,DukiTaye2015}. We also studied the
barrier crossing and directed transport of coupled particles, dimers,
and flexible or short polymer chains
\cite{Asfaw2014arx,AsfawPRE2010,AsfawSung2010,AsfawShiferaw2012,TayePolymer2015,TayePolymer2023,TayePolymer2025},
the diffusion of impurities and dopants in nonuniform thermal
environments and semiconductor layers
\cite{Aragie2014,Asfaw2011EPJB,Birhanu2021,Abebe2022,TayeDopant2026},
Brownian motion on two-dimensional lattices and complex networks
\cite{TayeEPJB2023,TayeBio2023b,TayeCM2024}, and the entropy
production and entropy extraction rates of Brownian particles in
underdamped and overdamped media
\cite{TayeEntropy2015,TayePRE2016,TayePRE2020,Taye2021,TayePRE2022,TayePRE2024,TayeCM2025,TayePRE2025b,TayeMMP2026,TayeUnified2025,TayeUniversal2026}.
These studies showed that a spatially varying temperature and a
temperature-dependent friction strongly affect the direction and
magnitude of the current and the rates at which entropy is produced
and extracted.
Related statistical and stochastic methods have also been applied
to membrane adhesion, phase separation, and unbinding
\cite{Asfaw2006EPL,AsfawPhysicaA2008,Asfaw2007arx,AsfawChen2008,AsfawIJMPB2011,Asfaw2005membranes},
to the elasticity of spherical biological assemblies \cite{AsfawJPCM2011},
to vacancy diffusion in alloys \cite{Getahun2008},
to calcium signaling in cardiac cells \cite{AsfawPLoS2013,Chen2012,Shiferaw2012},
to stochastic resonance and first-passage problems in excitable systems
\cite{DukiTaye2016,DukiTaye2018,DukiTaye2018a},
to the erythrocyte sedimentation rate and blood-cell dynamics
\cite{TayeESR2019,TayeEPJE2020,TayeBio2023a},
to viral dynamics and antiviral therapy
\cite{ZhangTaye2020,ZhangTaye2021,TayeCM2023,TayeHIV2025,TayeBio2025,TayeHIVFP2026},
and to the thermodynamics of biological time and aging
\cite{TayePBTE2026,TayePBTEgauge,TayeRelPBTE,TayeAging2026,TayeBTE2026,TayeCardiac2026,TayeNeural2026,TayeIJSRP17417}.
In all of the transport models above, however, either a mechanical
potential or an external force is present. Motivated by these
insights, in the present study we remove the mechanical potential
altogether and ask whether a single traveling temperature wave, acting
through the temperature dependence of viscosity, can by itself sustain,
reverse, and pay for directed Brownian transport.

General diffusion-pump theory already supplies an overdamped no-current
criterion when the drift-to-diffusion ratio remains unchanged during
the protocol \cite{Horowitz2009,Maes2010}. Static mobility in the present
force-free model satisfies precisely this criterion; our exact momentum
argument also applies at finite mass. The question addressed here is
more specific: what changes when one thermal wave also modulates the
friction through the viscosity law, while no mechanical force acts?
An increasing mobility affine in $\theta=\kb T$ provides an exact
constitutive benchmark. We obtain an overdamped identity that fixes
its current against the wave at every allowed amplitude and nonzero
wave speed. A general smooth decreasing viscosity has the same sign
to leading quadratic order in temperature amplitude. At finite mass,
we derive that response explicitly and prove opposite low- and
high-frequency signs for every $m>0$.
Thus inertia changes the direction without an adjustable phase or a
second external modulation. The all-amplitude overdamped theorem
applies to the affine benchmark; the general viscosity statement is
a weak-modulation result.
The crossover scale, the stronger downstream response, and the associated
entropy cost quantify this distinction. The stationary and trajectory calculations separately demonstrate
finite-amplitude reversals for the exact affine constitutive law,
and full water-viscosity stationary solutions test the nonlinear law.
The contribution is this matched comparison of constitutive coupling,
current direction, inertia, and thermodynamic cost within one specified
protocol.

The central physical quantity is the friction sampled by the particle.
Its spatial mean need not equal its mean over the particle's actual
occupation probability. We derive an exact relation between their
difference and the laboratory drift. This relation connects the
no-current conditions, the overdamped sign theorem, and the inertial
reversal. Temperature changes the velocity distribution, that response
changes spatial occupation, and the overlap with the friction profile
sets the direction of transport. The identity is exact; the response
calculation determines when its overlap changes sign.

The finite-mass calculation is explicit. Starting from an equilibrium
Maxwell velocity distribution, we follow the response to a weak
temperature disturbance. Velocity and displacement are jointly Gaussian
in the reference dynamics, so elementary covariance integrals give the
current response without a moment closure. Its low- and high-frequency
signs prove reversal for every fixed positive mass at quadratic order
in the thermal amplitude. A controlled small-mass expansion then distinguishes
the frequency of reversal from the higher frequency of the limiting
downstream peak. The latter can exceed the largest aligned
overdamped response under the stated comparison.

Motion also transfers kinetic energy between regions at different
temperatures. We derive the kinetic heat current and distinguish
irreversible entropy production from entropy extraction into the local
reservoirs \cite{Sekimoto1998,Spinney2012,Taye2021}.
The known temperature-gradient entropy anomaly
\cite{Celani2012,Birrell2018} changes the entropy cost per displacement
of this pump. The viscosity law fixes the leading mobility phase
and amplitude, so the natural cost optimization differs from one
with independently adjustable profiles. We determine the constrained
optimum and show why a current reversal does not remove dissipation. The load problem then connects the same
balance equations to mechanical output and thermal conversion.

At this point, we emphasize that the present pump differs from the
Brownian heat engines of our previous work in three essential respects:
there is no ratchet potential, no applied force in the absence of a load, and no
independently adjustable phase. The only external input is the moving
temperature pattern, and the friction modulation is slaved to it by
the viscosity law of the medium. Consequently, the direction of
transport, its inertial reversal, and its entropy cost are all
determined by a single constitutive relation. This makes the model a
minimal benchmark for thermally driven transport in fluids and
clarifies which features of thermal ratchets survive when the
mechanical landscape is removed.

The remainder of this paper is organized as follows. In
Sec.~\ref{sec:model}, we present the model and derive the exact
no-current conditions. In Sec.~\ref{sec:od}, we study the overdamped
limit and prove the affine sign theorem. In Sec.~\ref{sec:inertia}, we
explore the role of inertia and derive the current-reversal theorem.
Sections~\ref{sec:thermo} and \ref{sec:cost} develop the associated
heat transfer, entropy production, entropy extraction, thermodynamic
cost, and mechanical output.
In Sec.~\ref{sec:numerics}, we compare the predictions with stationary
solutions and direct Langevin trajectories, then examine dimensional
realizations through the full water-viscosity law and dimensional
scale estimates. An imposed thermal wave can also move
the surrounding fluid or generate forces absent from the stated
particle model. The dimensional comparison therefore tests the
stationary-medium and instantaneous-drag assumptions; it distinguishes
an accessible frequency from a measurable current.
Section~\ref{sec:conclusion} summarizes the main results.

\section{Physical Model and Exact No-Current Conditions}
\label{sec:model}

\subsection{One thermal drive and its stochastic dynamics}

Let $X_t$ denote the unwrapped position of a particle of mass $m$.
Its coordinate on a ring is $x=X_t\bmod L$, where $L=2\pi/k$.
The background medium is at rest. Newton's law is
\begin{equation}
 \dd X_t=v_t\,\dd t,\qquad
 m\,\dd v_t=[F-\gamma(x,t)v_t]\,\dd t
       +\sqrt{2\kb\gamma(x,t)T(x,t)}\,\dd W_t.
 \label{eq:model}
\end{equation}
Here $W_t$ is a standard Wiener process. The drag $-\gamma v$
opposes motion relative to the medium, and the noise obeys the local
fluctuation--dissipation relation. The pump itself has $F=0$.
We introduce a constant signed force $F$ only when we examine work
against a load. On the ring this force is nonconservative.
The model contains no mechanical potential, active propulsion,
absorbing boundary, fluid advection, or additional thermophoretic force.
The prescribed temperature pattern is the external drive. Its motion
changes both the thermal fluctuations and, through viscosity, the
friction. A flat mechanical landscape does not mean an equilibrium
environment.

The imposed field is a traveling temperature wave,
\begin{equation}
 \zeta=kx-\omega t,\qquad c=\omega/k,\qquad
 T(x,t)=T_0[1+a\cos\zeta],\qquad |a|<1.
 \label{eq:temperature}
\end{equation}
For a spherical particle of radius $R$ in a Newtonian liquid, the
local Stokes approximation gives the constitutive relations
\begin{equation}
 \gamma[T(x,t)]=6\pi R\eta[T(x,t)],\qquad
 \mu(T)=\frac{1}{6\pi R\eta(T)},\qquad
 m=\frac{4\pi}{3}\rho_pR^3.
 \label{eq:stokes_realization}
\end{equation}
Here $\eta$ is the dynamic viscosity and $\rho_p$ is the particle
density. We take $R$ and $m$ as constant and assume that $\eta(T)$
is smooth and strictly positive throughout the sampled temperature
interval. For the main liquid family it decreases on that interval;
the weak-response results need only local smoothness and
$s_\eta>0$ at $T_0$. This local constitutive description requires a small Reynolds number, little temperature
variation across the particle, and a fluid response that is effectively
instantaneous on the relevant scales. Wall corrections, fluid memory,
and solvent flow require additional physics, examined in
Sec.~\ref{sec:numerics}. Equation~\eqref{eq:model} remains our
precise stochastic model even when those material approximations
need separate tests.

Let $\eta_0=\eta(T_0)$, $\gamma_0=6\pi R\eta_0$, and
$\mu_0=\gamma_0^{-1}$. The dimensionless temperature sensitivity is
\begin{equation}
 s_\eta=-T_0\left.\frac{\dd\ln\eta}{\dd T}\right|_{T_0}.
 \label{eq:viscosity_slope}
\end{equation}
The main liquid case has $s_\eta>0$. Direct Taylor expansion gives
\begin{equation}
 \frac{\gamma(T)}{\gamma_0}=1-s_\eta a\cos\zeta+O(a^2),
 \qquad
 \frac{\mu(T)}{\mu_0}=1+s_\eta a\cos\zeta+O(a^2).
 \label{eq:viscosity_linear}
\end{equation}
Thus the hot region has lower friction and higher mobility. The
mobility maximum follows the temperature maximum without an
independent phase control. A nonlinear viscosity law also generates
a mean shift and higher spatial harmonics at higher orders in $a$;
we retain the full law in the water calculations.

An exact one-field benchmark will be useful:
\begin{equation}
 \boxed{\frac{\mu(T)}{\mu_0}
 =1+s_\eta\left(\frac{T}{T_0}-1\right),\qquad
 \frac{\eta(T)}{\eta_0}
 =\left[1+s_\eta\left(\frac{T}{T_0}-1\right)\right]^{-1}.}
 \label{eq:affine_constitutive}
\end{equation}
This positive affine mobility is a constitutive model in its own
right, with $|s_\eta a|<1$ on the thermal wave. It agrees with the
linear mobility expansion of a general smooth liquid, but it is not
the full water-viscosity law. The choice $s_\eta=1$ gives
$\mu/\mu_0=T/T_0$ and $\eta/\eta_0=T_0/T$ exactly. The
direct-trajectory tests use this case.

For comparison and for a transparent separation of response terms,
we also use the auxiliary sinusoidal mobility family
\begin{equation}
 \mu(x,t)=\mu_0[1+b\cos(\zeta+\phi)],\qquad |b|<1.
 \label{eq:mobility}
\end{equation}
The affine constitutive benchmark is precisely $b=s_\eta a$ and
$\phi=0$. A general smooth decreasing viscosity has the same leading
harmonic. Other choices of $b$ and $\phi$ describe additional control
of the mobility and serve only as comparisons. In particular,
varying the temperature wave alone does not make $\phi$ adjustable.
Both $|a|\ll1$ and $|s_\eta a|\ll1$ are needed for an accurate weak
modulation approximation at a given material slope.

Useful scales are
\begin{equation}
 \theta=\kb T,\quad \theta_0=\kb T_0,\quad
 D_0=\frac{\theta_0}{\gamma_0},\quad
 \lambda=D_0k^2,\quad r=\frac{\gamma_0}{m},\quad
 \sigma^2=\frac{\theta_0}{m},\quad
 \Omega=\frac{\omega}{\lambda},\quad q=\frac{\lambda}{r}.
 \label{eq:scales}
\end{equation}
The relaxation times of velocity and spatial diffusion over $k^{-1}$
are $r^{-1}$ and $\lambda^{-1}$. Their ratio is $q$.
The phase $\zeta$ and thermal energy $\theta$ are different quantities.
At finite mass there is no It\^o--Stratonovich ambiguity in
Eq.~\eqref{eq:model}: noise acts in velocity, its coefficient is
independent of velocity, and position has finite variation.
Hereafter, whenever we plot figures, we use the dimensionless rescaled
parameters $\kb=T_0=\gamma_0=k=1$, so that lengths are measured in
units of $k^{-1}$, times in units of $\lambda^{-1}$, and velocities in
units of $D_0k$, unless dimensional units are stated explicitly.

Let $f(x,v,t)$ be the probability density, with
$\int_0^L\!\dd x\int_{-\infty}^{\infty}\!f\,\dd v=1$.
Conservation of probability gives the Kramers equation
\begin{equation}
 \partial_t f=-v\partial_x f+
 \frac1m\partial_v[(\gamma v-F)f]
 +\frac{\gamma\theta}{m^2}\partial_v^2f.
 \label{eq:kramers}
\end{equation}
We impose periodicity in position and decay in velocity. Define
\begin{equation}
 M_n=\int_{-\infty}^{\infty}v^nf\,\dd v,\qquad
 p=M_0,\quad j=M_1,\quad
 \mathcal V(t)=\int_0^Lj(x,t)\,\dd x.
 \label{eq:moments}
\end{equation}
Thus $p$ has units of inverse length, $j$ has units of inverse time,
and $\mathcal V$ is the mean laboratory velocity.
To derive the moment equations, multiply Eq.~\eqref{eq:kramers}
by $v^n$. The two velocity derivatives give
$\int v^n\partial_v(vf)\dd v=-nM_n$ and
$\int v^n\partial_v^2f\dd v=n(n-1)M_{n-2}$.
Consequently
\begin{equation}
 \partial_t M_n=-\partial_xM_{n+1}
 +\frac{nF}{m}M_{n-1}-\frac{n\gamma}{m}M_n
 +\frac{n(n-1)\gamma\theta}{m^2}M_{n-2}.
 \label{eq:hierarchy}
\end{equation}
Terms with negative indices are absent. In particular,
\begin{equation}
 \partial_t p=-\partial_xj,\qquad
 m\partial_tj=-m\partial_xM_2+Fp-\gamma j.
 \label{eq:momentbalance}
\end{equation}
The first equation is probability conservation. The second is local
momentum balance, with momentum flux $mM_2$.

\begin{figure}[tbp]
 \centering\includegraphics[width=\linewidth]{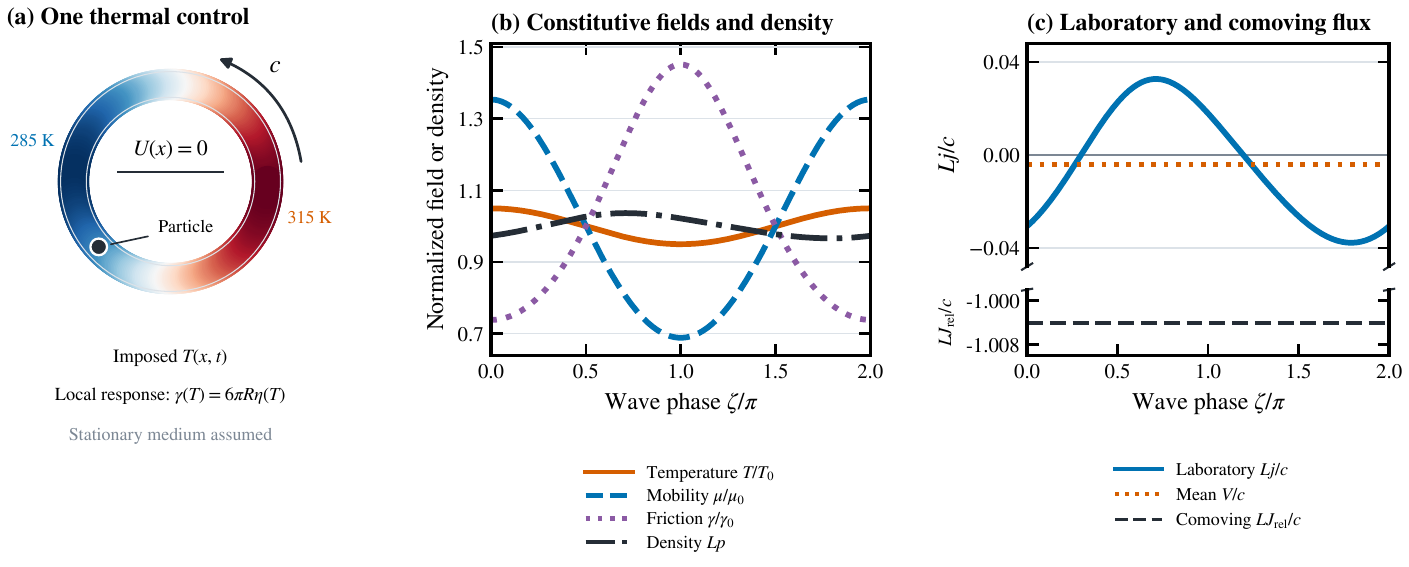}
 \caption{One imposed traveling temperature wave and constitutively determined drag.
The full IAPWS water-viscosity ratio $\gamma(T)/\gamma_0=\eta(T)/\eta(T_0)$
is evaluated at $T_0=300\,\mathrm K$, $a=0.05$ (285--315 K),
$\Omega=\omega/\lambda=1$, and $F=0$.
(a) Ring color represents the imposed field $T(x,t)$;
$\gamma(T)=6\pi R\eta(T)$ and $\mu(T)=1/\gamma(T)$ follow locally.
The arrow denotes the thermal-pattern velocity, not solvent motion.
(b) Normalized temperature, mobility, friction, and full stationary
 overdamped density.
(c) Laboratory current and its spatial mean appear above the axis break;
the constant comoving current appears below it on a different vertical scale.
They obey $j=cp+J_{\rm rel}$.
The calculation gives $V/(D_0k)=-0.004063352133$ and
$LJ_{\rm rel}/c=-1.004063352133$.
A nonzero comoving current is not a laboratory drift.
The model assumes a stationary medium and a flat mechanical landscape;
this constitutive example does not establish apparatus feasibility.}
\label{fig:waves}
\end{figure}

For traveling coefficients, we consider the normalized long-time state
$f_*(y,v)$, where $y=x-ct$. Throughout, the coefficients are smooth,
periodic, positive, and bounded away from zero. Friction confines the
velocity distribution, while velocity noise communicates with position
through $\dot X=v$. We use the resulting stationary traveling state
and finite velocity moments. Continuity then gives
$-cp'=-j'$, so
\begin{equation}
 j(y)=cp(y)+J,\qquad
 \boxed{V=\int_0^Lj(y)\,\dd y=c+LJ.}
 \label{eq:labrelative}
\end{equation}
The constant $J$ is probability flux relative to the wave.
It is not the laboratory velocity. A uniform ensemble at rest has
$V=0$ and $J=-c/L$. Figure~\ref{fig:waves} illustrates this distinction.

In Fig.~\ref{fig:waves}(a), we plot the imposed temperature field on
the ring for water at $T_0=300\,\mathrm K$ and $a=0.05$. In
Fig.~\ref{fig:waves}(b), we plot the corresponding normalized
temperature, mobility, friction, and stationary overdamped density.
The figure shows that the friction minimum coincides with the
temperature maximum, so the mobility profile is fixed by the
temperature wave and needs no independent control. The density is not
uniform: it is shifted relative to the friction profile. In
Fig.~\ref{fig:waves}(c), we plot the laboratory current $j(y)$ and the
comoving flux $J_{\rm rel}$. The figure shows that the comoving flux is
large, $LJ_{\rm rel}/c\approx-1.004$, whereas the laboratory drift is
small, $V/(D_0k)\approx-0.0041$. This indicates that a nonzero comoving
current must not be mistaken for a laboratory drift; only the small
difference $V=c+LJ$ measures directed transport.

\subsection{Exact obstructions and the friction sampled by the particle}
\label{sec:nopump}

Let us first identify three situations in which sustained transport
is impossible. These results hold before any small-mass or
weak-amplitude approximation.

\textit{Static friction.}
Suppose $\gamma(x)$ is periodic and time independent, with
$0<\gamma_{\min}\le\gamma(x)\le\gamma_{\max}$.
The temperature may have arbitrary bounded space and time dependence.
For finite initial velocity second moment,
\begin{equation}
 \boxed{\lim_{t\to\infty}\frac{\E[X_t-X_0]}{t}
 =\frac{F}{\bar\gamma},\qquad
 \bar\gamma=\frac1L\int_0^L\gamma(x)\,\dd x.}
 \label{eq:nopump}
\end{equation}
At zero force, no bounded thermal protocol can sustain current while
friction remains time independent. This statement does not forbid
pumping by the single thermal wave of Eq.~\eqref{eq:temperature}:
its constitutive friction in Eq.~\eqref{eq:stokes_realization}
varies with time. The distinction concerns the response of the medium,
not the number of independently imposed fields.

Choose $G'(x)=\gamma(x)$ on the unwrapped line and write
$G(x)=\bar\gamma x+g(x)$, where $g$ is periodic and bounded.
Since $\dd X=v\,\dd t$, the friction term in Newton's law cancels
the increment of $G$:
\begin{equation}
 \dd[mv+G(X)]
 =F\,\dd t+\sqrt{2\kb\gamma(X)T(X,t)}\,\dd W_t.
 \label{eq:martingale}
\end{equation}
The stochastic integral has zero mean. Integration therefore gives
\begin{equation}
 \bar\gamma\,\E[X_t-X_0]
 =Ft-m\E[v_t-v_0]-\E[g(X_t)-g(X_0)].
 \label{eq:finiteidentity}
\end{equation}
For completeness, the second moment obeys
\[
 \frac{\dd}{\dd t}\E[v_t^2]
 \le-\frac{\gamma_{\min}}m\E[v_t^2]
 +\frac{F^2}{m\gamma_{\min}}
 +\frac{2\gamma_{\max}\theta_{\max}}{m^2},
\]
where $\theta_{\max}$ is an upper bound on $\kb T$.
Thus $\E[v_t^2]$ remains bounded. Divide
Eq.~\eqref{eq:finiteidentity} by $t$ and let $t\to\infty$;
both endpoint terms vanish. This proves Eq.~\eqref{eq:nopump}
without a periodic-state assumption. Its overdamped specialization
is consistent with continuous-space no-pumping results
\cite{Horowitz2009,Maes2010}.

\textit{Uniform constant temperature.}
For $T=T_0$ and $F=0$,
\begin{equation}
 f_{\rm eq}(x,v)=\frac1L
 \sqrt{\frac{m}{2\pi\kb T_0}}
 \exp\!\left(-\frac{mv^2}{2\kb T_0}\right)
 \label{eq:uniformmaxwell}
\end{equation}
solves Eq.~\eqref{eq:kramers} for any prescribed friction profile.
Indeed, $\partial_v f_{\rm eq}=-mvf_{\rm eq}/(\kb T_0)$,
so drag and velocity diffusion cancel at each position and time.
This state is uniform in position and has zero current.
Under the stated positive-friction relaxation assumptions it is the
long-time state; a mobility wave alone cannot pump.
Its local heat exchange and entropy production also vanish.
The qualification ``constant'' matters: this argument does not replace
$T_0$ by an arbitrary function of time.

\textit{Spatially uniform friction.}
If $\gamma=\gamma(t)$ and $F=0$, integration of the momentum balance
around the ring gives
\begin{equation}
 m\dot{\mathcal V}(t)=-\gamma(t)\mathcal V(t),\qquad
 \mathcal V(t)=\mathcal V(0)
 \exp\!\left[-\frac1m\int_0^t\gamma(s)\,\dd s\right].
 \label{eq:uniformfriction}
\end{equation}
A positive lower bound on friction forces the mean velocity to zero,
even for nonuniform time-dependent temperature.
Spatially uniform heating with $\gamma=\gamma[T(t)]$ is included
in this obstruction: heating the whole medium supplies no preferred
direction. In the auxiliary sinusoidal family, either $a=0$ or $b=0$
prevents pumping at every mass. In the constitutive family, constant
temperature or a temperature-independent viscosity does so.
A zero first derivative $s_\eta=0$ by itself only removes the leading
quadratic response; it does not imply a constant nonlinear viscosity.
These are exact obstructions, not an exhaustive classification of
all possible temperature protocols.

Having established these results, we next ask what fixes the current
when the thermal wave also changes the local friction. Integrate the stationary momentum equation
over the ring and use Eq.~\eqref{eq:labrelative}:
\[
 F=\int_0^L\gamma j\,\dd y
   =c\int_0^L\gamma p\,\dd y+JL\bar\gamma.
\]
Elimination of $J=(V-c)/L$ gives the central identity
\begin{equation}
 \boxed{V=\frac{F}{\bar\gamma}
 +c\left(1-\frac{\langle\gamma\rangle_p}{\bar\gamma}\right),
 \qquad
 \langle\gamma\rangle_p=\int_0^L\gamma(y)p(y)\,\dd y.}
 \label{eq:travelidentity}
\end{equation}
It is exact for any mass and amplitude in a traveling stationary state.
The two friction averages differ: $\bar\gamma$ samples position
uniformly, whereas $\langle\gamma\rangle_p$ samples it as the particle
actually does. Equivalently,
\begin{equation}
 \langle\gamma\rangle_p-\bar\gamma
 =\int_0^L[\gamma(y)-\bar\gamma]
                 [p(y)-L^{-1}]\,\dd y.
 \label{eq:occupation_overlap}
\end{equation}
At $F=0$ and $c>0$, positive overlap means upstream current and
negative overlap means downstream current. This sign criterion is
proved by momentum conservation. A description in terms of residence
in high- or low-friction regions is its physical interpretation.
The identity does not itself predict the density. We must solve its
response to the temperature wave. Preferential occupation of cold
regions alone is not a current proof: a static thermal pattern can
also produce that occupation while $V=0$. The next two sections show how that
response changes when inertia is retained.

In this section, we introduce a Brownian particle that moves on a
flat ring in a medium whose temperature and viscosity are modulated
by a single traveling wave. We derive the Kramers equation, its moment
hierarchy, and the exact relation between the laboratory drift and the
friction sampled by the particle. We also identify the conditions under
which no sustained current can arise.

\section{Directed Transport in the Overdamped Limit}
\label{sec:od}

\subsection{From momentum relaxation to an exact current direction}

When velocity relaxes rapidly, its leading local variance is
$\theta/m$. After the initial velocity transient,
$M_2=\theta p/m+o(m^{-1})$. At fixed smooth environmental profiles,
the leading momentum balance is therefore
$\gamma j=Fp-\partial_x(\theta p)$, or
\begin{equation}
 \boxed{j=\mu[Fp-\partial_x(\theta p)],\qquad D=\mu\theta.}
 \label{eq:odflux}
\end{equation}
This is the regular $m\to0$ limit. In particular, the driving frequency
must remain slow relative to velocity relaxation, $\omega/r\ll1$,
and $\lambda/r\ll1$.
The corresponding It\^o position equation is
\cite{Sancho1982,Hottovy2015}
\begin{equation}
 \dd X=[F\mu+\theta\partial_x\mu]\,\dd t
       +\sqrt{2\theta\mu}\,\dd W_t.
 \label{eq:odito}
\end{equation}
Indeed, its current is
$(F\mu+\theta\mu')p-\partial_x(\theta\mu p)$,
which reduces to Eq.~\eqref{eq:odflux}.
The temperature derivative is essential. The drift and noise cannot
be chosen independently after the finite-mass equation has been fixed.
For $\mu=\mu(T)$, the drift $\theta(\dd\mu/\dd T)T_x$ is
fixed by momentum elimination. It is not a separately applied force.

At zero load, the ratio of It\^o drift to diffusivity is
$\theta\mu'/(\theta\mu)=\partial_x\ln\mu$.
When mobility is static, this ratio remains unchanged during a thermal
protocol. The overdamped no-current result then falls under the
general diffusion-pump criterion of
Refs.~\cite{Horowitz2009,Maes2010}. Equation~\eqref{eq:nopump}
also establishes that obstruction at finite mass.

For a traveling state, put $h(y)=\theta(y)p(y)$.
The relation $j=cp+J$ reduces the stationary problem to one first-order
equation,
\begin{equation}
 h'-\Psi'h=-J\gamma,\qquad
 \Psi(y)=\int_0^y\frac{F-c\gamma(u)}{\theta(u)}\,\dd u.
 \label{eq:stationaryode}
\end{equation}
Write $\mathcal A=\Psi(L)$ and extend
$\Psi(y+L)=\Psi(y)+\mathcal A$.
Multiplication by $e^{-\Psi}$ and integration over one period give
\[
 h(y)e^{-\Psi(y)}(e^{-\mathcal A}-1)
 =-J\int_y^{y+L}\gamma(z)e^{-\Psi(z)}\,\dd z.
\]
Define the positive function and its normalization,
\begin{equation}
 R(y)=\frac{e^{\Psi(y)}}{\theta(y)}
          \int_y^{y+L}\gamma(z)e^{-\Psi(z)}\,\dd z,
 \qquad \mathcal N=\int_0^L R(y)\,\dd y.
 \label{eq:quadraturenorm}
\end{equation}
Periodicity and $\int p\,\dd y=1$ then determine
\begin{equation}
 \boxed{p(y)=\frac{R(y)}{\mathcal N},\qquad
 J=\frac{1-e^{-\mathcal A}}{\mathcal N},\qquad
 V(F)=c+L\frac{1-e^{-\mathcal A}}{\mathcal N}.}
 \label{eq:quadrature}
\end{equation}
This exact overdamped solution holds at arbitrary allowed amplitudes
and load, for general smooth positive periodic profiles. In particular,
it applies directly to the full constitutive friction $\gamma[T(y)]$;
no sinusoidal approximation to the mobility is needed.
It remains regular at $\mathcal A=0$, where $J=0$.

At zero force, $\mathcal A=-c\int_0^L\gamma/\theta\,\dd y$.
Thus $J$ has the sign opposite to $c$. Because $V=c+LJ$, this
does not yet determine the laboratory current. Aligned profiles allow
a stronger statement.

\begin{theorem}[Fixed direction for affine constitutive mobility]
\label{thm:sign}
Let $F=0$, $c\ne0$, and let $\theta(y)>0$ be nonconstant.
If $\mu(y)=\alpha+\beta\theta(y)>0$, then
\begin{equation}
 \boxed{JV=\beta\int_0^L D(y)[h'(y)]^2\,\dd y,
 \qquad \operatorname{sgn}V=-\operatorname{sgn}(c\beta).}
 \label{eq:signidentity}
\end{equation}
For Eqs.~\eqref{eq:temperature} and \eqref{eq:mobility} at $\phi=0$
with $a,b\ne0$, $\beta=\mu_0b/(\theta_0a)$, so
\begin{equation}
 \boxed{\operatorname{sgn}V=-\operatorname{sgn}(cab).}
 \label{eq:signsinus}
\end{equation}
\end{theorem}

\begin{proof}
The spatial integral of the current is
\[
 V=-\int_0^L\mu h'\,\dd y
   =\int_0^L\mu'h\,\dd y
   =\beta\int_0^L\theta'h\,\dd y.
\]
Next multiply $J=-\mu h'-cp$ by $\theta h'$ and integrate:
\[
 J\int_0^L\theta h'\,\dd y
 =-\int_0^LD(h')^2\,\dd y-c\int_0^Lhh'\,\dd y.
\]
The last integral vanishes by periodicity, and
$\int\theta h'=-\int\theta'h$. This proves the identity.
Its squared-gradient integral is strictly positive. Otherwise
$h'\equiv0$, whence $p=-J/c$ is constant and $\theta=h/p$ is
constant, contrary to the assumption. Since
$\operatorname{sgn}J=-\operatorname{sgn}c$, the sign of $V$ follows.
\end{proof}

For the single-wave benchmark in Eq.~\eqref{eq:affine_constitutive},
$\beta=\mu_0s_\eta/\theta_0>0$. Its current is strictly upstream at
every allowed nonzero amplitude and wave speed. A frequency sweep
cannot reverse it in the overdamped model. In terms of
Eq.~\eqref{eq:travelidentity}, the stationary occupation always
samples friction above its spatial mean when $c>0$.
The phase-opposed auxiliary profile instead has $\beta<0$ and moves
with the wave. A general nonlinear viscosity law need not have affine
mobility. The quadrature remains exact for that law, but this
all-amplitude sign proof cannot be transferred without its hypothesis.
We next establish the common weak-modulation sign directly.

\subsection{The quadratic current generated by one thermal wave}

For the response calculation, first keep the two amplitudes in the
auxiliary family visible: set $a=\varepsilon a_1$ and
$b=\varepsilon b_1$, where $a_1,b_1$ are fixed. The single-wave
family has $b_1=s_\eta a_1$ and $\phi=0$. This bookkeeping
separates the thermal disturbance from its effect on friction.
At first order, $p=L^{-1}+p_1+O(\varepsilon^2)$ and
\begin{equation}
 \partial_t p_1=D_0\partial_x^2p_1
       +\frac{aD_0}{L}\partial_x^2\cos\zeta.
 \label{eq:firstorderdensity}
\end{equation}
There is no first-order mobility source: uniform temperature and
uniform density give zero flux for every mobility profile.
Write $p_1=L^{-1}\operatorname{Re}(A_1e^{\ii\zeta})$.
The complex amplitude obeys
$(-\ii\omega+\lambda)A_1=-a\lambda$, so
\begin{equation}
 p(y)=\frac1L\left[1-a\operatorname{Re}\left(
          \frac{\lambda e^{\ii ky}}{\lambda-\ii\omega}\right)\right]
          +O(\varepsilon^2).
 \label{eq:weakdensity}
\end{equation}
Its part in phase with temperature is negative. At low frequency
the particle spends more time in the colder region; at finite
frequency the density also has a phase lag. Substitution into
Eq.~\eqref{eq:odflux} gives
\begin{equation}
 j_1=-\frac{aD_0k}{L}
       \operatorname{Re}\left(\frac{\Omega e^{\ii\zeta}}
                                   {1-\ii\Omega}\right).
 \label{eq:weaklocalcurrent}
\end{equation}
The spatial average of this first-order current is zero.

We can obtain the mean second-order current directly from the exact
friction identity. Expand
$\gamma=\gamma_0[1-b\cos(ky+\phi)+b^2\cos^2(ky+\phi)]+O(\varepsilon^3)$.
The $b^2$ term contributes equally to $\langle\gamma\rangle_p$
and $\bar\gamma$. The product of the first-order friction modulation and the first-order
density distinguishes the two averages at order $ab$.
For complex $A,B$, elementary sine and cosine averages give
\[
 \frac1{2\pi}\int_0^{2\pi}
 \operatorname{Re}(Ae^{\ii\zeta})
 \operatorname{Re}(Be^{\ii\zeta})\,\dd\zeta
 =\frac12\operatorname{Re}(AB^*).
\]
It follows that
\[
 \langle\gamma\rangle_p-\bar\gamma
 =\frac{\gamma_0ab\lambda}{2}
   \operatorname{Re}\frac{e^{-\ii\phi}}{\lambda-\ii\omega}
   +O(\varepsilon^3).
\]
Insert this expression into Eq.~\eqref{eq:travelidentity} to obtain
\begin{equation}
 \boxed{V_{ab}^{\rm od}=
 -\frac{abD_0k}{2}
 \frac{\lambda\omega\cos\phi+\omega^2\sin\phi}
      {\lambda^2+\omega^2}.}
 \label{eq:weakcurrent}
\end{equation}
The subscript denotes the mixed second-order term, not a formula
exact at arbitrary amplitudes. The stationary quadrature is analytic
near $(a,b)=(0,0)$. A half-period translation maps $(a,b)$ to
$(-a,-b)$ and leaves the velocity unchanged. Odd total orders
therefore vanish, and along a fixed amplitude ratio
$V=V_{ab}^{\rm od}+O(\varepsilon^4)$.
Spatial reflection gives $V(-\omega,-\phi)=-V(\omega,\phi)$.

Let us now impose the viscosity law. More generally than the
sinusoidal benchmark, write
$\gamma/\gamma_0=1-s_\eta a\cos(ky)+a^2g_2(y)+o(a^2)$.
The quadratic term contributes
$\gamma_0a^2L^{-1}\int g_2\dd y$ to both friction averages.
These contributions cancel; normalization also removes the second-order
density term multiplied by constant $\gamma_0$.
Only the product of the linear friction and linear density responses
remains. Thus every smooth viscosity law with $s_\eta>0$ has
\begin{equation}
 \boxed{V_{(2)}^{\rm od}
 =-\frac{s_\eta a^2D_0k}{2}
       \frac{\Omega}{1+\Omega^2},\qquad
 V^{\rm od}=V_{(2)}^{\rm od}+o(a^2).}
 \label{eq:singlewave_od}
\end{equation}
The current is quadratic in the imposed temperature amplitude and
opposes a positive thermal wave. Inertia is unnecessary for its
existence. Both a static pattern ($\omega=0$) and uniform temperature
($a=0$) remove this drift. At fixed material slope, the largest leading
upstream magnitude is $s_\eta a^2D_0k/4$ at $\Omega=1$.

For the auxiliary family, the corresponding aligned magnitude is
$|ab|D_0k/4$. A negative constitutive slope gives the opposite phase
$\phi=\pi$. Any other first-harmonic phase requires additional
mobility control: an instantaneous single-valued $\mu(T)$ produces
cosine harmonics of the cosine temperature field, with no quadrature
component.
With independently adjustable phase at fixed $\Omega>0$, the
comparison optimum has
$\phi=\arctan\Omega\pmod\pi$, with magnitude
$|ab|D_0k\Omega/[2\sqrt{1+\Omega^2}]$.
A response zero instead satisfies $\tan\phi=-1/\Omega$;
finite amplitudes can shift it.
For example, $a=b=0.2$, $\phi=0$, and $D_0=k=\omega=1$
give $V_{ab}^{\rm od}=-0.01000$, while the exact stationary
solution gives $V=-0.00983371873$.
Figure~\ref{fig:od} compares both descriptions.
The associated effective diffusion is given in
Appendix~\ref{sec:diffusion}; it is not needed for the current-sign proof.

In Fig.~\ref{fig:od}(a), we plot the mean drift $V$ as a function of
the driving frequency $\omega/\lambda$ for aligned ($\phi=0$) and
opposite-phase ($\phi=\pi$) mobility waves. The figure shows that the
aligned wave, which is the exact constitutive benchmark with
$s_\eta=5/6$, moves the particle against the thermal wave at every
frequency, whereas the opposite-phase wave moves it with the wave.
In both cases the drift magnitude is largest near $\Omega=1$ and
decreases for slow and fast waves. In Fig.~\ref{fig:od}(b), we plot the
drift as a function of the relative phase $\phi$ for $\omega/\lambda=1$
and $5$. The figure shows that the sign of the current follows the
phase and that the leading mixed $ab$ expression (dashed curves)
closely follows the full stationary result (solid curves) even at
$a=0.6$ and $b=0.5$. This indicates that, in the overdamped limit, the
direction of transport is set by the phase relation between mobility
and temperature. Because the viscosity law fixes $\phi=0$ for
$s_\eta>0$, the single thermal wave pumps the particle upstream in this
limit.

In this section, we explore the overdamped limit. We show that, for an
increasing affine mobility, the particle moves against the thermal
wave at every allowed amplitude, and that every smooth decreasing
viscosity gives the same leading quadratic current,
Eq.~\eqref{eq:singlewave_od}. Inertia is not required for the
existence of the current.

\begin{figure}[tbp]
 \centering\includegraphics[width=\linewidth]{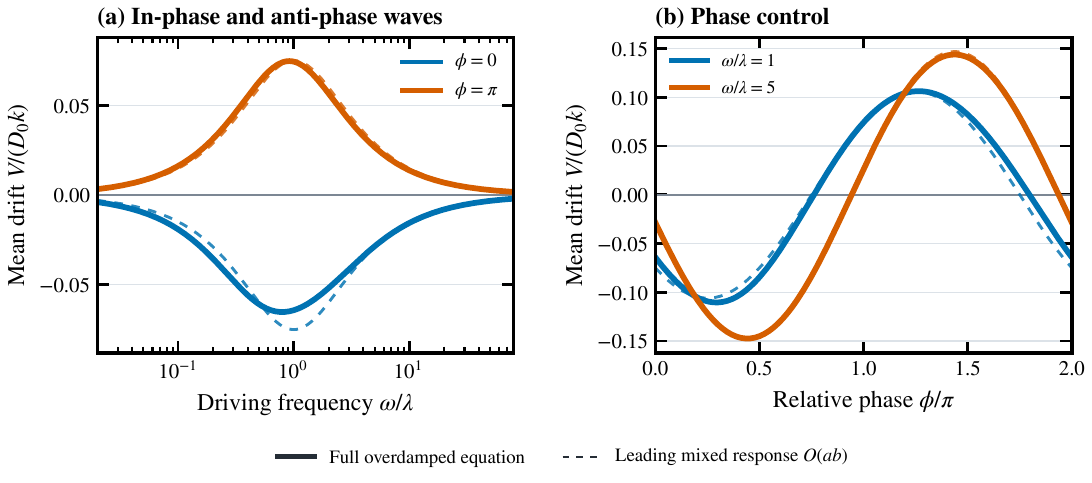}
 \caption{Overdamped transport from the full stationary equation.
 Aligned and opposite-phase waves have opposite current signs,
 consistent with Theorem~\ref{thm:sign}.
 The aligned case is the exact constitutive benchmark
 in Eq.~\eqref{eq:affine_constitutive} with $s_\eta=5/6$.
 Phase variation belongs to the auxiliary comparison family and is
 not a control supplied by the single thermal wave.
 Solid curves solve the full stationary equation at $a=0.6$ and $b=0.5$;
 dashed curves show the leading mixed $ab$ expression at those amplitudes.
 Numerical units are $\kb=T_0=\gamma_0=k=1$.}
 \label{fig:od}
\end{figure}

\section{Inertia-Induced Current Reversal and Transport Enhancement}
\label{sec:inertia}

The single thermal wave has an upstream overdamped current for
increasing affine mobility, and the same leading direction for any
smooth decreasing viscosity. Let us now examine whether velocity
persistence can reverse it. We keep $m>0$ and $F=0$ and calculate
the first nonzero current, quadratic in the thermal amplitude.
The auxiliary family keeps thermal and friction contributions visible
during the derivation; its restriction $b=s_\eta a$, $\phi=0$ gives
the physical response. The quantity that changes sign is the overlap
of the density response with the friction profile.

\subsection{From a thermal disturbance to the mean current}

At uniform temperature ($a=0$), the constitutive friction is
$\gamma_0$ and the reference state is spatially uniform. In the
auxiliary notation this is $a=b=0$. The velocity has the Maxwell
distribution
\[
 M(v)=\frac{1}{\sqrt{2\pi\sigma^2}}
       \exp\!\left(-\frac{v^2}{2\sigma^2}\right),
 \qquad \sigma^2=\frac{\theta_0}{m}.
\]
Thus $M(v)/L$ is the reference joint density. The relaxation rate is
$r=\gamma_0/m$, and $D_0=\sigma^2/r$. These relations imply
$\lambda=k^2\sigma^2/r$. They will convert the velocity calculation
into the diffusion and wave scales used in Sec.~\ref{sec:od}.

Let $a=\varepsilon a_1$ and $b=\varepsilon b_1$. We first calculate
the linear response of the stationary density. A mobility perturbation
alone has no linear source. Indeed, to first order,
$\gamma/\gamma_0=1-b\cos(\zeta+\phi)$, and its change in the
Kramers equation multiplies
\[
 r\frac{\dd}{\dd v}(vM)+r\sigma^2 M''=0.
\]
The identity follows directly from $M'=-vM/\sigma^2$. At constant
temperature, a change of friction and noise strength still balances
in the same Maxwell distribution. This cancellation also holds when
both changes are induced by $T$. In that case
$\gamma/\gamma_0=1-s_\eta a\cos\zeta+O(a^2)$ and
$\gamma T/(\gamma_0T_0)=1+(1-s_\eta)a\cos\zeta+O(a^2)$.
If $s_\eta>1$, the force-noise intensity decreases in the hotter
region, but friction also decreases; their ratio still gives the
larger local Maxwell variance $\kb T/m$. The combined first-order
action of drag and velocity diffusion is explicitly
\[
 ra\cos\zeta\left[-s_\eta(vM)'
                 +(1-s_\eta)\sigma^2M''\right]
 =ra\cos\zeta\,\sigma^2M'',
\]
where $(vM)'=-\sigma^2M''$ was used in the last step.
Thus the first-order distribution is driven by the thermal source
alone, even though friction is temperature dependent. The source
per unit thermal amplitude is
\[
 r\sigma^2 M''
 =r\left(\frac{v^2}{\sigma^2}-1\right)M.
\]
The integral of this source over velocity is zero. It changes the
velocity distribution without creating or removing particles: the
factor $v^2/\sigma^2-1$ transfers statistical weight from slower to
faster velocities when the local temperature increases.

We can therefore write the first-order stationary response as
\begin{equation}
 f(x,v,t)=\frac1L\left\{M(v)+
 a\,\operatorname{Re}\!\left[\widehat f(v)e^{\ii\zeta}\right]\right\}
 +O(\varepsilon^2).
 \label{eq:fresponse}
\end{equation}
Here $\widehat f(v)$ is a complex amplitude: its real and imaginary
parts describe the response in phase and in quadrature with the
temperature wave. Substitution into Eq.~\eqref{eq:kramers} gives
\begin{equation}
 (\ii kv-\ii\omega)\widehat f
 -r\frac{\dd}{\dd v}(v\widehat f)
 -r\sigma^2\frac{\dd^2\widehat f}{\dd v^2}
 =r\sigma^2M''.
 \label{eq:resolvent}
\end{equation}
This is an ordinary differential equation in velocity. The first term
contains spatial advection and the frequency of the imposed wave;
the next two terms describe velocity relaxation and thermal spreading.

Define the density and velocity amplitudes by
\[
 Q=\int_{-\infty}^{\infty}\widehat f(v)\,\dd v,
 \qquad
 H=\int_{-\infty}^{\infty}v\widehat f(v)\,\dd v.
\]
Then $p=L^{-1}[1+a\operatorname{Re}(Qe^{\ii\zeta})]
+O(\varepsilon^2)$, while the first-order local current is
$aL^{-1}\operatorname{Re}(He^{\ii\zeta})$.
Integrating Eq.~\eqref{eq:resolvent} over velocity removes the
derivative terms and the zero-integral source. It gives
$\ii kH-\ii\omega Q=0$, or
\[
 H=\frac{\omega}{k}Q=cQ.
\]
This is the first-order form of probability conservation. It means
that calculating the density amplitude is sufficient to obtain the
velocity amplitude.

We calculate $Q$ by following the thermal disturbance under the
unperturbed Brownian motion. Its velocity satisfies
\[
 \dd v_t=-rv_t\,\dd t+\sqrt{2r\sigma^2}\,\dd W_t.
\]
Multiplication by $e^{rt}$ and integration give the explicit solution
\[
 v_t=e^{-rt}v_0+
 \sqrt{2r\sigma^2}\int_0^t e^{-r(t-u)}\,\dd W_u.
\]
Choose $v_0$ from $M$ and independently of the future noise. The process
is then stationary, with $\E v_t=0$ and $\E v_t^2=\sigma^2$.
For $0\le s\le t$, the noise accumulated after $s$ is independent
of $v_s$, so
$\E[v_s v_t]=e^{-r(t-s)}\E[v_s^2]$.
Therefore
\[
 \E[v_s v_t]=\sigma^2e^{-r|t-s|}.
\]

Let $Z_t=\int_0^t v_s\,\dd s$ be the unwrapped displacement during
an interval of length $t$. The pair $(v_0,Z_t)$ is jointly Gaussian,
because both quantities are linear combinations of Gaussian variables.
Its two required covariances follow by integration:
\begin{align*}
 \operatorname{Cov}(v_0,Z_t)
 &=\int_0^t\E[v_0v_s]\,\dd s
   =\sigma^2\int_0^t e^{-rs}\,\dd s,\\
 \operatorname{Var}Z_t
 &=\int_0^t\!\int_0^t\E[v_sv_u]\,\dd u\,\dd s\\
 &=2\sigma^2\int_0^t\!\int_0^s e^{-r(s-u)}\,\dd u\,\dd s
   =\frac{2\sigma^2}{r}\int_0^t(1-e^{-rs})\,\dd s.
\end{align*}
Thus
\begin{equation}
 \boxed{\begin{aligned}
 \operatorname{Cov}(v_0,Z_t)&=\frac{\sigma^2}{r}(1-e^{-rt}),\\
 \operatorname{Var}Z_t&=\frac{2\sigma^2}{r}
       \left[t-\frac{1-e^{-rt}}r\right].
 \end{aligned}}
 \label{eq:gaussiancov}
\end{equation}
At short times, $\operatorname{Var}Z_t=\sigma^2t^2+O(t^3)$:
the particle retains its initial velocity. At long times,
$\operatorname{Var}Z_t=2D_0t+O(1)$, which is ordinary diffusion.

To see how these covariances determine the response, consider a
disturbance created a time $t$ before observation. If the particle
has moved by $Z_t$, the phase of that earlier source differs from the
present phase by $-kZ_t+\omega t$. The contribution to the density
amplitude is therefore weighted by $e^{-\ii kZ_t}e^{\ii\omega t}$.
The source found above weights the initial velocity by
$r(v_0^2/\sigma^2-1)$. Adding the disturbances of all ages gives
\[
 Q=r\int_0^\infty e^{\ii\omega t}
 \E\!\left[\left(\frac{v_0^2}{\sigma^2}-1\right)
                      e^{-\ii kZ_t}\right]\dd t.
\]
This expression is the time-integrated solution of the linear
inhomogeneous equation. Its spatial phase factor follows from ordinary
advection, and its velocity weight follows from the explicit thermal
source; no closure of the velocity moments has been used.

The remaining Gaussian average can be evaluated without another
stochastic equation. For centered jointly Gaussian variables $A$ and
$B$, write $s_A^2=\E A^2$, $s_B^2=\E B^2$, and
$C_{AB}=\E(AB)$. Their joint characteristic function is
\[
 \chi(z,k)=\E[e^{\ii zA-\ii kB}]
 =\exp\!\left[-\frac12
     (z^2s_A^2+k^2s_B^2-2zkC_{AB})\right].
\]
Twice differentiating with respect to $z$ yields
\[
 \partial_z^2\chi
 =\left[-s_A^2+(-zs_A^2+kC_{AB})^2\right]\chi.
\]
Since $-\partial_z^2\chi(0,k)=\E[A^2e^{-\ii kB}]$, subtracting
$s_A^2\chi(0,k)$ gives
\begin{equation}
 \E[(A^2-\E A^2)e^{-\ii kB}]
 =-k^2C_{AB}^2e^{-k^2s_B^2/2}.
 \label{eq:gaussianidentity}
\end{equation}
Use $A=v_0$, $B=Z_t$, and Eq.~\eqref{eq:gaussiancov}. The prefactor
reduces to
$-rk^2\operatorname{Cov}(v_0,Z_t)^2/\sigma^2
=-\lambda(1-e^{-rt})^2$.
Hence $Q=-\lambda I_m(\omega)$, where
\begin{equation}
 \boxed{I_m(\omega)=\int_0^\infty(1-e^{-rt})^2
 \exp\!\left\{-\lambda\left[t-\frac{1-e^{-rt}}r\right]
                      +\ii\omega t\right\}\dd t.}
 \label{eq:Im}
\end{equation}
The integral has units of time, so $Q$ is dimensionless and $H=cQ$
has units of velocity. It converges at every real frequency when
$m>0$, since its envelope decays as $e^{-\lambda t}$ at long times.
The factors $(1-e^{-rt})^2$ retain the initial-velocity correlations,
while the real exponential describes the loss of a spatial density
modulation as the particle spreads.

We now connect the calculated density to the exact pumping mechanism.
For a traveling state, Eq.~\eqref{eq:travelidentity} gives
$V=c[1-\langle\gamma\rangle_p/\bar\gamma]$.
Expanding the friction and its spatial mean gives
\[
 \frac{\gamma(y)}{\gamma_0}
 =1-b\cos(ky+\phi)+b^2\cos^2(ky+\phi)+O(b^3),
 \qquad
 \frac{\bar\gamma}{\gamma_0}=1+\frac{b^2}{2}+O(b^4).
\]
The same $b^2/2$ contribution occurs in
$\langle\gamma\rangle_p/\gamma_0$. The mixed contribution is the
overlap of the first-order friction and density profiles. Using
\[
 \frac1L\int_0^L\cos(ky+\phi)
       \operatorname{Re}(Qe^{\ii ky})\,\dd y
 =\frac12\operatorname{Re}(e^{-\ii\phi}Q),
\]
we obtain, along the small-amplitude ray,
\begin{equation}
 \langle\gamma\rangle_p-\bar\gamma
 =-\frac{\gamma_0ab}{2}\operatorname{Re}(e^{-\ii\phi}Q)
       +o(\varepsilon^2)
 =\frac{\gamma_0ab\lambda}{2}
       \operatorname{Re}[e^{-\ii\phi}I_m]+o(\varepsilon^2).
 \label{eq:friction_response_overlap}
\end{equation}
Normalization removes the spatial average of every density correction,
so no unknown second-order density is required in this calculation.
Substitution into the exact velocity identity gives
\begin{equation}
 \boxed{V_{ab}^{m}
 =\frac{cab}{2}\operatorname{Re}(e^{-\ii\phi}Q)
 =\frac{ab}{2}\operatorname{Re}(e^{-\ii\phi}H)
 =-\frac{abD_0k\omega}{2}
       \operatorname{Re}[e^{-\ii\phi}I_m(\omega)].}
 \label{eq:finitecurrent}
\end{equation}
This is the exact mixed coefficient of the auxiliary amplitude
expansion. The single-wave constitutive family therefore has
\begin{equation}
 \boxed{V_{(2)}^m
 =-\frac{s_\eta a^2D_0k\omega}{2}\operatorname{Re}I_m(\omega),
 \qquad V^m=V_{(2)}^m+o(a^2).}
 \label{eq:viscosity_response}
\end{equation}
The cancellation of the quadratic constitutive terms in the two
friction averages is the same as in Sec.~\ref{sec:od}. Therefore
Eq.~\eqref{eq:viscosity_response} holds for a general smooth viscosity
law with the stated slope, not only the affine benchmark.
It requires no independent mobility drive or adjustable phase.

For $c>0$, occupation-weighted friction above its spatial average
means $V<0$; a value below the spatial average means $V>0$.
Equation~\eqref{eq:friction_response_overlap} shows precisely how the
phase of the density response determines that occupation bias.
Inertia can change the overlap while the same thermal wave travels
in the same direction and the viscosity law remains fixed. This
interpretation follows from the exact friction identity; the sign
change itself is proved next.

\subsection{Sign reversal and the small-mass crossover}

\begin{theorem}[Inertial reversal of the quadratic thermal response]
\label{thm:reversal}
Fix $m>0$, $D_0>0$, $k>0$, $s_\eta>0$, and $a\ne0$.
The quadratic single-wave current in Eq.~\eqref{eq:viscosity_response}
is negative at sufficiently small positive frequency and positive
at sufficiently large positive frequency. It therefore has at least
one frequency-driven sign reversal. Equivalently, the auxiliary
mixed response has these signs for $\phi=0$ and $ab>0$.
\end{theorem}

\begin{proof}
Write $I_m(\omega)=\int_0^\infty g(t)e^{\ii\omega t}\dd t$,
where $g(t)$ is the real envelope in Eq.~\eqref{eq:Im}. It is positive
for $t>0$ and decays exponentially. Consequently $I_m(0)>0$.
Expanding the cosine in
$\operatorname{Re}I_m=\int_0^\infty g(t)\cos(\omega t)\dd t$
gives $\operatorname{Re}I_m=I_m(0)+O(\omega^2)$ and therefore
\begin{equation}
 V_{(2)}^{m}
 =-\frac{s_\eta a^2D_0k}{2}I_m(0)\omega+O(\omega^3)<0
 \quad\text{for sufficiently small positive }\omega.
 \label{eq:lowomega}
\end{equation}

At high frequency the oscillatory integral is determined by the
short-time behavior of $g$. The two elementary expansions
\[
 1-e^{-rt}=rt-\frac{r^2t^2}{2}+O(t^3),\qquad
 t-\frac{1-e^{-rt}}r=\frac{rt^2}{2}+O(t^3)
\]
give
\[
 g(t)=r^2t^2-r^3t^3+O(t^4).
\]
Thus $g(0)=g'(0)=0$, $g''(0)=2r^2$, and $g'''(0)=-6r^3$.
For clarity, one integration by parts gives
\[
 I_m=-\frac{g(0)}{\ii\omega}
     -\frac1{\ii\omega}\int_0^\infty g'(t)e^{\ii\omega t}\dd t.
\]
Repeating it gives successive boundary contributions
$-g(0)/(\ii\omega)$, $g'(0)/(\ii\omega)^2$,
$-g''(0)/(\ii\omega)^3$, and $g'''(0)/(\ii\omega)^4$.
All derivatives of $g$ decay at infinity, so there is no boundary term
there. Substituting the derivatives at zero gives
\begin{equation}
 I_m=-\frac{2\ii r^2}{\omega^3}
       -\frac{6r^3}{\omega^4}+O(\omega^{-5}),
 \qquad
 \operatorname{Re}I_m=-\frac{6r^3}{\omega^4}+O(\omega^{-6}).
 \label{eq:highI}
\end{equation}
The order $\omega^{-5}$ boundary term is purely imaginary because
$g$ is real. Two further integrations control the remaining terms
and give the smaller $O(\omega^{-6})$ remainder in the real part.
It follows that
\begin{equation}
 \boxed{V_{(2)}^{m}
 =\frac{3s_\eta a^2D_0kr^3}{\omega^3}+O(\omega^{-5})>0}
 \label{eq:highcurrent}
\end{equation}
at sufficiently large positive frequency, with $m$ fixed.
Continuity in frequency then gives at least one zero between the
negative and positive regimes.
\end{proof}

At low frequency, $\operatorname{Re}Q=-\lambda\operatorname{Re}I_m<0$.
For aligned waves, Eq.~\eqref{eq:friction_response_overlap} then
places more statistical weight in regions of higher friction, and
the current opposes the wave. At high frequency the relevant real
part changes sign. The occupation-weighted friction falls below
its spatial mean, and the current follows the wave. The Gaussian
calculation establishes this phase change quantitatively; a verbal
argument about velocity persistence alone would not determine its
sign or its frequency.

The theorem concerns the response coefficient and does not assert
uniqueness of its zero. For a finite-amplitude consequence, suppose
that the stationary current of the constitutive family is twice
continuously differentiable in $a$ at each of two fixed finite
frequencies, and continuous in frequency between them.
The source calculation and the friction identity give the first
line below. In the auxiliary family the corresponding statement
uses twice continuous differentiability in $(a,b)$ and the exact
zeros $V(a,0)=V(0,b)=0$:
\begin{align}
 V(a;\omega)&=s_\eta a^2K_m(\omega)+o(a^2),\nonumber\\
 V(\varepsilon a_1,\varepsilon b_1;\omega)
 &=\varepsilon^2a_1b_1K_m(\omega)+o(\varepsilon^2),\qquad
 K_m(\omega)=\frac{V_{ab}^{m}}{ab}.
 \label{eq:actualexpansion}
\end{align}
Choose the two frequencies where $K_m$ has opposite signs. For a
sufficiently small nonzero thermal amplitude, the actual constitutive
current retains those signs, and continuity gives a zero between them.
No remainder uniform over arbitrarily high frequencies is assumed.
The finite-amplitude stationary solutions and trajectories in
Sec.~\ref{sec:numerics} provide separate numerical evidence.

We next locate the response reversal when $r/\lambda$ is large.
Set $q=\lambda/r$. Rewrite the integrand in Eq.~\eqref{eq:Im} as
\[
 g(t)=e^q e^{-\lambda t}
       (1-2e^{-rt}+e^{-2rt})e^{-q e^{-rt}}.
\]
The factor $e^{-q e^{-rt}}$ differs from one by at most $q e^{-rt}$.
Replacing that factor by one therefore yields three elementary
exponential integrals:
\begin{align*}
 I_m={}&e^q\left[
 \frac1{\lambda-\ii\omega}
 -\frac2{\lambda+r-\ii\omega}
 +\frac1{\lambda+2r-\ii\omega}\right]+R_m,\\
 |R_m|\le{}& e^q q\int_0^\infty
               e^{-(\lambda+r)t}(1-e^{-rt})^2\dd t
 \le\frac{e^q q}{\lambda+r}.
\end{align*}
This bound is independent of frequency. The first fraction describes
the slow spatial relaxation; the other two describe the initial
velocity relaxation. They compete in the small real part of the
response.

Take $\omega=\nu\sqrt{\lambda r}$, with $\nu$ in a fixed compact
interval of positive values. Using
$\operatorname{Re}(A-\ii\omega)^{-1}=A/(A^2+\omega^2)$,
the three real parts are, to leading order,
$1/(r\nu^2)$, $-2/r$, and $1/(2r)$. The remainder above is
$O(\lambda/r^2)$. Hence
\begin{equation}
 \operatorname{Re}I_m
 =\frac1r\left(\nu^{-2}-\frac32\right)
       +O\!\left(\frac{\lambda}{r^2}\right).
 \label{eq:crossover}
\end{equation}
The leading expression changes sign at $\nu=\sqrt{2/3}$.
Uniformity on compact positive $\nu$ intervals gives a reversal
branch with
\begin{equation}
 \boxed{\omega_{\rm rev}\sim\sqrt{\frac{2\lambda r}{3}}
 =\sqrt{\frac{2D_0k^2\gamma_0}{3m}}
 =k\sqrt{\frac{2\theta_0}{3m}}.}
 \label{eq:reversalscale}
\end{equation}
This identifies a branch without excluding other zeros. For
$\lambda=\gamma_0=1$ and $m=0.001$, the computed response zero is
$25.82347$, compared with $25.81989$ from the asymptote.
At fixed physical $m,T_0,k$, the leading frequency is independent of
$\gamma_0$, because $D_0\gamma_0=\theta_0$. Friction still determines
the validity of $q\ll1$, the current magnitude, and higher corrections.
Finite amplitudes also shift the response zero, as quantified in
Sec.~\ref{sec:numerics}.

The order of approximation matters. At fixed frequency,
$r\to\infty$ gives $I_m\to(\lambda-\ii\omega)^{-1}$ and recovers
the negative aligned overdamped current. The reversal instead occurs
at a frequency that grows as $\sqrt{\lambda r}$. Although
$\omega/r\to0$ on that scale, the inertial correction is comparable
to an already small overdamped current and can change its sign.
For aligned waves, the unscaled current tends to zero in either iterated
limiting procedure, but its leading magnitude and sign are not described by a
uniform fixed-frequency expansion. One cannot extrapolate that
overdamped expansion through the inertial reversal.

\subsection{The downstream peak and transport enhancement}

A larger downstream response appears on a second frequency scale.
Keep $x_\omega=\omega/r>0$ fixed as $q=\lambda/r\to0$. The same
three-fraction expansion, multiplied by $r$, gives
\[
 rI_m(rx_\omega)
 =e^q\left[
 \frac1{q-\ii x_\omega}
 -\frac2{1+q-\ii x_\omega}
 +\frac1{2+q-\ii x_\omega}\right]+O(q).
\]
The first term tends to $\ii/x_\omega$ and has zero real part in
the limit. The other two have real parts
$-2/(1+x_\omega^2)$ and $2/(4+x_\omega^2)$.
For the single-wave coefficient,
$V_{(2)}^m/(s_\eta a^2D_0k)=-(\omega/2)\operatorname{Re}I_m$.
It equals the auxiliary aligned coefficient $V_{ab}^m/(abD_0k)$.
Hence
\begin{equation}
 \boxed{\frac{V_{(2)}^{m}}{s_\eta a^2D_0k}
 \longrightarrow
 \frac{3x_\omega}{(1+x_\omega^2)(4+x_\omega^2)},
 \qquad q\to0.}
 \label{eq:fastpositive}
\end{equation}
The limit is positive for every fixed $x_\omega>0$. It is not uniform
as $x_\omega\to0$, where the smaller reversal scale lies:
$\omega_{\rm rev}/r\sim\sqrt{2q/3}$.

To find the maximum of this limiting positive branch, write its
denominator as $x_\omega^4+5x_\omega^2+4$. Its derivative is
\[
 \frac{3(4-5x_\omega^2-3x_\omega^4)}
      {(x_\omega^4+5x_\omega^2+4)^2}.
\]
The numerator has one positive root in $x_\omega^2$. Since the
function vanishes at both zero and infinity, this root gives its
unique maximum:
\begin{equation}
 \boxed{\begin{aligned}
 x_{\omega,*}&=\sqrt{\frac{\sqrt{73}-5}{6}}
      =0.7685488\ldots,\\
 \lim_{q\to0}\frac{V_{(2)}^{m}(r x_{\omega,*})}
                       {s_\eta a^2D_0k}&=0.3157458\ldots.
 \end{aligned}}
 \label{eq:positivepeak}
\end{equation}
For comparison, the aligned overdamped coefficient has magnitude
$\Omega/[2(1+\Omega^2)]$, with $\Omega=\omega/\lambda$.
Its maximum is $1/4$ at $\Omega=1$. The downstream inertial peak
is therefore about $26.3\%$ larger. This comparison fixes the
material slope $s_\eta$, thermal amplitude, $D_0$, and $k$, and
allows each regime to choose its frequency. It concerns the quadratic
thermal response and its controlled
small-$q$ limit, not an all-amplitude speed bound or a claim that
the finite-mass curve has only one maximum.

\begin{figure}[tbp]
 \centering\includegraphics[width=\linewidth]{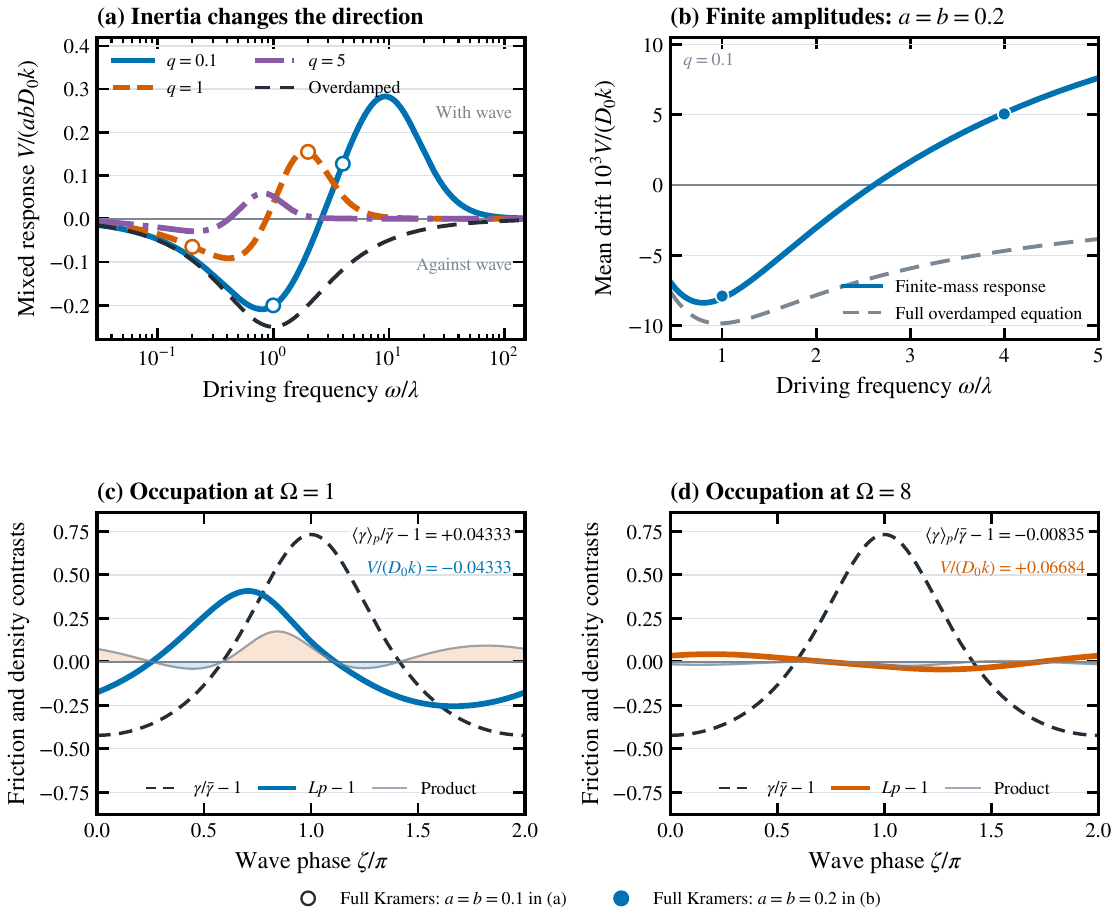}
 \caption{Inertial reversal and the occupation-friction mechanism.
 All aligned $a=b$ examples are exact one-wave constitutive models
 with $\eta(T)=\eta_0T_0/T$.
 (a) Mixed current responses at aligned phase; open circles are full
 Kramers results for $a=b=0.1$.
 (b) Response and full overdamped currents at $a=b=0.2$, $q=0.1$;
 filled circles are full Kramers results.
 (c,d) Full stationary density at $a=b=0.5$, $q=0.1$, for the two
 frequencies used in the independent trajectory tests. Dashed curves
 show $\gamma/\bar\gamma-1$ and colored curves show $Lp-1$.
 The gray curve and shaded areas show their product; its spatial mean
 is $\langle\gamma\rangle_p/\bar\gamma-1$.
 Positive overlap at $\Omega=1$ gives upstream current, whereas
 negative overlap at $\Omega=8$ gives downstream current through
 Eq.~\eqref{eq:travelidentity}.
 Numerical units are $\kb=T_0=\gamma_0=k=1$; all panels have $F=0$
 and $\phi=0$.}
 \label{fig:inertia}
\end{figure}

Figure~\ref{fig:inertia} compares the current response with full
stationary calculations. Its density profiles also display the
occupation bias in Eq.~\eqref{eq:travelidentity}. For its finite-amplitude
examples, $a=b=0.5$ and $q=0.1$, the exact constitutive law is
$\eta(T)=\eta_0T_0/T$. The computed ratio
$\langle\gamma\rangle_p/\bar\gamma-1$ changes from $+0.0433275$
at $\Omega=1$ to $-0.00835452$ at $\Omega=8$. The exact identity
then gives the upstream and downstream currents shown in the figure.
The two analytical
frequency scales have different meanings: $\omega\sim\sqrt{\lambda r}$
marks the change of direction, whereas $\omega\sim r$ marks the
large downstream response. The second scale probes the velocity
relaxation time directly. In a physical solvent, hydrodynamic memory
can then invalidate instantaneous Stokes drag; Sec.~\ref{sec:numerics}
examines that limitation.

In Fig.~\ref{fig:inertia}(a), we plot the mixed current response as a
function of $\omega/\lambda$ for $q=0.1$, $1$, and $5$, together with
the overdamped response. The figure shows that, at low frequency, the
finite-mass curves approach the overdamped curve and the particle moves
against the wave, whereas at high frequency the current changes sign
and the particle moves with the wave. As $q$ increases, the reversal
moves to lower frequency and the downstream lobe becomes weaker. The
full Kramers results at $a=b=0.1$ (open circles) agree with the response
curves. In Fig.~\ref{fig:inertia}(b), we plot the finite-mass response
and the full overdamped current at $a=b=0.2$ and $q=0.1$. The figure
shows that the full Kramers results (filled circles) follow the response
curve and cross zero near $\Omega\simeq2.6$, while the overdamped current
remains negative. In Fig.~\ref{fig:inertia}(c,d), we plot the friction
contrast, the density contrast, and their product at $\Omega=1$ and
$\Omega=8$. The figure shows that, at $\Omega=1$, the density is enhanced
where the friction is above average, so that
$\langle\gamma\rangle_p/\bar\gamma-1=+0.0433$ and the drift is upstream.
At $\Omega=8$, the overlap is negative and the drift is downstream. This
indicates that inertia reverses the current by shifting the occupation
of the particle from high-friction to low-friction regions.

In this section, we study the role of inertia. Using the Gaussian
velocity and displacement correlations of the reference dynamics, we
show that the quadratic thermal response has opposite low- and
high-frequency signs at every positive mass. In the small-mass limit,
the reversal occurs near $\omega_{\rm rev}\sim\sqrt{2\lambda r/3}$, and
the limiting downstream peak exceeds the largest aligned overdamped
response by about $26.3\%$.

\section{Heat Transfer and Irreversible Entropy Production}
\label{sec:thermo}

Directed motion and irreversible dissipation describe different aspects
of this system. The mean velocity measures net displacement. Entropy
production measures the irreversibility of the particle dynamics and
its exchanges with the local thermal reservoirs. Entropy extraction is
the entropy carried from the particle into those reservoirs. It is a
flow, and it can be negative during a transient. The particle entropy
changes by production minus extraction. We use physical entropy units:
$S$ has units of $\mathrm{J\,K^{-1}}$, while $\ep$ and $\hd$ have units
of $\mathrm{J\,K^{-1}s^{-1}}$.

The imposed temperature is the only environmental control. Throughout,
$\gamma(x,t)=6\pi R\eta[T(x,t)]$ and
$\mu(x,t)=1/\gamma(x,t)$ are evaluated from the same temperature field,
as in Eq.~\eqref{eq:stokes_realization}. The exact balances below retain
the full positive constitutive function $\eta(T)$; a sinusoidal
approximation for mobility is needed only when we explicitly expand
in the thermal amplitude $a$.

\subsection{Heat, work, and the exact entropy balance}

We take heat as positive into the particle. Friction removes kinetic
energy and thermal noise restores it; their net contribution is the
heat increment. Multiplying Newton's equation by the laboratory
velocity in the Stratonovich convention gives \cite{Sekimoto1998}
\begin{equation}
 \delta Q_{\rm in}
 =v\circ[-\gamma v\,\dd t+\sqrt{2\gamma\kb T}\,\dd W]
 =\dd\left(\frac{mv^2}{2}\right)-Fv\,\dd t.
 \label{eq:trajectoryheat}
\end{equation}
The stochastic product contributes $\gamma\theta/m$ to the mean
energy injection when written in It\^o form. The same result follows
from the second velocity moment of the Kramers equation:
\begin{equation}
 \partial_t e+\partial_xJ_E=Fj+q_{\rm in},\qquad
 e=\frac m2M_2,\quad J_E=\frac m2M_3,
 \label{eq:localfirstlaw}
\end{equation}
where
\begin{equation}
 \boxed{q_{\rm in}(x,t)
 =\gamma\left(\frac{\kb T}{m}p-M_2\right),\qquad
 \dot Q_{\rm in}=\int_0^Lq_{\rm in}\,\dd x.}
 \label{eq:localheat}
\end{equation}
Thus $q_{\rm in}$ compares the local kinetic energy with the energy
imposed by the local reservoir. Heat enters where the particle is
kinetically colder than that reservoir and leaves where it is hotter.
Periodicity removes the integrated energy flux. With
$E=m\int M_2\,\dd x/2$ and instantaneous mean velocity
$\mathcal V(t)=\int j\,\dd x$, the integrated first law and the
entropy extracted into the reservoirs are
\begin{equation}
 \boxed{\dot E=F\mathcal V(t)+\dot Q_{\rm in},\qquad
 \hd=-\int_0^L\frac{q_{\rm in}(x,t)}{T(x,t)}\,\dd x.}
 \label{eq:energyentropy}
\end{equation}
The local temperature weighting matters: equal energy transfers at
different temperatures need not carry equal amounts of entropy.

We next derive the nonnegative production rate. Define the particle
entropy by
$S=-\kb\int f\ln(f/f_{\rm ref})\,\dd x\dd v$, where
$f_{\rm ref}$ is a fixed density scale. The irreversible velocity
current and velocity diffusivity are
\begin{equation}
 \Jir=-\frac{\gamma v}{m}f-D_v\partial_vf,\qquad
 D_v=\frac{\gamma\kb T}{m^2}.
 \label{eq:Jir}
\end{equation}
The position-streaming and constant-force terms preserve phase-space
volume. Periodicity in position and decay at large velocity therefore
give $\dot S=-\kb\int\Jir\partial_v\ln f\,\dd x\dd v$.
Solving Eq.~\eqref{eq:Jir} for the logarithmic derivative,
\[
 \partial_v\ln f=-\frac{\Jir}{D_vf}-\frac{mv}{\kb T},
\]
separates this integral into a square and an entropy flow:
\begin{align}
 \boxed{\dot S=\ep-\hd,}\qquad
 \boxed{\ep=\kb\int\frac{(\Jir)^2}{D_vf}\,\dd x\dd v
 =\int\frac{m^2(\Jir)^2}{\gamma Tf}\,\dd x\dd v\ge0,}
 \label{eq:ep}\\
 \boxed{\hd=-\int\frac{mv}{T}\Jir\,\dd x\dd v
 =\int\left(\frac{\gamma v^2}{T}-\frac{\gamma\kb}{m}\right)
 f\,\dd x\dd v.}
 \label{eq:hd}
\end{align}
Integration by parts in the diffusion term verifies that
Eq.~\eqref{eq:hd} equals the heat-weighted expression in
Eq.~\eqref{eq:energyentropy}. These phase-space identities retain
inertia and apply before or after the periodic state is reached
\cite{Spinney2012,Taye2021}.

In a traveling stationary state, the probability distribution translates
around the ring, so its global entropy and kinetic energy are constant.
Also $\mathcal V(t)=V$. Hence
\begin{equation}
 \boxed{\ep=\hd,\qquad \dot Q_{\rm in}=-FV.}
 \label{eq:steadyrates}
\end{equation}
At zero load the net heat is zero, although heat can enter in warmer
regions and leave in colder ones with positive entropy extraction.
A zero mean current likewise need not remove these exchanges.
For the full traveling state, a nonconstant temperature actually
requires $\ep>0$. Equality in Eq.~\eqref{eq:ep} would force
$\Jir=0$ and hence the local Maxwell distribution
\[
 f_{\rm loc}(y,v)=p(y)\sqrt{\frac{m}{2\pi\theta(y)}}
                  \exp\!\left[-\frac{mv^2}{2\theta(y)}\right].
\]
Its spatial logarithmic derivative is
\[
 \partial_y\ln f_{\rm loc}
 =\frac{p'}p-\frac{\theta'}{2\theta}
                 +\frac{mv^2\theta'}{2\theta^2}.
\]
With $\Jir=0$, the stationary Kramers equation becomes
$(v-c)\partial_yf+(F/m)\partial_vf=0$. Dividing by $f_{\rm loc}$ gives
\[
 (v-c)\left[\frac{p'}p-\frac{\theta'}{2\theta}
                 +\frac{mv^2\theta'}{2\theta^2}\right]
                 -\frac{Fv}{\theta}=0.
\]
The coefficient of $v^3$ is $m\theta'/(2\theta^2)$, so this identity
requires $\theta'=0$, a contradiction. Thus an exact current reversal
is dissipative when the thermal wave has a nonzero amplitude.

These balances use laboratory velocity. In coordinates moving with the
wave, $w=v-c$, the drag is $-\gamma(y)(w+c)$. Using $-\gamma(y)w$
would instead describe a reservoir moving with the wave.

\subsection{Kinetic heat transport and the small-mass limit}
\label{sec:anomaly}

A particle can carry kinetic energy from a hotter region into a colder
one before its velocity adjusts. This process remains relevant when
velocity relaxation is fast. We obtain its heat flux from the third
velocity moment. After the fast initial relaxation, the leading local
Maxwell moments at fixed smooth environmental fields are
\begin{equation}
 M_2=\frac{\theta}{m}p+o(m^{-1}),\qquad
 M_4=3\left(\frac{\theta}{m}\right)^2p+o(m^{-2}).
 \label{eq:maxwellmoments}
\end{equation}
Multiplying the $n=3$ moment equation by $m^2/(3\gamma)$ gives
\[
 mM_3=\mu F\theta p+2\theta j
              -\mu\partial_x(\theta^2p)+o(1).
\]
Here the time derivative contributes $o(1)$ at fixed protocol.
Use $\partial_x(\theta^2p)=\theta\partial_x(\theta p)+\theta p\theta_x$
and $\mu\partial_x(\theta p)=\mu Fp-j$. The force terms cancel, and
\begin{equation}
 J_E=\frac m2M_3=\frac32\theta j+J_K+o(1),\qquad
 \boxed{J_K=-\frac12\mu\theta p\theta_x
             =-\frac{\kb^2}{2\gamma}pTT_x.}
 \label{eq:energyflux}
\end{equation}
The first term follows the probability flow. The second carries
kinetic energy down the temperature gradient. As $m$ decreases, the
thermal velocity increases while the relaxation time decreases;
the resulting conductive energy flux has a finite limit.

The local first law now gives
\begin{equation}
 \boxed{q_{\rm in}^{(0)}
 =\frac{\kb}{2}\partial_t(Tp)
 +\partial_x\left[\frac{3\kb}{2}Tj
       -\frac{\kb^2}{2\gamma}pTT_x\right]-Fj.}
 \label{eq:heatlimit}
\end{equation}
This retains both local kinetic-energy storage and its spatial flux.
To see their entropy contribution, first form the position entropy
$S_x=-\kb\int p\ln p\,\dd x$. Continuity and the overdamped flux give
\begin{align}
 \dot S_x&=\ep^{\rm od}-\hd^{\rm od},\nonumber\\
 \ep^{\rm od}&=\kb\int_0^L\frac{j^2}{Dp}\,\dd x
             =\int_0^L\frac{\gamma j^2}{Tp}\,\dd x,
 \label{eq:odentropy}\\
 \hd^{\rm od}&=\int_0^Lj\left(\frac F T-\kb\frac{T_x}{T}\right)\dd x.
 \label{eq:odextraction}
\end{align}
Now substitute Eq.~\eqref{eq:heatlimit} into the physical extraction
rate $-\int q_{\rm in}/T$. Integration by parts of the conductive flux
gives $-\int J_KT_x/T^2\,\dd x$, a nonnegative contribution:
\begin{equation}
 \ep^{\rm anom}=\frac{\kb^2}{2}\int_0^L
                  \frac{p(T_x)^2}{\gamma T}\,\dd x.
 \label{eq:anomalydefinition}
\end{equation}
The storage and convective terms give, respectively,
$-(\kb/2)\int p\partial_t\ln T$ and
$-(3\kb/2)\int j\partial_x\ln T$.
Continuity converts their excess over Eq.~\eqref{eq:odextraction}
into a total derivative:
\begin{equation}
 \hd^{\rm K}=\hd^{\rm od}+\ep^{\rm anom}
 -\frac{\kb}{2}\frac{\dd}{\dd t}\int_0^Lp\ln T\,\dd x+o(1).
 \label{eq:hdlimit}
\end{equation}
The entropy of the local Maxwell velocity distribution contributes
\begin{equation}
 S^{\rm K}=S_x+\frac{\kb}{2}\int_0^Lp
       \ln\!\left(\frac{2\pi e\kb T}{m}\right)\dd x+o(1),
 \label{eq:kineticentropy}
\end{equation}
up to fixed reference constants. Its derivative cancels the last
term of Eq.~\eqref{eq:hdlimit}. The physical entropy production is
therefore
\begin{equation}
 \boxed{\ep^{\rm K}=\ep^{\rm od}+\ep^{\rm anom}+o(1),\qquad m\to0.}
 \label{eq:anomaly}
\end{equation}
This is the one-dimensional temperature-gradient anomaly
\cite{Celani2012,Birrell2018}. The factor $\kb^2$ in its spatial
integral is required in physical entropy units. For a traveling state,
$\int p\ln T$ is constant, so production and extraction acquire the
same additional term.

The physical significance is apparent in a static profile at $F=0$.
The overdamped state has $p\propto T^{-1}$ and $j=0$, so the position
entropy production vanishes. Nevertheless $J_K$ transfers heat and
$\ep^{\rm anom}>0$ when $T_x\ne0$. A slowly moving thermal wave
approaches this dissipative state rather than a reversible operation.

For the sinusoidal protocol, the first-order current from
Eq.~\eqref{eq:weaklocalcurrent} is squared and spatially averaged;
the mean square of a sinusoid is half its squared amplitude. With
$T_x=-aT_0k\sin\zeta$, this gives
\begin{align}
 \dot e_{p,(2)}^{\rm od}&=\frac{\kb a^2\lambda}{2}
                         \frac{\Omega^2}{1+\Omega^2},
 \label{eq:weakodcost}\\
 \dot e_{p,(2)}^{\rm anom}&=\frac{\kb a^2\lambda}{4},
 \label{eq:weakanomaly}\\
 \dot e_{p,(2)}^{\rm K}=\dot h_{d,(2)}^{\rm K}
 &=\frac{\kb a^2\lambda}{4}
                         \frac{1+3\Omega^2}{1+\Omega^2}.
 \label{eq:weakphysicalcost}
\end{align}
These are the quadratic terms in $a$ after the regular small-mass
limit, at fixed constitutive law and hence fixed $s_\eta$.
The leading dissipative rate does not contain $s_\eta$, whereas the
leading mean velocity in Eq.~\eqref{eq:singlewave_od} is proportional
to $s_\eta a^2$. To this order, the heat exchange is set by the
temperature disturbance itself. The viscosity response determines
how that disturbance is rectified into net displacement.
Higher derivatives of $\eta(T)$ enter beyond these leading terms.

The same fields in Eq.~\eqref{eq:heatlimit} give the first-order local
heat rate
\begin{equation}
 q_{{\rm in},(1)}(y)=\frac{a\theta_0\lambda}{2L}
 \operatorname{Re}\!\left[
 \frac{1-\Omega^2-4\ii\Omega}{1-\ii\Omega}e^{\ii ky}\right].
 \label{eq:weaklocalheat}
\end{equation}
Its integral is zero, while its positive and negative parts have
nonzero integrals. The detailed substitution and gross heat rates
are given in Appendix~\ref{app:weakoutput}. Equations~\eqref{eq:anomaly}
and \eqref{eq:weaklocalheat} assume fixed smooth temporal and spatial
scales as $m\to0$; finite-frequency inertial effects require the next
calculation.

\subsection{The entropy response with finite inertia}

The constitutive coupling does not add a first-order source to the
velocity response. Indeed,
$\gamma/\gamma_0=1-s_\eta a\cos(ky)+O(a^2)$, and its first-order
perturbation multiplies the equilibrium Maxwell operator
$\partial_v(vM)+\sigma^2\partial_v^2M=0$.
Only the temperature perturbation survives in that source. We can
therefore use the same response function derived in
Sec.~\ref{sec:inertia}, now with the single amplitude $a$.

We retain velocity by writing the first-order temperature response as
$\widehat f(v)=M(v)\psi(u)$, where $u=v/\sigma$ and $M$ is the reference
Maxwell density. Let $\mathbb E_G$ denote averaging over a unit normal
variable, and define
\[
 h_2=\tfrac12\mathbb E_G[(u^2-1)\psi(u)].
\]
Thus $h_2$ is the coefficient of the second probabilists' Hermite
polynomial. The conditional kinetic-temperature response is $2h_2$, so
$1-2h_2$ measures its mismatch with the imposed thermal wave. Expanding Eq.~\eqref{eq:Jir} to first order
at $F=0$ gives
\begin{equation}
 \Jir=-\frac{ar\sigma M(v)}{L}
       \operatorname{Re}[(\psi'(u)-u)e^{\ii ky}]+O(a^2).
 \label{eq:weakirreversibleflux}
\end{equation}
The factor $\psi'-u$ is the departure from a locally adjusted Maxwell
velocity distribution. Squaring this expression in Eq.~\eqref{eq:ep}
and averaging over the spatial period yields
\begin{equation}
 \boxed{\dot e_{p,(2)}^{\rm K}
 =\frac{\kb r a^2}{2}\mathbb E_G|\psi'(u)-u|^2
 =\frac{\kb r a^2}{2}[1-2\operatorname{Re}h_2].}
 \label{eq:finiteep}
\end{equation}
At fixed $m,\omega$, the full rate is
$\ep^{\rm K}=\dot e_{p,(2)}^{\rm K}+O(a^3)$ under a regular
amplitude expansion with the smooth constitutive law held fixed. The response equation implies
$\mathbb E_G|\psi'|^2=2\operatorname{Re}h_2$, and Gaussian integration
by parts gives $\mathbb E_G[u\psi']=2h_2$; these two identities give
the second expression. Appendix~\ref{app:entropyresponse} derives
these steps and provides a scalar Gaussian integral for $h_2$, with
an independent Hermite representation.

\begin{figure}[tbp]
 \centering\includegraphics[width=\linewidth]{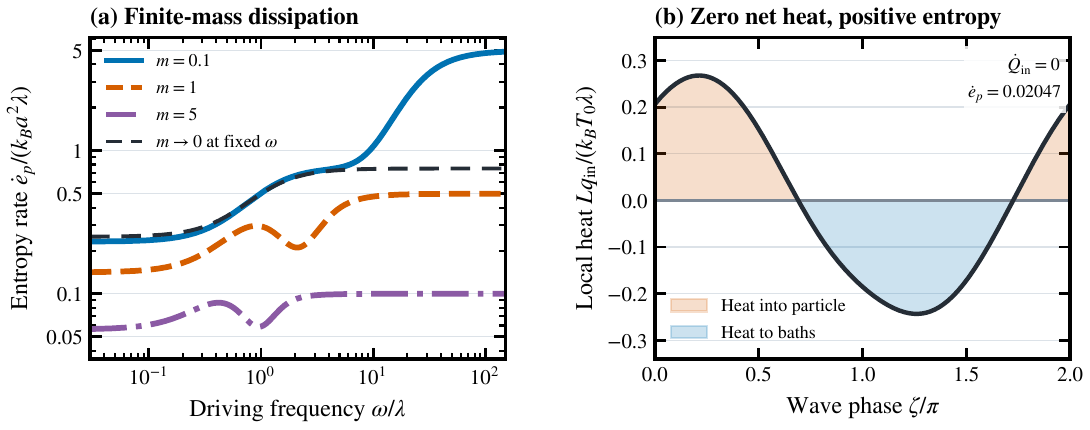}
 \caption{Heat exchange and irreversible entropy production.
 The finite-mass curves use the exact quadratic entropy coefficient
 in Eq.~\eqref{eq:finiteep}; the physical small-mass result contains
 both Eqs.~\eqref{eq:weakodcost} and \eqref{eq:weakanomaly}.
 The local heat profile uses the exact one-wave constitutive
 benchmark $\eta(T)=\eta_0T_0/T$, with $a=0.2$, $q=0.1$,
 and $\Omega=1$ in units $\kb=T_0=\gamma_0=k=1$.
 It illustrates absorption and release at different positions:
 its integral vanishes at no load even though the temperature-weighted
 entropy extraction is positive.
 The rates describe the particle and its local thermal reservoirs;
 they exclude the apparatus that maintains the temperature wave.}
 \label{fig:entropy}
\end{figure}

At fixed $\omega$ and $k$, the small-mass limit of this expression
recovers Eq.~\eqref{eq:weakphysicalcost}, including the anomaly.
At fixed $m>0$ and $k$, its quadratic coefficient instead approaches
$\kb r/2$ as $|\omega|\to\infty$. The two frequency regimes therefore
require their respective response limits, as also emphasized in
work on time-dependent thermal protocols \cite{Awasthi2026}.
Figure~\ref{fig:entropy} shows both this finite-inertia dependence
and the coexistence of zero net heat with positive entropy production.

In Fig.~\ref{fig:entropy}(a), we plot the quadratic entropy production
coefficient $\ep/(\kb a^2\lambda)$ as a function of $\omega/\lambda$ for
$m=0.1$, $1$, and $5$, together with the small-mass limit at fixed
$\omega$. The figure shows that the entropy production rate is positive
at every frequency and increases with frequency. At high frequency it
saturates at a mass-dependent plateau, consistent with the limit
$\kb r/2$, so heavier particles dissipate less in this regime. In
Fig.~\ref{fig:entropy}(b), we plot the local heat density absorbed by
the particle along one wavelength for $a=0.2$, $q=0.1$, and $\Omega=1$.
The figure shows that the particle absorbs heat in one part of the
wavelength and releases it in another, and that these contributions
cancel, $Q_{\rm in}=0$, while $\ep=0.02047>0$. This indicates that zero
net heat exchange does not imply reversibility: heat absorbed in hot
regions and released in cold regions still produces entropy.

In this section, we derive the kinetic heat current, the entropy
production rate $\ep$, and the entropy extraction rate $\hd$ of the
pump, which obey the balance $\dot S=\ep-\hd$. We show that the
entropic anomaly contributes to the leading overdamped entropy
production and that net heat and net dissipation are distinct
quantities.

\section{Thermodynamic Cost and Mechanical Output}
\label{sec:cost}

The entropy balance allows two complementary questions. How much
irreversibility is required per net displacement, and how much of
the absorbed heat can become mechanical output? For one imposed
temperature wave, the constitutive law fixes the mobility response:
$s_\eta>0$ determines its leading amplitude and its phase is locked
to the temperature. We first obtain an exact dissipation bound, then
optimize this viscosity-locked response, and finally introduce an
opposing load. Independent phase control is retained only as an
auxiliary benchmark.

\subsection{Dissipation bounds and the viscosity-locked transport cost}

The irreversible velocity current satisfies
$\int\Jir\,\dd v=-\gamma j/m$. Applying Cauchy--Schwarz at each
position to this integral, with weight $f$, reduces the exact
phase-space production rate to
\begin{equation}
 \ep\ge\int_0^L\frac{\gamma j^2}{Tp}\,\dd x.
 \label{eq:positionbound}
\end{equation}
This inequality retains the laboratory probability current. In a
traveling stationary state, its integral and the integrated momentum
balance supply two constraints:
\begin{equation}
 \int_0^Lj\,\dd x=V,\qquad
 \int_0^L\gamma j\,\dd x=F.
 \label{eq:constraints}
\end{equation}
Define the occupation-weighted moments
\begin{equation}
 A=\left\langle\frac{T}{\gamma}\right\rangle_p,\qquad
 B=\langle T\rangle_p,\qquad C=\langle\gamma T\rangle_p.
 \label{eq:ABC}
\end{equation}
To use both constraints, set $w=Tp/\gamma$ and decompose
$j=w(\alpha+\beta\gamma)+\delta j$, choosing the two coefficients
so that $\int\delta j=\int\gamma\delta j=0$.
They obey $A\alpha+B\beta=V$ and $B\alpha+C\beta=F$.
The cross term in $\int j^2/w$ then vanishes; the remaining
$\int(\delta j)^2/w$ is nonnegative. Solving the two linear equations
gives
\begin{equation}
 \boxed{\ep\ge\frac{CV^2-2BFV+AF^2}{AC-B^2}.}
 \label{eq:grambound}
\end{equation}
For nonconstant friction the determinant is positive. At zero load,
\begin{equation}
 \boxed{\ep\ge\frac{V^2}{A-B^2/C}\ge\frac{V^2}{A}.}
 \label{eq:noloadbound}
\end{equation}
For constant friction, the determinant vanishes and the two constraints
instead give $F=\gamma V$, including zero current at zero load.
The bound uses the actual stationary density and the full
$\gamma(T)=6\pi R\eta(T)$, and is valid at arbitrary mass and amplitude. Equality also requires a locally shifted Maxwell
velocity distribution at the prescribed temperature; these conditions
need not solve the Kramers equation. We therefore use it as a
constraint on dissipation rather than an asserted attainable optimum.
The small-amplitude form and equality conditions are detailed in
Appendix~\ref{app:costdetails}.

We next ask for entropy produced per net displacement,
$\mathcal C=\ep/|V|$. Take the regular small-mass limit first, and
then $a\to0$ at fixed nonzero $\Omega$, $T_0$, and smooth viscosity law.
In particular, $s_\eta$ is fixed and $|s_\eta a|\ll1$.
Let $V_2$ denote the leading zero-load velocity in
Eq.~\eqref{eq:singlewave_od}. Dividing the quadratic entropy rate by
$|V_2|$ gives the limiting response ratio
\begin{equation}
 \boxed{\mathcal C_2
 =\frac{\dot e_{p,(2)}^{\rm K}}{|V_2|}
 =\frac{\kb k}{2s_\eta}
       \frac{1+3\Omega^2}{|\Omega|}.}
 \label{eq:singlewave_cost}
\end{equation}
The thermal amplitude cancels because both rates are proportional
to $a^2$. This cancellation does not make the current finite as
$a\to0$, nor does it turn $\mathcal C_2$ into a lower bound for
arbitrary finite amplitudes.

Writing $u=|\Omega|>0$, the frequency dependence is
$u^{-1}+3u$. The inequality $u^{-1}+3u\ge2\sqrt3$ therefore gives
\begin{equation}
 \boxed{|\Omega_*|=3^{-1/2},\qquad
 \mathcal C_{2,*}=\frac{\sqrt3\,\kb k}{s_\eta}.}
 \label{eq:lockedopt_new}
\end{equation}
At this optimum the regular and anomalous entropy rates are,
respectively, $\kb a^2\lambda/8$ and $\kb a^2\lambda/4$.
The kinetic contribution supplies two thirds of the dissipation.
The corresponding cost per wavelength is $2\sqrt3\pi\kb/s_\eta$.
These are leading-response results for a fixed constitutive law;
changing the fluid or reference temperature also changes its
transport coefficients and the validity of the local model.

The anomaly is essential to the optimum. If it were omitted, the
viscosity-locked position-only cost would be
$\mathcal C_{2,\rm reg}=\kb k|\Omega|/s_\eta$, which tends to zero
when the wave is slowed. The temperature gradient instead continues
to carry kinetic heat while the net displacement rate vanishes.
Its contribution makes the physical cost diverge as $1/|\Omega|$.

For comparison, consider the auxiliary profile in
Eq.~\eqref{eq:mobility}, with independently controlled amplitude $b$
and phase $\phi$. Along a common weak-amplitude ray with nonzero
$a/b$, its response cost is
\begin{equation}
 \mathcal C_{2,\rm aux}
 =\frac{\kb k|a|}{2|b|}
 \frac{1+3\Omega^2}{|\Omega\cos\phi+\Omega^2\sin\phi|}.
 \label{eq:C2_new}
\end{equation}
For $\Omega>0$, the denominator is at most
$\Omega\sqrt{1+\Omega^2}$, with equality at
$\phi=\arctan\Omega$ modulo $\pi$. Since
\[
 \left[\frac{1+3\Omega^2}{\Omega\sqrt{1+\Omega^2}}\right]^2
 =8+\frac{(\Omega^2-1)^2}{\Omega^2(1+\Omega^2)},
\]
this larger control family has the benchmark
\begin{equation}
 \boxed{\mathcal C_{2,\rm aux}\ge
 \sqrt2\,\kb k\left|\frac ab\right|,\qquad
 \Omega_*=1,\quad\phi_*=\frac\pi4\pmod\pi.}
 \label{eq:C2opt_new}
\end{equation}
Its regular and anomalous rates are both $\kb a^2\lambda/4$,
so exactly half the entropy production is anomalous and the cost
per wavelength is $2\sqrt2\pi\kb|a/b|$. Omitting the anomaly in this
auxiliary phase optimization gives
$\mathcal C_{2,\rm aux,min\phi}^{\rm od}
=\kb k|a/b|\Omega/\sqrt{1+\Omega^2}$.
Neither the adjustable-phase optimum nor its variation with $\phi$
is accessible by varying a single temperature field with
instantaneous $\mu(T)$ and $s_\eta>0$.
The physical one-wave result is Eq.~\eqref{eq:lockedopt_new}.

\subsection{Finite inertia and the cost of a current reversal}

Let $\mathcal E_p(m,\omega)=\kb r[1-2\operatorname{Re}h_2]/2$
denote the coefficient of $a^2$ in the finite-mass entropy rate.
The coupled-wave velocity in Eq.~\eqref{eq:viscosity_response} is
$V_2^m=s_\eta a^2\operatorname{Re}H/2$. Hence
\begin{equation}
 \boxed{\mathcal C_2^m
 =\frac{2\mathcal E_p(m,\omega)}
        {s_\eta|\operatorname{Re}H|},\qquad
        \operatorname{Re}H\ne0.}
 \label{eq:singlewave_finitecost}
\end{equation}
For $m>0$ and $k>0$, $\mathcal E_p$ is strictly positive.
Vanishing of the quadratic form in Eq.~\eqref{eq:finiteep} would
require $\psi'(u)=u$. The response equation would then contain an
uncancelled cubic term proportional to $k\sigma u^3$, as shown in
Appendix~\ref{app:entropyresponse}.

At a response reversal, $\operatorname{Re}H=0$ while
$\mathcal E_p>0$, so $\mathcal C_2^m$ diverges. Local thermal
exchanges persist even when their contributions to net displacement
cancel. The same distinction holds beyond the amplitude expansion:
Sec.~\ref{sec:thermo} proves positive physical entropy production
for any nonconstant traveling temperature at an exact zero of the
full current, including the nonlinear viscosity law.
Its cost $\ep/|V|$ therefore diverges as that zero is approached.
The leading-response zero and a finite-amplitude zero generally
occur at different frequencies.

Inertia also changes the best cost away from reversal.
For $q=m\lambda/\gamma_0=1$, the numerical aligned-response
calculation finds a downstream minimum at $\Omega=1.9788929$, with
\[
 \frac{s_\eta\mathcal C_2^m}{\kb k}
 =1.3647647<\sqrt2<\sqrt3.
\]
It lies below the viscosity-locked overdamped minimum and even
below the auxiliary adjustable-phase overdamped benchmark at the
same leading amplitude ratio. Neither overdamped value is therefore
a mass-independent bound. At fixed $\Omega=1$, a numerical mass
scan and local refinement give $q=3.9453756$ and normalized cost
$s_\eta\mathcal C_2^m/(\kb k)=1.0497804$.
This is a resolved minimum under the stated constraints, not a
universal optimal particle mass. Appendix~\ref{app:costdetails}
gives the search ranges, additional values, and the large-mass
limit. In that limit the current and entropy rate can both vanish
while their ratio stays finite, so minimizing this ratio alone
does not ensure a useful speed or power.

The general-model benchmark remains useful for identifying the
restriction imposed by a constitutive law. With an independently
controlled phase it would be
\begin{equation}
 \mathcal C_{2,\rm aux}^m(\phi)
 =\frac{2|a/b|\mathcal E_p(m,\omega)}
 {|\operatorname{Re}(e^{-\ii\phi}H)|},\qquad
 \min_\phi\mathcal C_{2,\rm aux}^m
 =\frac{2|a/b|\mathcal E_p(m,\omega)}{|H|}.
 \label{eq:Cfinite_new}
\end{equation}
The minimum applies for $H\ne0$ and uses $\phi=\arg H$ modulo $\pi$.
For the temperature-only protocol, $\phi=0$ and
$|a/b|=1/s_\eta$ to leading order; only that slice gives
Eq.~\eqref{eq:singlewave_finitecost}. In particular, adjusting the
phase to avoid a reversal would require an additional physical control.

\begin{figure}[tbp]
 \centering\includegraphics[width=0.97\linewidth]{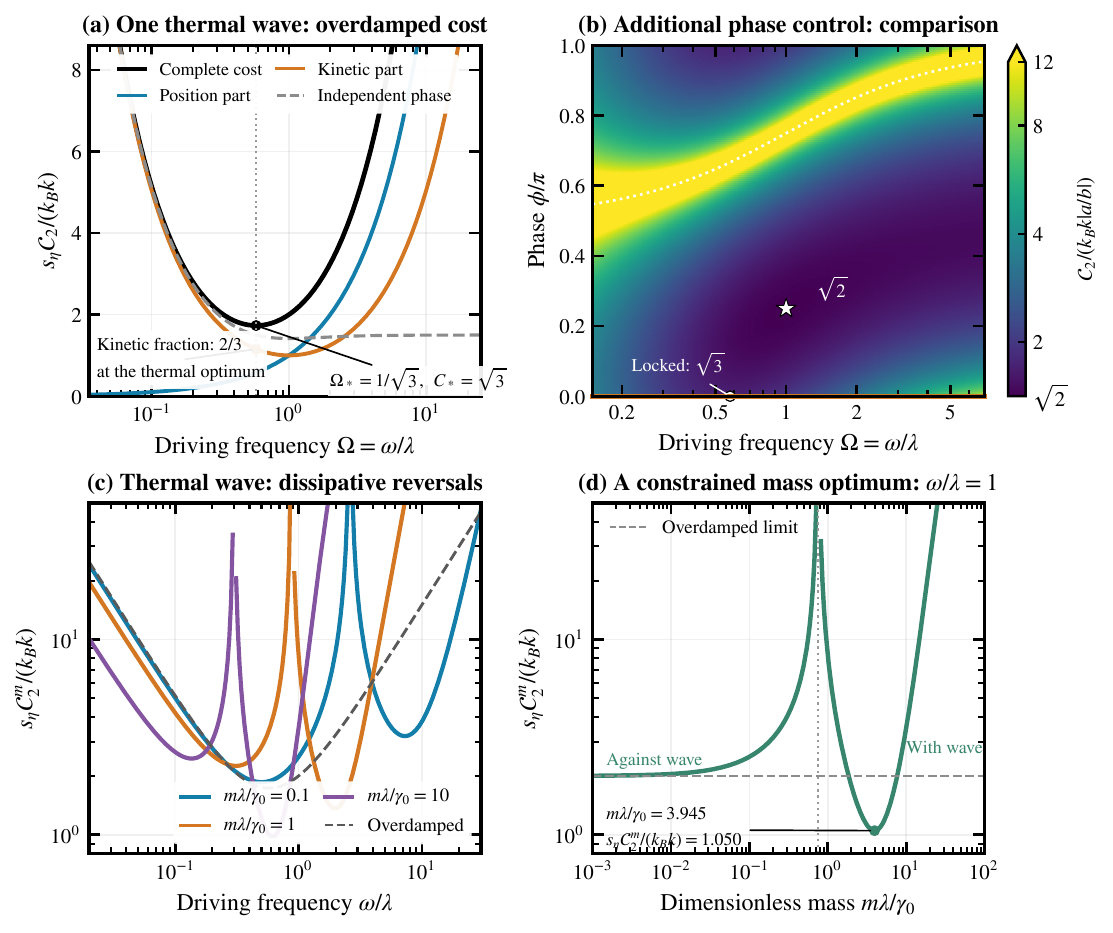}
 \caption{Entropy cost and the constitutive control constraint.
 (a) The primary thermal-wave response has $\phi=0$, $b=s_\eta a$,
 and cost normalized by $\kb k/s_\eta$. Its minimum is $\sqrt3$
 at $\Omega=1/\sqrt3$; kinetic heat transport supplies two thirds
 of the dissipation. The dashed curve is the auxiliary
 independent-phase optimum at the same leading amplitude ratio.
 (b) The auxiliary frequency--phase map is normalized by
 $\kb k|a/b|$. The star marks its $\sqrt2$ minimum; the circle
 on the highlighted $\phi=0$ boundary marks the thermal-wave
 optimum. The dotted curve is the response-current zero.
 (c,d) Constitutively linked finite-mass costs, with normalization
 $s_\eta\mathcal C/(\kb k)$, diverge at current reversal.
 Panel (d) holds $\Omega=1$ fixed. These response ratios are not
 finite-amplitude lower bounds or universal mass optima.}
 \label{fig:cost}
\end{figure}

In Fig.~\ref{fig:cost}(a), we plot the leading overdamped entropy cost
per unit displacement of the single thermal wave, together with its
position and kinetic contributions. The figure shows that the cost is
minimal, $\sqrt3$ in units of $\kb k/s_\eta$, at $\Omega=1/\sqrt3$,
where the kinetic contribution supplies two thirds of the dissipation;
the cost increases for both slower and faster waves. In
Fig.~\ref{fig:cost}(b), we plot the auxiliary cost map as a function of
frequency and phase. The figure shows that an independently adjustable
phase would lower the minimum to $\sqrt2$ in units of $\kb k|a/b|$,
whereas the thermal wave is restricted to the $\phi=0$ boundary. In
Fig.~\ref{fig:cost}(c), we plot the finite-mass cost of the thermal wave
for $m\lambda/\gamma_0=0.1$, $1$, and $10$. The figure shows that the
cost diverges at the reversal frequency of each mass, because the
entropy production remains positive while the current vanishes. In
Fig.~\ref{fig:cost}(d), we plot the cost at $\Omega=1$ as a function of
the dimensionless mass. The figure shows that the cost diverges at the
reversal mass and reaches a resolved minimum, $1.050$, at $q=3.945$ on
the downstream side. This indicates that a current reversal does not
remove dissipation, and that inertia can lower the cost per
displacement below the overdamped value, although this minimum is not
a universal bound.

\subsection{Opposing load, power, and thermal conversion}
\label{sec:load}

A constant force opposing the zero-load drift can extract mechanical
work. Its exact overdamped force--velocity curve is
Eq.~\eqref{eq:quadrature}, evaluated with the full nonlinear
$\mu(T)$. This curve is strictly increasing in $F$.
For $\mathcal A\ge0$, the numerator $1-e^{-\mathcal A}$ increases
with $F$, while the derivative of the denominator is negative:
the integrand of $\mathcal N$ has logarithmic derivative
$-\int_y^z\theta^{-1}\,\dd u<0$.
For $\mathcal A\le0$, write
$J=(e^{\mathcal A}-1)/\mathcal M$ with
$\mathcal M=e^{\mathcal A}\mathcal N$. Its integrand has positive
logarithmic derivative $\int_z^{y+L}\theta^{-1}\,\dd u$;
the negative numerator and positive denominator derivative again
give $\partial_FJ>0$. Because the bounded positive mobility makes
$F\mu$ dominate the remaining bounded drift as $|F|\to\infty$,
$V(F)\to\pm\infty$. There is exactly one overdamped stall force:
\begin{equation}
 V(F_{\rm st})=0,\qquad J(F_{\rm st})=-c/L.
 \label{eq:stall}
\end{equation}
For an opposing force strictly between zero load and stall,
\begin{equation}
 \boxed{P_{\rm out}(F)=-FV(F)>0.}
 \label{eq:power}
\end{equation}
Power vanishes at both endpoints. An interior power optimum satisfies
$V+F\partial_FV=0$; no uniqueness of that optimum is assumed.
For the one-wave family, let $V_2$ be the appropriate overdamped
or finite-mass leading zero-load velocity, and take $F=O(a^2)$.
The uniform-bath response to this weak load is $\mu_0F$, so
\begin{align}
 V(F)&=V_2+\mu_0F+o(a^2),\nonumber\\
 F_{\rm st}&\simeq-\frac{V_2}{\mu_0},\qquad
 F_{\rm max\,power}\simeq\frac{F_{\rm st}}2,\qquad
 P_{\rm max}\simeq\frac{V_2^2}{4\mu_0}.
 \label{eq:weakpower}
\end{align}
In particular, Eq.~\eqref{eq:singlewave_od} gives
\begin{equation}
 F_{\rm st}^{\rm od}\simeq
 \frac{s_\eta a^2\theta_0k}{2}\frac{\Omega}{1+\Omega^2},
 \qquad
 P_{\rm max}^{\rm od}\simeq
 \frac{s_\eta^2a^4\theta_0\lambda}{16}
 \frac{\Omega^2}{(1+\Omega^2)^2}.
 \label{eq:singlewave_power}
\end{equation}
For a wave traveling in the positive direction, the overdamped
current is negative and its opposing stall load is positive.
At finite inertia, replace $V_2$ by
$s_\eta a^2\operatorname{Re}H/2$; reversal of $\operatorname{Re}H$
also reverses the sign of the load that can extract work.
The half-stall relation and the quartic power law are weak-load,
weak-amplitude results away from a response zero. The full load
curve determines their finite-amplitude counterparts.

To define thermal conversion, we resolve heat absorption and release
before taking their difference. The gross mean heat rates are
\begin{equation}
 Q_+=\int_0^L[q_{\rm in}(y)]_+\,\dd y,\qquad
 Q_-=\int_0^L[-q_{\rm in}(y)]_+\,\dd y,
 \label{eq:grossheat}
\end{equation}
where $[z]_+=\max(z,0)$. These are positive parts of the ensemble
local heat rate, rather than positive variations of stochastic
trajectory heat. The steady first law gives
$Q_+-Q_-=P_{\rm out}$. For engine operation, define the particle-level
thermal-conversion efficiency by
\begin{equation}
 \eta_{\rm th}=\frac{P_{\rm out}}{Q_+}.
 \label{eq:efficiency}
\end{equation}
The entropy-production rate gives a strict correction to the
bound based only on temperature extrema:
\[
 \ep=-\int\frac{q_{\rm in}}T\,\dd y
 \le\frac{Q_-}{T_{\min}}-\frac{Q_+}{T_{\max}}.
\]
Substituting $Q_-=Q_+-P_{\rm out}$ yields
\begin{equation}
 \boxed{0<\eta_{\rm th}\le
 1-\frac{T_{\min}}{T_{\max}}-\frac{T_{\min}\ep}{Q_+}}
 <1-\frac{T_{\min}}{T_{\max}}=\frac{2|a|}{1+|a|}.
 \label{eq:effbound}
\end{equation}
Positive output requires $V\ne0$, so Eq.~\eqref{eq:positionbound}
makes $\ep>0$ and the gap is strict. There is no extra $\kb$ in
$T_{\min}\ep$, since entropy already has physical units. In the
regular small-mass limit, replacing the full rate by its smaller
positive anomalous contribution gives a weaker bound. This replacement
is not an arbitrary finite-mass inequality.

The leading heat-conversion efficiency at maximum power also
specializes directly to the one-wave family. For bookkeeping, define
\begin{equation}
 W(\Omega,\phi)=\frac{\Omega\cos\phi+\Omega^2\sin\phi}{1+\Omega^2},
 \qquad
 G(\Omega)=\sqrt{\frac{\Omega^4+14\Omega^2+1}{1+\Omega^2}}.
 \label{eq:heatamplitudes}
\end{equation}
Only $W_0(\Omega)\equiv W(\Omega,0)=\Omega/(1+\Omega^2)$ is used
for the constitutively linked wave. The positive-part integral of
a sinusoid is its amplitude times $L/\pi$, so
Eq.~\eqref{eq:weaklocalheat} gives
\begin{equation}
 Q_{+,(1)}=Q_{-,(1)}
 =\frac{|a|\theta_0\lambda}{2\pi}G(\Omega).
 \label{eq:Qplus_leading_new}
\end{equation}
A load of order $a^2$ leaves this first-order gross heat unchanged.
Combining it with Eq.~\eqref{eq:singlewave_power} yields
\begin{equation}
 \boxed{\eta_{\rm MP}\simeq
 \frac{\pi s_\eta^2|a|^3}{8}
 \frac{\Omega^2}{(1+\Omega^2)^2G(\Omega)}.}
 \label{eq:singlewave_etaMP}
\end{equation}
This expression assumes fixed nonzero frequency, a fixed smooth
constitutive law, weak thermal amplitude, and the regular small-mass
limit. At finite mass the same leading calculation uses
\begin{equation}
 \eta_{\rm MP}^{m}\simeq
 \frac{\pi s_\eta^2|a|^3(\operatorname{Re}H)^2}
      {16D_0r|1-2h_2|},
 \qquad \operatorname{Re}H\ne0.
 \label{eq:singlewave_finiteetaMP}
\end{equation}
Appendix~\ref{app:weakoutput} gives the finite-mass gross heat and
the derivation. The efficiency is third order in $|a|$ whereas the
temperature-extrema bound is first order. Most absorbed heat is
released again into colder regions; its smaller net transfer
supplies the mechanical output.

For the auxiliary independently controlled mobility profile, the
same calculation instead gives
\begin{equation}
 \eta_{\rm MP,aux}\simeq
 \frac{\pi|a|b^2}{8}\frac{W(\Omega,\phi)^2}{G(\Omega)}.
 \label{eq:etaMP_new}
\end{equation}
Setting $b=s_\eta a$ and $\phi=0$ recovers the temperature-only
result. Varying $\phi$ in this comparison does not represent a
permitted control within the constitutive model.

A single thermal control removes the need to prescribe friction
independently, but it does not determine the full energy expenditure.
The Langevin coefficients do not specify heater losses, heat transport
through the surrounding medium, or fluid motion caused by heating.
Both efficiency and entropy cost here refer to the particle and its
local reservoirs. They exclude the apparatus that maintains the
traveling temperature field.

\begin{figure}[tbp]
 \centering\includegraphics[width=\linewidth]{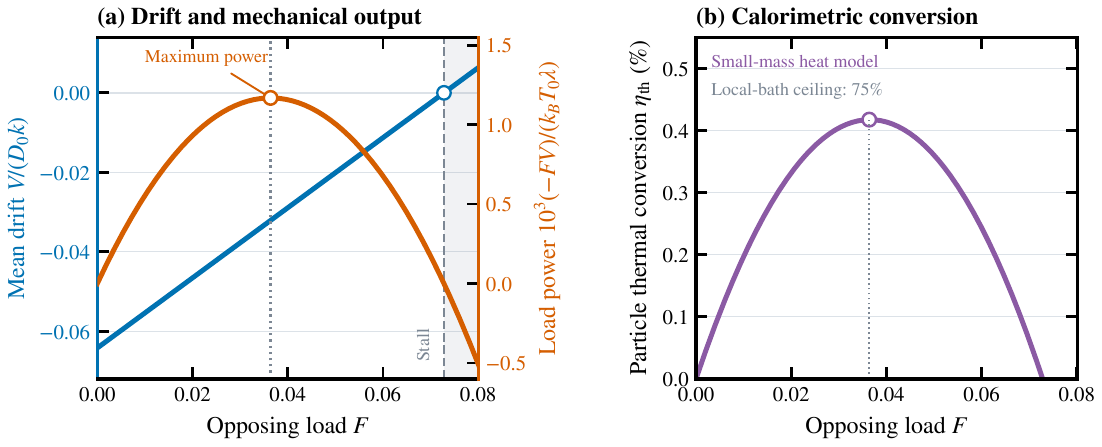}
 \caption{Useful output against an opposing load.
 The exact overdamped load curve and mechanical output use the
 constitutive benchmark in Eq.~\eqref{eq:affine_constitutive},
 $\eta(T)=\eta_0/[1+(5/6)(T/T_0-1)]$, with $a=0.6$,
 $s_\eta=5/6$, $\omega=1$ and $\kb=T_0=\gamma_0=k=1$.
 This is exactly the aligned sinusoidal-mobility case $b=0.5$,
 not a truncation of a water-viscosity correlation.
 The stall force is $0.0728285$ and the largest power found on the
 engine interval is $0.00116811$ at $F=0.0363981$.
 The displayed heat-conversion efficiency uses the physical regular
 small-mass heat density, including its kinetic correction, rather than
 the position-only entropy balance.}
 \label{fig:load}
\end{figure}

In Fig.~\ref{fig:load}(a), we plot the mean drift and the delivered
power $-FV$ as functions of the opposing load $F$. The figure shows that
the magnitude of the drift decreases almost linearly with the load and
vanishes at the stall force $F_s=0.0728$, while the power is largest,
$1.17\times10^{-3}$, at $F=0.0364$, close to half the stall force. In
Fig.~\ref{fig:load}(b), we plot the thermal conversion efficiency as a
function of $F$. The figure shows that the efficiency is $\eta_{\rm th}\simeq0.417\%$
at the maximum-power load, far below the ceiling of $75\%$ set
by the temperature extrema. This indicates that, although the thermal
wave can perform work against a load, most of the absorbed heat is
released again into colder regions.

In this section, we determine the entropy cost per unit displacement
and the mechanical output of the pump. We show that the viscosity law
constrains the cost optimum to $\sqrt3\,\kb k/s_\eta$ at
$|\Omega|=1/\sqrt3$, that the cost diverges at a current reversal, and
that the same balance equations fix the stall force, the maximum power,
and the efficiency at maximum power.

\section{Numerical Verification and Physical Realization}
\label{sec:numerics}

\subsection{Stationary solutions and independent trajectories}

We test the single-field mechanism with finite-amplitude stationary
solutions and direct stochastic trajectories. The aligned
common-amplitude calculations use the exact affine constitutive
benchmark in Eq.~\eqref{eq:affine_constitutive} with $s_\eta=1$:
$\mu(T)/\mu_0=T/T_0$ and $\eta(T)/\eta_0=T_0/T$.
Thus $a=b$ denotes a thermal amplitude and the mobility amplitude
induced by this fixed constitutive law. The nonlinear water law is
tested separately below.
Unless dimensional units are stated, we set
$\kb=T_0=\gamma_0=k=1$. The numerical mass then equals $q$ and
the numerical frequency equals $\Omega$.
The scalar Gaussian integral and an independent Hermite response solve
give the same mixed current. A Fourier--Hermite calculation solves
the full stationary Kramers equation at finite amplitudes.
For the overdamped model, Fourier solutions, the periodic quadrature,
and an independent boundary-value solve agree.
Appendices~\ref{app:numerics} and \ref{app:stationaryvalues} give
the equations, checks, and numerical values.

\begin{figure}[tbp]
 \centering\includegraphics[width=0.97\linewidth]{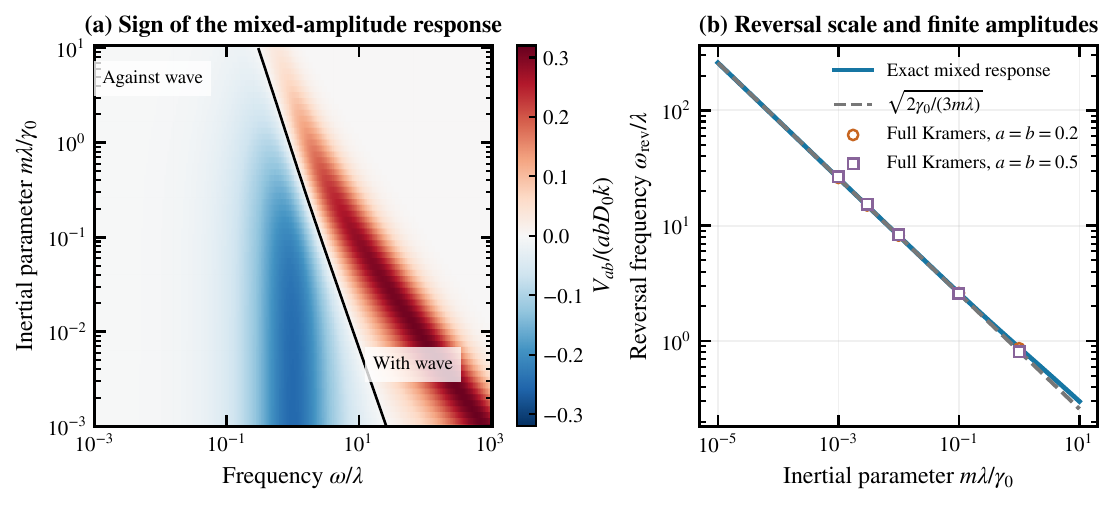}
 \caption{Mass and frequency dependence of the single-field current
 reversal. (a) Sign and magnitude of the mixed-amplitude coefficient,
 with a numerically resolved zero shown in black. Multiplication by
 $s_\eta a^2$ gives the leading $V/(D_0k)$ in the single-field model.
 (b) Reversal frequency and small-mass asymptote, together with full
 Kramers roots at $a=b=0.2$ and $0.5$ for the affine constitutive
 benchmark with $s_\eta=1$. Finite amplitudes shift the boundary.
 Here $q=m\lambda/\gamma_0$ and $\Omega=\omega/\lambda$.
 The scans do not establish uniqueness of reversal.}
 \label{fig:phase}
\end{figure}

Figure~\ref{fig:phase} separates the response prediction from the
finite-amplitude results. The response map applies to any
$s_\eta>0$ through Eq.~\eqref{eq:viscosity_response}; the finite-amplitude
comparisons in this subsection use $s_\eta=1$.
The color map uses 65 logarithmically spaced
masses $10^{-3}\le q\le10$ and 241 frequencies
$10^{-3}\le\Omega\le10^3$.
A separate zero search covers 37 masses $10^{-5}\le q\le10$ with
800 frequencies per mass, from $10^{-4}$ to $\max(10^3,100/q)$.
Each sampled response curve has one sign change. This finite search
does not prove uniqueness or exclude an unresolved additional zero.

In Fig.~\ref{fig:phase}(a), we plot the sign and magnitude of the
mixed-amplitude response in the plane of frequency $\omega/\lambda$ and
inertial parameter $q$. The figure shows that, for every mass in the
scan, the particle moves against the wave at low frequency and with the
wave at high frequency, and that the boundary between the two regions
moves to lower frequency as $q$ increases. In Fig.~\ref{fig:phase}(b),
we plot the reversal frequency as a function of $q$. The figure shows
that it follows the small-mass asymptote
$\Omega_{\rm rev}\simeq\sqrt{2/(3q)}$ over several decades and departs
from it only for $q\gtrsim1$, and that the full Kramers roots at finite
amplitude lie close to the weak-response curve. This indicates that the
inertial reversal is not an artifact of the weak-amplitude expansion.

At $q=0.1$, the mixed-response zero is $\Omega=2.614811$.
The full Kramers zeros are $2.60801186$ for $a=b=0.2$ and
$2.58278981$ for $a=b=0.5$. Thus the predicted reversal persists,
but its frequency shifts at finite amplitude.
The small-mass square-root scale also remains useful, with
amplitude-dependent corrections to its weak-response prefactor.
For $a=b=0.5$ and $q=0.1$, the resolved downstream lobe reaches
$V=0.06957645$ at $\Omega=9.82839247$; the same-amplitude overdamped
curve reaches an upstream magnitude $0.05587112$.
The search intervals and other roots appear in
Appendix~\ref{app:stationaryvalues}.
These calculations illustrate finite-amplitude enhancement without
extending the analytical response theorem beyond its assumptions.

Direct Langevin trajectories provide a separate test.
The symmetric position--bath--position scheme uses the exact
Ornstein--Uhlenbeck velocity update for coefficients held at each
space--time midpoint. It does not use the stationary density or
analytical current as input. We use 512 independent antithetic pairs
per run, discard time $100$, and measure over time $2000$.
The time steps are $0.02$, $0.01$, $0.005$, and $0.0025$,
with a separate recorded random seed for each run.
Appendix~\ref{app:trajectories} defines the estimator and its uncertainty.

\begin{table}[tbp]
 \centering
 \caption{Direct test of current reversal for the affine constitutive
 benchmark with $s_\eta=1$, $a=b=0.5$, $q=0.1$, $\phi=0$, and $F=0$.
 Velocities are in units $D_0k$.
 The trajectory results use the finest time step, $\Delta t=0.0025$.
 Uncertainties are Student-$t$ 95\% sampling-interval half-widths.}
 \label{tab:direct_currents}
 \begin{tabular}{ccc}
 \toprule
 $\Omega$ & Langevin trajectories & Stationary Kramers equation\\
 \midrule
 $1$ & $-0.04288034\pm0.00051123$ & $-0.04332749904$\\
 $8$ & $+0.06701090\pm0.00057256$ & $+0.06683614221$\\
 \bottomrule
 \end{tabular}
\end{table}

\begin{figure}[tbp]
 \centering\includegraphics[width=0.97\linewidth]{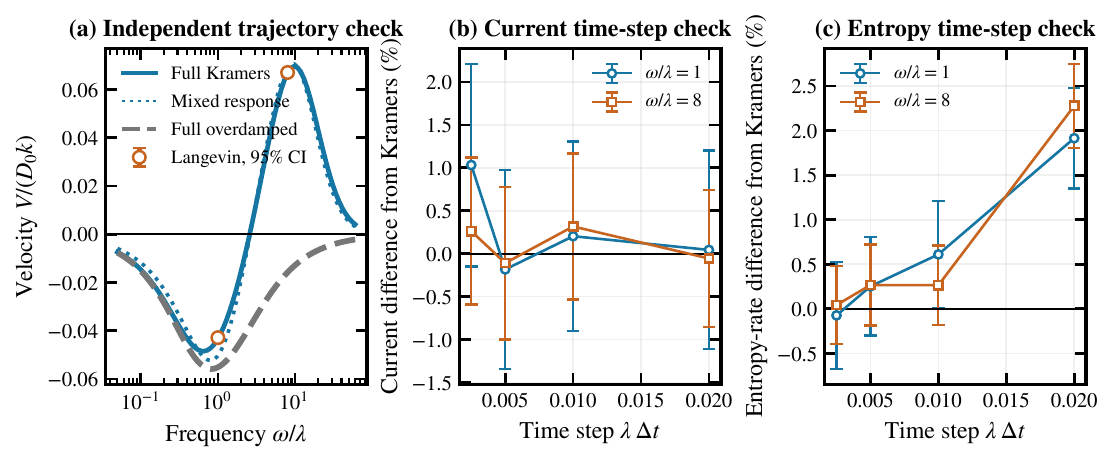}
 \caption{Independent stochastic verification of the single-field
 affine benchmark with $s_\eta=1$, $a=b=0.5$, $q=0.1$, and $\phi=0$.
 (a) Full Kramers and overdamped currents, mixed response,
 and direct trajectory estimates at the finest step. The sampling
 intervals are smaller than the markers in this panel.
 (b,c) Deviations of trajectory current and entropy extraction from
 the stationary Kramers values as the time step decreases.
 Each point uses 512 independent antithetic pairs, burn time 100,
 and measurement time 2000. Bars are Student-$t$ 95\% sampling
 intervals; they do not include time-discretization bias.}
 \label{fig:trajectories}
\end{figure}

Both current signs are resolved, and both stationary values lie
within the corresponding sampling intervals
(Table~\ref{tab:direct_currents}). Figure~\ref{fig:trajectories}
also shows the time-step comparison. The intervals describe sampling
uncertainty; they are not bounds on discretization or equilibration
bias. Independent pair means, rather than individual time steps or
correlated pair members, set the reported errors.
First- and second-half measurements and subsets of 128, 256, and 512
pairs test duration and ensemble stability.

In Fig.~\ref{fig:trajectories}(a), we plot the full Kramers,
mixed-response, and overdamped currents together with the direct
Langevin estimates at $\Omega=1$ and $8$. The figure shows that the
trajectory estimates lie on the Kramers curve: the particle moves
against the wave at $\Omega=1$ and with the wave at $\Omega=8$. In
Fig.~\ref{fig:trajectories}(b,c), we plot the relative deviations of the
trajectory current and entropy extraction rate from the Kramers values
as functions of the time step. The figure shows that the current
deviations remain within the sampling intervals at every step, whereas
the entropy extraction shows a coarse-step bias of about $2\%$ at
$\lambda\Delta t=0.02$ that decreases as the step decreases. This
indicates that the stochastic simulations independently confirm both
current directions predicted by the theory.

The bath substep supplies a direct heat increment,
$\delta Q=m(v_{n+1}^2-v_n^2)/2$, and bath entropy increment
$-\delta Q/T_{1/2}$.
The resulting entropy-extraction rates approach the stationary
Kramers values as the step decreases. A coarse-step bias is visible
in entropy extraction, whereas current estimates remain statistically
compatible across the tested steps. Detailed rates and conservation
checks are given in the appendices.
Together, the response integral, stationary equation, and trajectories
support the same reversal mechanism at their stated levels of
approximation. These trajectory calculations test the affine
constitutive benchmark. The full water-law results below are stationary
Kramers solutions.

\subsection{Full water-viscosity constitutive test}

The Stokes constitutive relation in Eq.~\eqref{eq:stokes_realization}
makes the same imposed temperature field determine both the thermal
noise and the drag. Its temperature sensitivity and leading mobility
expansion are given in Eqs.~\eqref{eq:viscosity_slope}
and \eqref{eq:viscosity_linear}; the resulting one-field current
response is Eq.~\eqref{eq:viscosity_response}.
We now test the full temperature dependence without linearizing the
viscosity. The weak-response reversal holds for a smooth decreasing
viscosity with $s_\eta>0$. The all-amplitude affine-mobility sign theorem
does not apply unchanged to an arbitrary nonlinear viscosity law.

For a concrete constitutive test we use the liquid-water correlation at
$0.1\,\mathrm{MPa}$ adopted by IAPWS
\cite{Patek2009,IAPWS2011LiquidWater}:
\begin{equation}
 \eta(T)=10^{-6}\,\mathrm{Pa\,s}
 \sum_{i=1}^4 A_i\left(\frac{T}{300\,\mathrm K}\right)^{B_i},
 \quad
 \begin{array}{c|rrrr}
 i&1&2&3&4\\ \hline
 A_i&280.68&511.45&61.131&0.45903\\
 B_i&-1.9&-7.7&-19.6&-40
 \end{array}
 \label{eq:water_viscosity}
\end{equation}
The recommended temperature interval is $253.15$--$383.15\,\mathrm K$,
including metastable portions; our examples stay within the stable liquid
range. At $T_0=300\,\mathrm K$ this expression gives
$\eta_0=8.53720\times10^{-4}\,\mathrm{Pa\,s}$ and $s_\eta=6.66259$.
For example, a $5\,\mathrm K$ temperature amplitude corresponds to
$a=1/60$ and $b\simeq0.1110$ in the leading sinusoidal approximation.
The numerical constitutive test uses the full function in
Eq.~\eqref{eq:water_viscosity}, not that approximation.

We evaluate the full Kramers equation with
$\gamma(T)/\gamma_0=\eta(T)/\eta(T_0)$: the single prescribed
temperature field enters both the drag and noise throughout the
calculation. At $a=0.05$ (285--315 K), $m\lambda/\gamma_0=0.1$, the current is
$-0.00326476759D_0k$ at $\omega/\lambda=1$ and
$+0.00450253349D_0k$ at $\omega/\lambda=8$; the reversal is at
$\omega/\lambda=2.61864367$.  At the smaller amplitude $a=0.02$, its
root is $2.61541140$.  These results establish robustness to this
constitutive law within the prescribed-bath model.  They do not by
themselves establish a feasible water-based experiment at the selected
dimensionless mass.

\begin{figure}[tbp]
 \centering\includegraphics[width=0.97\linewidth]{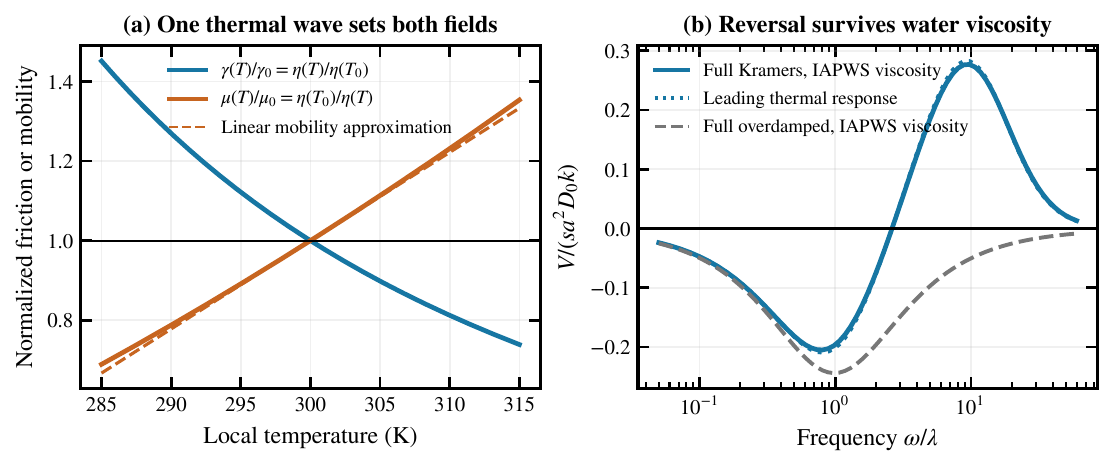}
 \caption{One imposed temperature wave with water-viscosity drag.
 (a) IAPWS water friction and mobility relative to their values at
 $300\,\mathrm K$; the dashed line is the leading mobility expansion.
 (b) Full stationary transport for temperature amplitude $a=0.05$
 and friction proportional to the full water-viscosity correlation,
 with $q=0.1$; the plotted normalization uses $s=s_\eta$.
 The finite-mass current reverses; the computed
 overdamped current remains negative. This dimensionless constitutive
 test does not establish experimental feasibility in water.}
 \label{fig:viscosity}
\end{figure}

In Fig.~\ref{fig:viscosity}(a), we plot the IAPWS water friction and
mobility, normalized by their values at $300\,\mathrm K$, between $285$
and $315\,\mathrm K$. The figure shows that the friction decreases and
the mobility increases with temperature, and that the leading linear
mobility approximation remains close to the full law over this
interval. In Fig.~\ref{fig:viscosity}(b), we plot the full stationary
current for $a=0.05$ and $q=0.1$ as a function of $\omega/\lambda$. The
figure shows that the full Kramers current is negative at low
frequency, changes sign at $\omega/\lambda\simeq2.62$, and becomes
positive at high frequency, in agreement with the leading thermal
response, whereas the full overdamped current remains negative. This
indicates that the inertial reversal survives the full nonlinear
temperature dependence of water viscosity.

\subsection{Physical scales and limitations of thermal driving}
\label{sec:realization_limits}

The single imposed temperature field must be maintained, and its
coupling to a real medium must satisfy the assumptions of the particle
model. The local Stokes approximation in
Eq.~\eqref{eq:stokes_realization} requires a temperature field that
varies little over the particle, a small Reynolds number, and a fluid
response that is effectively instantaneous on the relevant time
scales. Wall corrections and fluid memory require separate checks.

Sequential heaters or a scanned source can maintain a traveling
temperature pattern, but heat input and removal must both be included.
In the linear conduction approximation,
\begin{equation}
 \rho_fc_p\partial_tT=\kappa_f\partial_x^2T+q_{\mathrm{ext}},
 \qquad \alpha_f=\frac{\kappa_f}{\rho_fc_p}.
\end{equation}
The prescribed sinusoid requires
\begin{equation}
 q_{\mathrm{ext}}=\rho_fc_p\Delta T
 \bigl[\omega\sin\zeta+\alpha_fk^2\cos\zeta\bigr].
 \label{eq:external_heating}
\end{equation}
Negative values denote removal relative to the maintained background.
Substrate conduction, transverse heat transfer, and fluid motion add
further terms in a device. A freely relaxing heat field does not maintain
this sinusoid. Equation~\eqref{eq:external_heating} is a field-maintenance
requirement, not a calculation of apparatus efficiency.

The particle and fluid scales must be compared separately:
\begin{equation}
 \tau_p=\frac{m}{\gamma_0},\qquad
 \tau_f=\frac{R^2}{\nu_f},\qquad
 \nu_f=\frac{\eta_0}{\rho_f},\qquad
 q=\lambda\tau_p=\frac{m\kb T_0k^2}{\gamma_0^2}.
 \label{eq:physical_times}
\end{equation}
The numerical masses used when $D_0=k=\gamma_0=1$ are values of $q$.
Thus a calculation at $q=0.1$ does not identify a physical particle until
its size, density, drag, and spatial wavelength have been supplied.
Equation~\eqref{eq:reversalscale} gives the leading dimensional crossover.

\emph{Water and increased particle density.}
Table~\ref{tab:physical_scales} lists two illustrative
silica-density spheres in water, with
$\rho_p=2200\,\mathrm{kg\,m^{-3}}$ \cite{CorningSilica},
$T_0=300\,\mathrm K$, and $\Delta T=5\,\mathrm K$.
The water inputs are
$\rho_f\simeq996.6\,\mathrm{kg\,m^{-3}}$,
$c_p\simeq4.18\times10^3\,\mathrm{J\,kg^{-1}K^{-1}}$, and
$\alpha_f\simeq1.46\times10^{-7}\,\mathrm{m^2s^{-1}}$
\cite{Patek2009,IAPWS2011LiquidWater}.
The currents are conditional predictions of the local memoryless model
to leading order in the thermal amplitude.

\begin{table}[t]
\caption{Illustrative physical scales. The downstream value is evaluated
at $2\omega_{\mathrm{rev}}$ using the finite-mass response integral.
The upstream extremum is the small-$q$ result at $\omega\simeq\lambda$.
Physical estimates are rounded; extra digits in the supplied data only
document their numerical evaluation.}
\label{tab:physical_scales}
\begin{ruledtabular}
\begin{tabular}{lcc}
Quantity & Case I & Case II\\
\hline
$R$ & $1\,\mu\mathrm m$ & $0.1\,\mu\mathrm m$\\
$L$ & $100\,\mu\mathrm m$ & $10\,\mu\mathrm m$\\
$m\ (\mathrm{kg})$ & $9.22\times10^{-15}$ & $9.22\times10^{-18}$\\
$\gamma_0\ (\mathrm{kg\,s^{-1}})$ & $1.61\times10^{-8}$ & $1.61\times10^{-9}$\\
$D_0\ (\mu\mathrm m^2\mathrm s^{-1})$ & $0.257$ & $2.57$\\
$\tau_p\ (\mathrm s)$ & $5.73\times10^{-7}$ & $5.73\times10^{-9}$\\
$q$ & $5.82\times10^{-10}$ & $5.82\times10^{-9}$\\
$\lambda\ (\mathrm s^{-1})$ & $1.02\times10^{-3}$ & $1.02$\\
$\omega_{\mathrm{rev}}/(2\pi)\ (\mathrm{Hz})$ & $5.47$ & $1.73\times10^3$\\
$\alpha_fk^2\ (\mathrm s^{-1})$ & $578$ & $5.78\times10^4$\\
$V_{\mathrm{up}}\ (\mathrm{m\,s^{-1}})$ & $-7.48\times10^{-12}$ & $-7.48\times10^{-10}$\\
$V(2\omega_{\mathrm{rev}})\ (\mathrm{m\,s^{-1}})$ & $6.63\times10^{-16}$ & $2.10\times10^{-13}$\\
\end{tabular}
\end{ruledtabular}
\end{table}

The crossover frequencies alone conceal the small downstream signal.
In case I, the larger response near $\omega\simeq0.769r$ is
$9.45\times10^{-12}\,\mathrm{m\,s^{-1}}$, at approximately
$2.14\times10^5\,\mathrm{Hz}$. There
$\omega/(\alpha_fk^2)\simeq2.3\times10^3$ and the thermal penetration
length $\sqrt{2\alpha_f/\omega}$ is $0.47\,\mu\mathrm m$.
Maintaining the assumed $100\,\mu\mathrm m$ temperature pattern at that
rate therefore needs a specified thermal geometry.

For a no-slip sphere in an incompressible liquid, a velocity proportional
to $e^{-\ii\omega t}$ has the linear oscillatory drag
\begin{equation}
 \frac{\widehat\gamma(\omega)}{\gamma_0}
 =1+\sqrt{-\ii\omega\tau_f}-\frac{\ii\omega\tau_f}{9},
 \label{eq:hydro_drag}
\end{equation}
with the square root of positive real part \cite{Franosch2011}.
The last term is the displaced-fluid added mass.
The thermal noise associated with this drag is colored.
At the case-I crossover,
$\sqrt{\omega_{\rm rev}\tau_f}=6.34\times10^{-3}$, whereas
$\omega_{\rm rev}\tau_p=1.97\times10^{-5}$.
A small absolute memory correction is therefore not necessarily small
relative to the inertial correction that reverses the current.

Increasing density helps only in a quantifiable way. Stokes drag gives
\begin{equation}
 \frac{\tau_f}{\tau_p}=\frac{9\rho_f}{2\rho_p},\qquad
 \left.\sqrt{\omega\tau_f}\right|_{\omega=x_{\omega,*}/\tau_p}
 =\sqrt{\frac{9x_{\omega,*}\rho_f}{2\rho_p}} .
 \label{eq:density_memory}
\end{equation}
As a deliberately generous comparison, increase the case-I particle
density tenfold to $2.2\times10^4\,\mathrm{kg\,m^{-3}}$, leaving its
radius and the fluid unchanged. The response crossover becomes
$1.73\,\mathrm{Hz}$ and the large downstream peak moves to
$2.14\times10^4\,\mathrm{Hz}$, while its leading magnitude is unchanged.
The memory factor at that peak is still $0.396$; at the crossover it
exceeds $\omega\tau_p$ by a factor of $57$.
The corresponding Stokes settling speed is
$5.36\times10^{-5}\,\mathrm{m\,s^{-1}}$.
This density comparison is a parameter estimate, not a proposed material
or experiment. A horizontal ring removes a tangential gravity component,
but it does not remove transverse settling, wall encounters, or wall
corrections to the drag.

Thermophoresis and solvent motion require separate checks. At zero force,
our overdamped flux is $j=-D[p_x+pT_x/T]$. A measured total Soret
coefficient must therefore be compared with this baseline before adding
an extra term
$j_{\rm th}=-D S_T^{\rm ex}pT_x$.
For the illustrative value
$S_T^{\rm ex}=0.01\,\mathrm K^{-1}$, its local drift scale in case I is
$8.09\times10^{-10}\,\mathrm{m\,s^{-1}}$.
This comparison does not predict the resulting mean current.
Direct measurements show that colloidal thermophoretic forces depend on
the particle and medium \cite{Helden2015}.
Traveling heating can also generate fluid flow through thermal expansion
and temperature-dependent viscosity \cite{Weinert2008}.
Once the fluid velocity is $u_f$, the drag acts on $v-u_f$ and the present
force balance changes. Reducing buoyancy does not by itself eliminate
that thermoviscous response.

\emph{A dilute-gas damping comparison.}
To assess whether weaker damping improves the separation of scales,
we also evaluate a conditional dilute-gas example. Lower gas density
reduces damping but changes the drag law and thermal forces, so this
comparison does not use the liquid Stokes law. For a fully accommodating sphere with
$R\ll\ell_{\rm g}$, Epstein drag at fixed pressure gives
$\mu_{\rm E}\propto\sqrt T$ if the surface follows the local gas
temperature \cite{Epstein1924}. Thus $b=a/2$ at leading order.
The factor $1/2$ is the temperature sensitivity of the kinetic mobility,
not the logarithmic slope of the continuum gas viscosity.
For a $100\,\mathrm{nm}$ silica-density sphere, a $1\,\mathrm{mm}$
wavelength, $300\,\mathrm K\pm5\,\mathrm K$, and dry air at
$1\,\mathrm{kPa}$, the conditional memoryless response has
$q=1.50\times10^{-5}$, a reversal near $17.3\,\mathrm{Hz}$,
and a larger downstream peak near $4.21\,\mathrm{kHz}$ with
$V_{ab}=3.60\times10^{-9}\,\mathrm{m\,s^{-1}}$.
Appendix~\ref{app:realization_checks} gives the drag law,
thermophysical inputs, complete scale table, and reproducible calculation.

This improvement in a formal response does not supply a realization
of the stationary force-free bath. In a nearly isobaric ring,
mass conservation requires an oscillatory gas velocity
$u_f=-ac\cos\zeta+O(a^2)$, with amplitude
$0.0702\,\mathrm{m\,s^{-1}}$ at the response peak.
The corresponding quasistatic thermophoretic force divided by drag
has amplitude $0.0898\,\mathrm{m\,s^{-1}}$ \cite{Talbot1980}.
These are local scales, not mean currents to be added to $V$;
they identify effects that the original particle equation omits.
The surface--gas temperature equilibration estimate also has
$\omega_*\tau_T=1.16$, so the single-temperature description fails
near the largest response \cite{Millen2014}.
Reducing pressure to $10\,\mathrm{Pa}$ raises $q$ to about $0.15$
but gives $k\ell_{\rm g}=4.27$, outside the local-temperature regime.
We therefore regard weaker gas damping as a conditional comparison,
not as an experimentally established or fully consistent realization.

\emph{What a memory extension would require.}
Hydrodynamic memory can be incorporated consistently by deriving both
the drag kernel and the random force from fluctuating hydrodynamics
\cite{Falasco2016}. At uniform temperature the stationary two-sided force-noise spectrum
obeys
\begin{equation}
 S_{\eta_H}(\omega)=2\kb T_0\operatorname{Re}\widehat\gamma(\omega).
 \label{eq:colored_fdt_check}
\end{equation}
Keeping white noise while inserting Eq.~\eqref{eq:hydro_drag} into the
friction would violate this equilibrium check.
In the traveling nonisothermal problem, eliminating the fluid generally
produces a two-time kernel and a two-time noise covariance, both
dependent on the thermal field and boundaries.
Their modulation cannot be inferred by replacing $r$ with a complex
frequency-dependent number in Eq.~\eqref{eq:Im}.
Appendix~\ref{app:realization_checks} states the missing specification.
The current model establishes an analytic benchmark, while persistence
of its reversal in such a fluid remains an unresolved extension.

There is a further observational constraint even within the ideal model.
Using $D_0$ as the weak-modulation diffusion baseline, a single long
trajectory has drift signal comparable to its diffusive displacement
only after a time of order $2D_0/V^2$. This is an order-of-magnitude
sampling estimate, not a computed finite-mass effective diffusivity.
At the large positive response this is approximately
$5.8\times10^9\,\mathrm s$ for water case I and
$2.0\times10^9\,\mathrm s$ for the gas example.
Independent particles can reduce the statistical time in proportion to
their number, but these estimates explain why an accessible reversal
frequency alone is not an adequate experimental criterion.
None of the liquid or gas scale comparisons presented here demonstrates
a complete material realization with all omitted effects controlled.

In this section, we verify the analytical predictions with stationary
Kramers solutions, direct Langevin trajectories, and the full
water-viscosity law, and we estimate the dimensional scales of a
physical realization. Both current directions and the reversal are
confirmed numerically, whereas the small drift, fluid memory, thermal
forces, and solvent motion limit a material realization.

\section{Summary and Conclusion}
\label{sec:conclusion}

In this work, we present a comprehensive analytical and numerical
investigation of Brownian transport driven by a single traveling
temperature wave on a flat mechanical landscape. We derive the exact
no-current conditions, the overdamped sign theorem, the inertial
reversal theorem, and the heat, entropy-production, and
entropy-extraction rates of the pump, and we test these predictions
with stationary solutions and direct Langevin trajectories.

A single traveling temperature field can drive a Brownian particle
around a flat ring when the medium's viscosity depends on temperature.
For a liquid with decreasing viscosity, the hotter region has lower
friction and higher mobility. The thermal field therefore supplies
both environmental variations. The absence of a mechanical potential
or applied force does not remove the external drive: the nonuniform
temperature pattern must be maintained and translated.

The exact relation
$V=F/\bar\gamma+c[1-\langle\gamma\rangle_p/\bar\gamma]$
gives a common physical interpretation of the results.
Static friction prevents sustained force-free transport under arbitrary
bounded thermal modulation. This condition does not hold when
$\gamma=\gamma[T(x,t)]$ travels with the temperature.
For an increasing affine mobility, the overdamped sign identity proves
that the particle samples above-average friction and moves against
the wave at every allowed amplitude. A general smooth decreasing
viscosity has the same upstream quadratic response, although the
all-amplitude proof requires the stated affine hypothesis.

Inertia changes the phase of the density response and can reverse
this friction overlap. The Gaussian calculation proves opposite
low- and high-frequency signs of the quadratic thermal response at
every positive mass. In the small-$q$ limit, reversal occurs near
$\sqrt{2\lambda r/3}$, while the limiting downstream peak lies
at a frequency of order $r$. With velocity normalized by
$s_\eta a^2D_0k$, its limiting peak is $0.3157458$, compared with the
largest overdamped magnitude $1/4$.
This comparison fixes the material slope, temperature amplitude,
$D_0$, and $k$, and optimizes frequency in each response regime.
It is not an all-amplitude speed bound.

The numerical evidence has two complementary levels. The
direct Langevin trajectories use the exact one-field constitutive
benchmark $\eta(T)=\eta_0T_0/T$ and confirm both current directions
at the stated finite amplitudes. Separate stationary calculations
use the full IAPWS water-viscosity correlation and retain the reversal.
The latter are constitutive tests of the prescribed-bath model,
not measurements or demonstrations of a feasible aqueous experiment.
Neither a finite frequency scan nor the response sign theorem proves
that the reversal is unique.

The same underdamped dynamics determine the heat and entropy rates.
Kinetic energy passes between regions at different temperatures even
when net particle displacement or net absorbed heat vanishes.
The known entropic anomaly \cite{Celani2012,Bo2013,Birrell2018}
therefore remains in the small-mass entropy balance.
For the single-wave family with $s_\eta>0$, the leading overdamped
cost is minimized at $|\Omega|=1/\sqrt3$ and equals
$\sqrt3\,\kb k/s_\eta$. An independently adjustable relative phase
would allow the lower comparison value
$\sqrt2\,\kb k|a/b|$, but that control is not supplied by the
viscosity law. Neither value is a bound at arbitrary inertia.
At a current reversal, entropy production remains positive while
$|V|$ vanishes, so the cost per net displacement diverges.
Under a load, the same current and entropy balances determine the stall
force, the extracted power, and a strict thermal-conversion bound.

The contribution is the specific mathematical contrast between a
fixed overdamped direction and an inertia-induced reversal under
the same constitutively linked thermal protocol, together with its
frequency scales and thermodynamic cost. The comparison connects
these results within one protocol while respecting the established
precedents for potential-free pumping, inertial reversal, and entropy
anomalies.

The physical estimates delimit this conclusion. Ordinary colloids
in water have extremely small predicted downstream velocities.
Greater density contrast and weaker gas damping improve selected
time scales, but sedimentation, thermal forces, nonlocal gas transport,
fluid motion, and memory introduce competing effects.
An accessible drive frequency alone does not ensure a measurable
current. A hydrodynamic extension needs a compatible memory kernel,
noise covariance, and heat description for the nonuniform driven
medium. Until these are specified, the results apply to the stated
memoryless dynamics. The exact identities, explicit response
integrals, and reproducible calculations provide a quantitative
reference for a physical realization that satisfies those assumptions.

\section*{Data and Code Availability}

The source package contains the REV\TeX\ manuscript, bibliography,
nine figures in vector PDF and PNG formats, stationary and response
solvers, and direct Langevin code with recorded seeds and pair-level
samples. It includes the convergence data, independent scalar-response
and boundary-value checks, occupation-friction data, and physical-scale
scripts. The single-wave checks add an independent boundary-value
verification of the full IAPWS overdamped state and small-amplitude
checks of constitutively linked current, cost, load, and efficiency.
All figures and source files are included with the manuscript.
The README gives the commands, units, and parameters required to
reproduce each calculation. The trajectory results are the eight
recorded runs described in the numerical section; the dimensional
comparisons are evaluations of the response formulas.

\begin{acknowledgments}
I would like to thank Mulu Zebene and Asfaw Taye for their constant
encouragement.
\end{acknowledgments}

\appendix

\section{Scalar response representations}
\label{app:current}

The time integral in Eq.~\eqref{eq:Im} has two useful exact scalar
representations. For a fixed constitutive law, its quadratic thermal
current is obtained from Eq.~\eqref{eq:viscosity_response}; the
auxiliary mixed response follows from Eq.~\eqref{eq:finitecurrent}. Put $u=e^{-rt}$, so
$t=-\ln u/r$ and $\dd t=-\dd u/(ru)$. With $q=\lambda/r>0$,
the real exponential becomes
\[
 \exp\!\left[-\lambda\left(t-\frac{1-e^{-rt}}r\right)\right]
 =e^q u^q e^{-qu},
\]
and the oscillatory factor is $u^{-\ii\omega/r}$. Reversing the
integration limits gives
\begin{equation}
 \boxed{I_m=\frac{e^q}{r}\int_0^1
 (1-u)^2u^{q-1-\ii\omega/r}e^{-qu}\,\dd u,
 \qquad q=\lambda/r.}
 \label{eq:finiteinterval}
\end{equation}
The integral is absolutely convergent: near $u=0$ its magnitude is
bounded by a constant times $u^{q-1}$, and near $u=1$ the factor
$(1-u)^2$ vanishes.

Expand $e^{-qu}=\sum_{n=0}^{\infty}(-q)^nu^n/n!$.
For fixed $q>0$ this series is uniformly absolutely convergent on
$[0,1]$, and the remaining endpoint weight is integrable. We may
therefore integrate term by term. If $z=q+n-\ii\omega/r$, then
$\operatorname{Re}z>0$ and
\[
 \int_0^1(1-u)^2u^{z-1}\,\dd u
 =\int_0^1(u^{z-1}-2u^z+u^{z+1})\,\dd u
 =\frac1z-\frac2{z+1}+\frac1{z+2}.
\]
Using $q=\lambda/r$ in the resulting denominators yields
\begin{align}
 I_m=e^{\lambda/r}\sum_{n=0}^{\infty}
 \frac{(-\lambda/r)^n}{n!}
 \bigg[&\frac1{\lambda+nr-\ii\omega}
 -\frac2{\lambda+(n+1)r-\ii\omega}\nonumber\\
 &+\frac1{\lambda+(n+2)r-\ii\omega}\bigg].
 \label{eq:series}
\end{align}
This series is exact for every positive $q$. At large $q$, cancellation
between terms can reduce its numerical accuracy even though the
series converges mathematically. The integral and the independently
solved velocity-response equation provide complementary numerical
checks. The three fractions retained in Sec.~\ref{sec:inertia} are
the leading small-$q$ contribution; that section bounds the omitted
part before taking a frequency-dependent limit.

\section{Finite-mass entropy response}
\label{app:entropyresponse}

We provide the velocity-response calculation behind
Eq.~\eqref{eq:finiteep}. The first-order viscosity perturbation
multiplies the equilibrium Maxwell operator and vanishes; hence the
temperature response is unchanged when $\gamma$ is constrained to
be $\gamma[T(x,t)]$. Set $u=v/\sigma$ and
$\widehat f(v)=M(v)\psi(u)$ in Eq.~\eqref{eq:resolvent}.
The complex response obeys the ordinary differential equation
\begin{equation}
 -r \psi''+ru \psi'+\ii(k\sigma u-\omega)\psi=r(u^2-1).
 \label{eq:hresponse}
\end{equation}
A prime in this appendix denotes differentiation with respect to $u$.
With unit-Gaussian expectation $\mathbb E_G$, define the raw
probabilists' Hermite coefficients by
\[
 \psi(u)=\sum_{n\ge0}h_n\He_n(u),\qquad
 h_n=\frac1{n!}\mathbb E_G[\He_n\psi],\qquad
 \mathbb E_G[\He_n\He_\ell]=n!\delta_{n\ell}.
\]
The identities
$(\partial_u^2-u\partial_u)\He_n=-n\He_n$ and
$u\He_n=\He_{n+1}+n\He_{n-1}$ convert
Eq.~\eqref{eq:hresponse} into
\begin{equation}
 (nr-\ii\omega)h_n+\ii k\sigma[h_{n-1}+(n+1)h_{n+1}]
 =r\delta_{n2},\qquad h_{-1}=0.
 \label{eq:hermiteresponse}
\end{equation}
The orthonormal numerical coefficients are $c_n=\sqrt{n!}\,h_n$;
in particular $h_2=c_2/\sqrt2$. This distinction fixes the factors
of two in the kinetic moments and entropy response.

For the entropy calculation, multiply Eq.~\eqref{eq:hresponse}
by $\psi^*$, integrate against the unit Gaussian, and take real parts.
The streaming term is purely imaginary, while Gaussian integration
by parts yields
\begin{equation}
 r\mathbb E_G|\psi'|^2
 =r\operatorname{Re}\mathbb E_G[(u^2-1)\psi^*]
 =2r\operatorname{Re}h_2.
\end{equation}
A second integration by parts gives
$\mathbb E_G[u\psi']=\mathbb E_G[(u^2-1)\psi]=2h_2$.
Therefore
\[
 \mathbb E_G|\psi'-u|^2
 =\mathbb E_G|\psi'|^2-2\operatorname{Re}\mathbb E_G[u\psi']+1
 =1-2\operatorname{Re}h_2.
\]
This proves the equality of the two quadratic forms in
Eq.~\eqref{eq:finiteep}. It also proves strict positivity when
$m>0$ and $k>0$. If the norm vanished, then $\psi'=u$ and
$\psi=u^2/2+C$. Equation~\eqref{eq:hresponse} would retain the
nonzero cubic term $\ii k\sigma u^3/2$, which is impossible.

A scalar expression supplies a calculation independent of Hermite
truncation. For the unperturbed stationary Gaussian velocity process,
write $s_t=e^{-rt}$ and introduce
\begin{equation}
 z_t^2=\frac{\lambda}{r}(1-s_t)^2,\qquad
 \Phi(t)=\lambda\left[t-\frac{1-s_t}{r}\right].
 \label{eq:entropygaussianvariables}
\end{equation}
The dimensionless mass remains $q=\lambda/r$; $z_t$ is a distinct
time-dependent velocity--displacement correlation. The two endpoint
velocities have covariance $s_t$, and each has covariance $z_t$
with $kZ_t$. Under the Gaussian factor $e^{-\ii kZ_t}$ their shifted
means are both $-\ii z_t$, while their covariance remains $s_t$.
The fourth-moment identity is consequently
\begin{equation}
 \mathbb E\!\left[(u_0^2-1)(u_t^2-1)e^{-\ii kZ_t}\right]
 =e^{-\Phi(t)}[2s_t^2-4s_tz_t^2+z_t^4].
\end{equation}
Multiplying by the thermal source factor and the projection onto
$\He_2$ gives
\begin{equation}
 \boxed{h_2=\frac r2\int_0^\infty
 e^{-\Phi(t)+\ii\omega t}
 [2s_t^2-4s_tz_t^2+z_t^4]\,\dd t.}
 \label{eq:h2integral}
\end{equation}
Both the polynomial and its defining correlations use $z_t$;
substituting the fixed dimensionless mass $q$ for $z_t$ would give
an incorrect response.

At fixed $\omega,k$ and large $r$, expansion of this integral, or
of the moment hierarchy, yields
\begin{equation}
 1-2h_2=\frac{\lambda}{2r}
 \frac{1-\Omega^2-4\ii\Omega}{1-\ii\Omega}+o(r^{-1}).
 \label{eq:h2smallmass}
\end{equation}
The real part of the displayed fraction is
$(1+3\Omega^2)/(1+\Omega^2)$, which gives
Eq.~\eqref{eq:weakphysicalcost}. At fixed $m>0$ and $k$, the
integrand in Eq.~\eqref{eq:h2integral} is integrable, so its Fourier
transform tends to zero as $|\omega|\to\infty$. The quadratic
entropy coefficient then tends to $\kb r/2$.

\section{Transport-cost bounds and supplementary optimization}
\label{app:costdetails}

The equality conditions in Eq.~\eqref{eq:grambound} clarify its scope.
Equality in the position minimization requires
$j=(Tp/\gamma)(\alpha+\beta\gamma)$. Equality in the preceding
velocity Cauchy--Schwarz step requires $\Jir/f$ to be independent
of velocity at each position. Equation~\eqref{eq:Jir} then gives
\[
 f(x,v)=p(x)\sqrt{\frac{m}{2\pi\theta(x)}}
 \exp\!\left[-\frac{m(v-j/p)^2}{2\theta(x)}\right].
\]
Thus the local velocity distribution would have to be a shifted
Maxwellian at the prescribed temperature. The full stationary
Kramers equation supplies additional requirements, so the bound does
not establish that such an equality state is dynamically attainable.

The denominator has a useful variance interpretation. Introduce the
normalized positive weight $\rho_\gamma=\gamma Tp/C$. Then
\begin{equation}
 A-\frac{B^2}{C}
 =C\left[\langle\mu^2\rangle_{\rho_\gamma}
          -\langle\mu\rangle_{\rho_\gamma}^2\right].
\end{equation}
For a weak temperature wave the zeroth-order weight is uniform.
The constitutive expansion
$\mu/\mu_0=1+s_\eta a\cos(ky)+O(a^2)$ therefore gives
\begin{equation}
 A-\frac{B^2}{C}
 =\frac{T_0s_\eta^2a^2}{2\gamma_0}+o(a^2).
\end{equation}
For the auxiliary independently imposed mobility this is instead
$T_0b^2/(2\gamma_0)+o(b^2)$ along a fixed common-amplitude ratio.
Friction modulation enters the transport constraint through a
positive occupation-weighted mobility variance.

The main text separates the viscosity-locked minimum from the
auxiliary adjustable-phase benchmark. The following finite-amplitude
check concerns only that larger control family, since its nonzero
phase cannot be imposed through instantaneous $\mu(T)$ alone.
A numerical stationary calculation at $a=b=0.03$ finds a local minimum
near the adjustable-phase response optimum at
\[
 \Omega=0.99983510,\quad \phi=0.78571287,\quad
 \frac{\mathcal C}{\kb k}=1.41425671.
\]
Its anomalous fraction is $0.49988861$. The current is
$-0.00031822069$ in units $D_0k$, and the regular and anomalous
rates are $0.00022507300$ and $0.00022497274$ in units $\kb\lambda$.
These values come from the full overdamped stationary equation and
its physical small-mass heat balance. They verify the leading optimum
without converting it into a finite-amplitude lower-bound theorem.

At finite mass, fixed-frequency coefficients determine the physical
one-wave cost through Eq.~\eqref{eq:singlewave_finitecost}, and the
auxiliary phase comparison through Eq.~\eqref{eq:Cfinite_new}.
At small positive frequency,
$H=-D_0kI_m(0)\omega+O(\omega^2)$ and
$\mathcal E_p(m,0)>0$. The viscosity-locked cost and the auxiliary phase-optimized cost
therefore diverge as $1/\omega$. This statement is not intended for
every fixed phase: at $\phi=\pi/2$, for example, the leading
projected current can be of order $\omega^2$.
Using the high-frequency current expansion and
$\mathcal E_p\to\kb r/2$ gives
\begin{equation}
 \mathcal C_2^m\sim
 \frac{\kb\omega^3}{6s_\eta D_0kr^2},\qquad
 \min_\phi\mathcal C_{2,\rm aux}^m\sim
 \frac{\kb|a/b|\omega^2}{2D_0kr}.
 \label{eq:costhighfrequency}
\end{equation}
At every aligned-current zero the positive entropy coefficient
makes the cost diverge. If the zero is simple, the divergence is
proportional to the inverse distance from that frequency. A
continuous current lobe bounded by such divergences has an interior
cost minimum; this observation does not imply uniqueness of either
its minimum or the number of current reversals.

Numerical response calculations resolve the following examples.
For the aligned rows,
$\widehat{\mathcal C}=s_\eta\mathcal C_2^m/(\kb k)$.
The last row is an auxiliary phase-adjusted benchmark, normalized as
$\widehat{\mathcal C}=\mathcal C_{2,\rm aux}^m/(\kb k|a/b|)$.
The two normalizations coincide when $|a/b|=1/s_\eta$.
Here $q$ and $\Omega$ are dimensionless mass and frequency.
\begin{center}
\begin{tabular}{cccc}
$q$ & Phase constraint & $\Omega$ & $\widehat{\mathcal C}$\\
\hline
$0.1$ & $\phi=0$, upstream & $0.5014133$ & $1.8598063$\\
$0.1$ & $\phi=0$, downstream & $7.2670377$ & $3.2009204$\\
$1$ & $\phi=0$, downstream & $1.9788929$ & $1.3647647$\\
$1$ & $\phi=2.5303490\pmod\pi$ & $1.7004371$ & $1.2174184$
\end{tabular}
\end{center}
The frequency searches use
$\min(10^{-4},10^{-4}/\sqrt q)\le\Omega
\le\max(100,100/\sqrt q)$, with reversal brackets separated before
aligned-branch refinement. The auxiliary phase-adjusted values use the
analytic maximizing phase $\arg H$ modulo $\pi$; this is not an
additional control of the temperature-only protocol.
These are numerically resolved response optima on the stated search
ranges. They are not finite-amplitude performance limits or analytic
certificates of a global optimum over all protocols.

For the fixed-$\Omega=1$, $\phi=0$ mass search, 400 equally spaced
points in $\ln q\in[-9,10]$ were followed by local refinement of
the resolved minima. The downstream result is
$q=3.9453756$, $\widehat{\mathcal C}=1.0497804$.
An additional two-parameter local search with aligned phase
finds $q=42.39044$, $\Omega=0.29879282$, and
$\widehat{\mathcal C}=0.95811865$. This local result is not a
proof of a universal optimal mass. The scalar series or Gaussian
quadrature and the independent Hermite response agree at the six
verification points included with the numerical data to absolute differences below $5\times10^{-16}$
in the velocity response and $6\times10^{-14}$ in the entropy
coefficient, in the numerical units used by the code.

The large-mass limit explains why the operating constraints matter.
Hold $D_0,k,\gamma_0$ fixed, let $r/\lambda\to0$, and set
$\omega=s_\omega\sqrt{\lambda r}$ with fixed $s_\omega>0$.
The substitution $u=t\sqrt{\lambda r}$ in Eq.~\eqref{eq:Im}
gives
\begin{align}
 I_m&\sim\frac{\sqrt r}{\lambda^{3/2}}G_2(s_\omega),
 &G_2(s_\omega)&=\int_0^\infty
 u^2e^{-u^2/2}e^{\ii s_\omega u}\,\dd u,\nonumber\\
 \operatorname{Re}G_2(s_\omega)
 &=\sqrt{\pi/2}(1-s_\omega^2)e^{-s_\omega^2/2},
 &\mathcal E_p(m,\omega)&\sim\frac{\kb r}{2}.
 \label{eq:largemasscostresponse}
\end{align}
The real part follows by differentiating the Gaussian cosine
transform twice. Thus the viscosity-locked cost, normalized by
$\widehat{\mathcal C}=s_\eta\mathcal C_2^m/(\kb k)$, has the limit
\begin{equation}
 \widehat{\mathcal C}\longrightarrow
 \frac1{\sqrt{\pi/2}\,s_\omega|1-s_\omega^2|
                        e^{-s_\omega^2/2}}.
 \label{eq:largemasscost}
\end{equation}
The logarithmic derivative of the denominator vanishes when
$1-4s_\omega^2+s_\omega^4=0$. Its upstream and downstream branch
minima are therefore at $s_\omega^2=2-\sqrt3$ and $2+\sqrt3$,
with costs $2.4074487$ and $0.9769719$, respectively.
The current and entropy production both decrease in proportion to
$r$ on this scaling. Their finite ratio alone does not select a
useful finite speed or mechanical output.

\section{Gross heat and efficiency at maximum power}
\label{app:weakoutput}

We spell out the local heat expansion used in Sec.~\ref{sec:cost}.
Insert the first-order density and current into
Eq.~\eqref{eq:heatlimit}. In units of the common complex amplitude
$a\theta_0\lambda/(2L)$, the kinetic-energy storage, convective
energy flux, and conductive energy flux contribute respectively
\[
 -\frac{\Omega^2}{1-\ii\Omega},\qquad
 -\frac{3\ii\Omega}{1-\ii\Omega},\qquad 1.
\]
Their sum is $(1-\Omega^2-4\ii\Omega)/(1-\ii\Omega)$, which
proves Eq.~\eqref{eq:weaklocalheat}. Its modulus squared is
\[
 \frac{(1-\Omega^2)^2+16\Omega^2}{1+\Omega^2}
 =\frac{\Omega^4+14\Omega^2+1}{1+\Omega^2}.
\]
For a real sinusoid with complex amplitude $C$,
$\int_0^L[\operatorname{Re}(Ce^{\ii ky})]_+\,\dd y=L|C|/\pi$.
This gives the gross absorption and release rates in
Eq.~\eqref{eq:Qplus_leading_new}. They are linear in $|a|$ at
fixed frequency, whereas their zero-load difference vanishes.

With a weak load, $P_{\rm out}=-F(V_2+\mu_0F)$ to leading order.
The condition $\partial_FP_{\rm out}=-V_2-2\mu_0F=0$ gives
Eq.~\eqref{eq:weakpower}. For the temperature-only overdamped family,
$V_2=-s_\eta a^2D_0kW_0/2$, where $W_0=\Omega/(1+\Omega^2)$.
Since $(D_0k)^2/\mu_0=\theta_0\lambda$,
\begin{equation}
 P_{\rm max}\simeq\frac{s_\eta^2a^4\theta_0\lambda}{16}W_0^2.
 \label{eq:weakmaxpowerexplicit}
\end{equation}
Dividing by the first-order gross heat gives
Eq.~\eqref{eq:singlewave_etaMP}. The auxiliary controlled-mobility
calculation has $V_{ab}=-abD_0kW/2$ and
$P_{\rm max,aux}\simeq a^2b^2\theta_0\lambda W^2/16$,
which yields Eq.~\eqref{eq:etaMP_new}.
These expansions hold at fixed nonzero frequency and nonzero
leading current before the amplitude tends to zero; near a response
zero, higher-order transport terms require separate attention.
The half-stall and efficiency formulas are not exact finite-amplitude
load relations.

The finite-mass heat response follows directly from two Gaussian
moments. With $h_0=\mathbb E_G\psi$, the first-order amplitudes of
$p$ and $M_2$ are $ah_0/L$ and
$a\sigma^2(h_0+2h_2)/L$, respectively. The local thermal energy
term in Eq.~\eqref{eq:localheat} has amplitude
$a\sigma^2(1+h_0)/L$. The density contribution $h_0$ cancels,
giving
\begin{equation}
 q_{{\rm in},(1)}=
 \frac{a\theta_0r}{L}\operatorname{Re}[(1-2h_2)e^{\ii ky}],\qquad
 Q_{+,(1)}=\frac{|a|\theta_0r}{\pi}|1-2h_2|.
 \label{eq:finite_heat_leading_new}
\end{equation}
The first-order friction perturbation multiplies a vanishing
zeroth-order heat imbalance, so it contributes no extra term here.
The complex phase of the kinetic-temperature mismatch determines
$Q_+$. Its real part instead gives the entropy coefficient:
expanding $T^{-1}=T_0^{-1}(1-a\cos ky)+O(a^2)$ in
$\hd=-\int q_{\rm in}/T$ yields
$\dot h_{d,(2)}=\kb a^2r\operatorname{Re}(1-2h_2)/2$.
The second-order unweighted heat integrates to zero at zero load,
by the exact first law. This independently recovers
Eq.~\eqref{eq:finiteep}.

For the temperature-only protocol,
$V_2^m=s_\eta a^2\operatorname{Re}H/2$. Its leading maximum power is
$s_\eta^2a^4(\operatorname{Re}H)^2/(16\mu_0)$.
Dividing by Eq.~\eqref{eq:finite_heat_leading_new} gives
Eq.~\eqref{eq:singlewave_finiteetaMP}. The auxiliary independently
controlled profile instead has
$V_{ab}^m=ab\operatorname{Re}(e^{-\ii\phi}H)/2$, and therefore
\begin{equation}
 \eta_{\rm MP,aux}^{m}\simeq
 \frac{\pi|a|b^2[\operatorname{Re}(e^{-\ii\phi}H)]^2}
 {16D_0r|1-2h_2|}.
 \label{eq:finiteetaMP}
\end{equation}
Setting $b=s_\eta a$ and $\phi=0$ recovers the one-wave formula.
Equation~\eqref{eq:h2smallmass} and the overdamped limit of $H$
give Eqs.~\eqref{eq:singlewave_etaMP} and \eqref{eq:etaMP_new}
in their respective control families.
The numerator is a mechanical power of fourth amplitude order,
while the gross heat denominator is first order. The resulting
third-order efficiency concerns conversion at the particle.
For the one-wave family it excludes the energy required to maintain
the temperature field and the surrounding fluid; independent mobility
control in the auxiliary model would require its own accounting.

\section{Effective diffusion and the transformed density equation}
\label{sec:diffusion}

Directed motion does not eliminate diffusion.
An exact computable overdamped representation follows from a periodic
cell problem. In the wave frame, define
\begin{equation}
 b_{\rm rel}(y)=F\mu(y)+\theta(y)\mu'(y)-c,\qquad
 v_{\rm rel}=V-c.
\end{equation}
Let the periodic corrector $\chi$ satisfy
\begin{equation}
 b_{\rm rel}\chi'+D\chi''=v_{\rm rel}-b_{\rm rel},\qquad
 \int_0^L\chi p\,\dd y=0.
 \label{eq:cell}
\end{equation}
The right-hand side has zero stationary average, so the equation is
solvable. It\^o's formula for $X_t+\chi(X_t-ct)$ gives drift $V$
and noise amplitude $\sqrt{2D}(1+\chi')$.
The bounded corrector does not change the asymptotic variance.
Therefore
\begin{equation}
 \boxed{D_{\rm eff}
 =\lim_{t\to\infty}\frac{\operatorname{Var}(X_t-X_0)}{2t}
 =\int_0^LD(y)[1+\chi'(y)]^2p(y)\,\dd y.}
 \label{eq:diffusion}
\end{equation}
This determines the overdamped spreading without a weak-amplitude
expansion. A finite-mass diffusivity requires the corresponding
phase-space cell problem and is not evaluated here.

There is a useful connection to time-modulated diffusion. At zero
force, the change of variable $u=\kb Tp$ gives
\begin{equation}
 \partial_t\left(\frac{u}{\kb T}\right)
 =\partial_x(\mu\partial_xu).
 \label{eq:capacity_mapping}
\end{equation}
It resembles diffusion with time-dependent storage and conductance,
as studied in thermal nonreciprocity \cite{Torrent2018,Li2022}.
The precise derivative matters: $\partial_t(Cu)$ differs from
$C\partial_tu$ when $C$ varies. Here $C=1/(\kb T)$ is a transformed
statistical weight, not solvent density or material heat capacity.
For a physical density modulation, mass conservation introduces
fluid convection, which can restore two-port thermal reciprocity under
the assumptions analyzed by Li \emph{et al.} \cite{Li2022}.
The externally driven ring-particle current does not contradict that
result. The formal connection does not remove the energy or fluid-motion
costs of maintaining the environmental profiles.

\section{Fourier--Hermite calculation and numerical checks}
\label{app:numerics}

In numerical units $\kb=T_0=\gamma_0=k=1$, write
\begin{equation}
 f(y,v)=\frac{M(v)}{L}
 \sum_{\ell=-N_x}^{N_x}\sum_{n=0}^{N_v-1}
 c_{\ell n}e^{\ii\ell y}\frac{\He_n(v/\sigma)}{\sqrt{n!}},
 \qquad c_{00}=1.
 \label{eq:spectral}
\end{equation}
Let $g_\ell$ be the Fourier coefficients of $\gamma(y)$.
For the exact reciprocal mobility,
\begin{equation}
 g_\ell=\frac{\rho^{|\ell|}e^{\ii\ell\phi}}{\sqrt{1-b^2}},
 \qquad \rho=-\frac{b}{1+\sqrt{1-b^2}},
 \qquad
 t_\ell=\frac a2(g_{\ell-1}+g_{\ell+1}).
 \label{eq:gcoeff}
\end{equation}
The stationary Kramers equation gives
\begin{align}
 0={}&\ii\ell\omega c_{\ell n}
 -\ii\ell\sigma
       [\sqrt n\,c_{\ell,n-1}+\sqrt{n+1}\,c_{\ell,n+1}]
 +\frac{F}{m\sigma}\sqrt n\,c_{\ell,n-1}\nonumber\\
 &-rn\sum_jg_{\ell-j}c_{jn}
 +r\sqrt{n(n-1)}\sum_jt_{\ell-j}c_{j,n-2}.
 \label{eq:spectralmatrix}
\end{align}
Terms with inadmissible Hermite indices vanish.
The $(0,0)$ row is replaced by normalization.
The complex coefficients obey the required conjugacy relation,
and reconstructed moments are real.
In particular,
\begin{align}
 p(y)&=\frac1L\sum_\ell c_{\ell0}e^{\ii\ell y},\nonumber\\
 j(y)&=\frac{\sigma}{L}\sum_\ell c_{\ell1}e^{\ii\ell y},\nonumber\\
 M_2(y)&=\frac{\sigma^2}{L}\sum_\ell
       (c_{\ell0}+\sqrt2c_{\ell2})e^{\ii\ell y}.
 \label{eq:reconstructed}
\end{align}
No moment closure or weak-amplitude expansion enters this
finite-dimensional stationary solve.
It is a spectral approximation to the full finite-amplitude equation.
For a general viscosity law, the coefficients $g_\ell$ are obtained by
Fourier quadrature and $t_\ell$ are the coefficients of
$\gamma(y)[T(y)/T_0-1]$. The matrix structure is unchanged.

For the four finite-amplitude cases with $a=b=0.2$ reported in
Table~\ref{tab:currents}, increasing
$(N_x,N_v)$ through $(8,28)$, $(12,44)$, and $(16,60)$
changes $V$ by less than $10^{-15}$ and $\hd$ by less than
$10^{-14}$.
These checks concern the reported parameter values, not every
possible amplitude or mass.
Normalization, global momentum, and the first law are checked
independently in the supplied output.

The positive quadratic entropy expression is also evaluated directly
by spatial quadrature and Gaussian velocity quadrature, separately from
Eq.~\eqref{eq:hd}.
Tiny negative Hermite-tail contributions are excluded and their
weighted mass is recorded: it is below $3\times10^{-28}$ for these
checks. This is a numerical consistency check, not a proof of global
positivity of a truncated Hermite representation.
The two entropy expressions agree within $3.0\times10^{-15}$.

For the response calculation, the orthonormal coefficients are
$c_n=\sqrt{n!}\,h_n$, so the tridiagonal off-diagonals are
$\ii k\sigma\sqrt{n+1}$ and the source is $r\sqrt2$ at $n=2$.
The current from this independent Hermite solve agrees with the
scalar integral in Eq.~\eqref{eq:Im} within
$3\times10^{-12}$ over the tested masses and frequencies.
The overdamped Fourier solution agrees with direct first-order
quadrature within $1.2\times10^{-13}$ for the supplied examples.
All-amplitude sign-identity residuals are checked only where the
identity applies, namely $F=0$ and $\phi=0$ or $\pi$.

\section{Stationary values and supplementary numerical comparisons}
\label{app:stationaryvalues}

We collect stationary values and additional numerical comparisons.
All quantities in this appendix use $\kb=T_0=\gamma_0=k=1$;
the numerical mass equals the dimensionless inertia $q$.

\begin{table}[tbp]
 \centering
 \caption{Finite-amplitude stationary currents.
 Overdamped entries use the full stationary equation.
 Inertial entries use the full Kramers equation.
 The two $q=0.1$ entries demonstrate a frequency-driven reversal
 without changing the potential, phase, or amplitudes.}
 \label{tab:currents}
 \begin{tabular}{lrrrrr}
 \toprule
 Regime & $a$ & $b$ & $\phi$ & $\omega$ & $V$\\
 \midrule
 Overdamped &0.2&0.2&0&1&$-0.009833719$\\
 Overdamped &0.6&0.5&0&1&$-0.064211112$\\
 Overdamped &0.6&0.5&$\pi$&1&$+0.074392811$\\
 $q=0.1$ &0.2&0.2&0&1&$-0.007894307$\\
 $q=0.1$ &0.2&0.2&0&4&$+0.005045724$\\
 $q=1$ &0.2&0.2&0&0.2&$-0.002669300$\\
 $q=1$ &0.2&0.2&0&2&$+0.006229502$\\
 \bottomrule
 \end{tabular}
\end{table}

For the $q=0.1$ reversal in Table~\ref{tab:currents},
the physical entropy rates are
\begin{equation}
 \ep=\hd=
 \begin{cases}
 0.02047396,&\omega=1,\\
 0.02981326,&\omega=4.
 \end{cases}
 \label{eq:numericalentropy}
\end{equation}
The net heat rate is zero to numerical precision in both unloaded
states. The nonnegative quadratic entropy expression and the independent
heat-weighted extraction expression agree within $3.0\times10^{-15}$
for the tested cases.

The response zero at $m=0.1$ is $\omega=2.614811$.
This is a zero of the mixed coefficient, not an assertion that a
finite-amplitude current has exactly that zero.
At $m=1$, the corresponding response zero is $0.876805$.

For the finite-amplitude overdamped engine with $a=0.6$, $b=0.5$,
$\omega=1$, and $\phi=0$, the calculated values are
\begin{align}
 F_{\rm st}&=0.07282852,\qquad
 F_{\rm max\,power}=0.03639815,\nonumber\\
 P_{\rm max}&=0.001168113,\qquad
 V(F_{\rm max\,power})=-0.03209266.
 \label{eq:loadnumbers}
\end{align}
At this operating point the regular small-mass thermodynamics gives
$\ep^{\rm od}=0.11271455$,
$\ep^{\rm anom}=0.09423073$, and total
$\ep^{\rm K}\to0.20694528$.
The corresponding gross heat rates are
$Q_+\simeq0.279899$ and $Q_-\simeq0.278731$,
giving $\eta_{\rm th}=0.00417334$.
The large difference between net and gross heat is physically relevant.

A finite-mass loaded example provides a direct energy check:
at $a=b=0.2$, $m=0.1$, $\omega=1$, $\phi=0$, and $F=0.004$,
\begin{equation}
 V=-0.003973407,\quad
 P_{\rm out}=1.589363\times10^{-5},\quad
 \ep=\hd=0.02051236.
 \label{eq:loadedmass}
\end{equation}
Here $\dot Q_{\rm in}=P_{\rm out}$ within $3.0\times10^{-15}$,
$Q_+\simeq0.081443$, and
$\eta_{\rm th}=1.95151\times10^{-4}$.

The overdamped diffusion coefficients from Eq.~\eqref{eq:diffusion}
are $0.97121041$ for $a=b=0.2,\phi=0,\omega=1$,
and $0.83873862$ for $a=0.6,b=0.5,\phi=0,\omega=1$.
For the latter amplitudes at $\phi=\pi$, $D_{\rm eff}=0.91818926$.
The unmodulated reference gives $D_{\rm eff}=D_0=1$.

The full Kramers equation shifts the reversal frequency at finite
amplitudes.  Representative values are
\[
\begin{array}{c|ccc}
 &q=0.01&q=0.1&q=1\\ \hline
a=b=0.2&8.20778685&2.60801186&0.86556280\\
a=b=0.5&8.36809251&2.58278981&0.80603667
\end{array}
\]
At $q=0.001$, the corresponding roots are $25.94919769$ and
$26.59698727$, whereas the mixed-response asymptote is $25.81988897$.
The square-root frequency scale remains useful, but its weak-amplitude
prefactor is not an exact fixed-amplitude result.  At $q=0.1$, changing
$(a,b)$ from $(0.1,0.5)$ to $(0.5,0.1)$ changes the full root from
$2.61720687$ to $2.56904758$.  Thus temperature and mobility amplitudes
need not have identical higher-order effects.

For $a=b=0.5$ and $q=0.1$, optimization of the full stationary current
gives a negative minimum $-0.04851446$ at $\omega=0.64558006$ and a
positive maximum $+0.06957645$ at $\omega=9.82839247$.  The same-amplitude
overdamped current reaches its largest magnitude $0.05587112$ at
$\omega=0.82323778$.  The search intervals were $0.05\le\Omega\le2.5$ for the inertial
negative lobe, $2.7\le\Omega\le60$ for the positive lobe, and
$0.05\le\Omega\le20$ for the overdamped curve. These resolved lobe
optima are not an analytic assertion of global uniqueness.

At each bath step, heat is the kinetic-energy increment
$\delta Q=m(v_{n+1}^2-v_n^2)/2$ and entropy extraction is
$-\delta Q/T(x_{1/2},t_n+\Delta t/2)$.  At the finest step, the measured
entropy-extraction rates are $0.13552920$ and $0.25734609$, with standard
errors $0.00041514$ and $0.00057399$, respectively.  The corresponding
stationary Kramers rates are $0.13562868$ and $0.25723537$.
The coarse-step entropy bias decreases under refinement.  The sampled
net heat is compatible with zero, and the discrete heat--kinetic-energy
identity holds to approximately $2\times10^{-16}$ in the measured rates.
The moment-based Kramers entropy balance and the trajectory heat
calculation are independent evaluations.

An independent check solves the overdamped equation as a
boundary-value problem for $h=\theta p$ and the cumulative probability,
with periodic $h$ and unit normalization. For the six cases in
\texttt{final\_equation\_checks.json}, the occupation-friction identity
has residual below $1.2\times10^{-13}$. For the zero-load aligned
or opposite-phase cases, the squared-gradient sign identity has residual
below $3.7\times10^{-14}$. These checks use a different discretization
from the Fourier calculation. Figure~\ref{fig:inertia}(c,d) recomputes
the full stationary density for the two recorded trajectory parameter
sets and verifies Eq.~\eqref{eq:travelidentity} to within
$2.0\times10^{-15}$.

\section{Direct Langevin integration and uncertainty}
\label{app:trajectories}

We integrate the underdamped Langevin equation directly with a symmetric
position--Ornstein--Uhlenbeck--position splitting.  In one step, put
$x_{1/2}=x_n+v_n\Delta t/2$ and evaluate $T$ and $\gamma$ at
$(x_{1/2},t_n+\Delta t/2)$.  Then update
\[
v_{n+1}=e^{-\gamma\Delta t/m}v_n+
\sqrt{\frac{k_BT}{m}\left(1-e^{-2\gamma\Delta t/m}\right)}\,Z_n,
\qquad
x_{n+1}=x_{1/2}+v_{n+1}\Delta t/2,
\]
where the $Z_n$ are independent standard normal variables.  The local
bath step is exact for the frozen coefficients; time-step refinement
tests the splitting approximation.  We use antithetic trajectory pairs:
the two members start with reflected uniform positions and opposite
Maxwell velocities, and receive $Z_n$ and $-Z_n$.  Each member has the
correct marginal noise law.  Statistical errors are computed from the
512 independent pair means, not by counting the correlated members as
independent trajectories.

For each pair $i$, let $U_i$ be the mean of the two measured
unwrapped displacement rates. With $N_p$ independent pairs, we use
\begin{equation}
 \widehat V=\frac1{N_p}\sum_iU_i,\qquad
 {\rm SE}(\widehat V)=
 \left[\frac{\sum_i(U_i-\widehat V)^2}{N_p(N_p-1)}\right]^{1/2}.
 \label{eq:simulation_se}
\end{equation}
The reported interval is $\widehat V\pm
 t_{0.975,N_p-1}{\rm SE}(\widehat V)$. Temporal correlations within
 a trajectory are included in its integrated displacement; individual
 time steps are not treated as independent samples. The same
 pair-level estimator is used for entropy extraction. Each time-step
 run has its own recorded random seed. The source includes every
 pair-current sample, the ensemble-subset checks, and the two
 measurement-half estimates.

With zero load, the bath substep changes kinetic energy by
$\delta Q= m(v_{n+1}^2-v_n^2)/2$. The deterministic position substeps
leave kinetic energy unchanged. The sum of these heat increments
therefore equals the endpoint kinetic-energy change exactly within
floating-point accuracy. We accumulate $-\delta Q/T_{1/2}$ for bath
entropy and then divide by measurement time. The discrete identity
checks the bookkeeping of the integrator; convergence of the
physical heat and entropy estimates still requires step refinement.

\paragraph{Additional spectral checks.}
The additional full stationary solutions use Fourier orders and Hermite
counts $(N_x,N_v)=(10,44),(14,64),(18,80)$ for root checks.
For the direct-simulation targets, $(10,40)$, $(14,64)$, and $(18,80)$
give current differences below $2\times10^{-11}$ and entropy-rate
differences below $4\times10^{-11}$; the last two truncations agree
within $2\times10^{-15}$ for these observables.
Normalization, stationary continuity, mean momentum, and zero-load
energy balances are independently checked.  The response grid uses
180 Hermite terms; selected checks with 360 terms agree to the stored
double precision.  These are convergence checks for specified
observables and parameters, not global positivity or error theorems.

\section{Conditional realization estimates and the memory problem}
\label{app:realization_checks}

The supplied script \texttt{final\_realization\_estimates.py} evaluates
the convergent scalar-response series with 60-digit arithmetic and
repeats selected values at 90 digits. It reproduces the two water cases
from the main text and calculates the density and gas comparisons.
All tabulated currents are conditional values of the response coefficient.

\emph{A conditional dilute-gas comparison.}
Lower fluid density can separate particle inertia from the dynamics of
the surrounding medium, but the drag law then changes.
For a sphere small compared with the gas mean free path,
Epstein's kinetic drag is \cite{Epstein1924}
\begin{equation}
 \gamma_{\rm E}=\frac{4\pi}{3}\delta_{\rm E}R^2\rho_{\rm g}\bar v_{\rm g},
 \qquad
 \bar v_{\rm g}=\sqrt{\frac{8R_{\rm g}T}{\pi}},
 \qquad \delta_{\rm E}=1+\frac{\pi}{8}.
 \label{eq:epstein_realization}
\end{equation}
Here $R_{\rm g}$ is the gas constant per unit mass, and the stated
$\delta_{\rm E}$ assumes diffuse reflection with full thermal
accommodation and an isothermal particle surface at the local gas
temperature. At fixed gas pressure,
$\rho_{\rm g}=p_{\rm g}/(R_{\rm g}T)$, so
$\mu_{\rm E}\propto\sqrt T/p_{\rm g}$ and $b=a/2+O(a^2)$.
This produces an aligned pair to first order.
In contrast, ordinary continuum gas viscosity increases with temperature;
its Stokes mobility need not have the same alignment.

Take $R=100\,\mathrm{nm}$, $L=1\,\mathrm{mm}$,
$\rho_p=2200\,\mathrm{kg\,m^{-3}}$,
$p_{\rm g}=1\,\mathrm{kPa}$, $T_0=300\,\mathrm K$, and
$\Delta T=5\,\mathrm K$. For rounded dry-air inputs use
$R_{\rm g}=287\,\mathrm{J\,kg^{-1}K^{-1}}$,
$\eta_{\rm g}=1.85\times10^{-5}\,\mathrm{Pa\,s}$,
$\kappa_{\rm g}=0.0263\,\mathrm{W\,m^{-1}K^{-1}}$, and
$c_{p,\rm g}=1005\,\mathrm{J\,kg^{-1}K^{-1}}$;
the transport scales are consistent with the air correlations of
Ref.~\cite{Lemmon2004}.
Equation~\eqref{eq:Im}, evaluated through its convergent series, gives
Table~\ref{tab:gas_scales}. These values evaluate the stated response
coefficient under the specified constitutive assumptions.

\begin{table}[t]
\caption{Conditional dilute-gas response and validity scales for the
$100\,\mathrm{nm}$, $1\,\mathrm{kPa}$ example.
The response uses $a=1/60$, $b=a/2$, and $\phi=0$.
$\omega_*$ denotes the maximum of the positive mixed response.
The omitted flow, thermal force, and surface-temperature dynamics are
assessed in the text; this table does not establish a realization.}
\label{tab:gas_scales}
\begin{ruledtabular}
\begin{tabular}{lc}
Quantity & Calculated value\\
\hline
$\gamma_{\rm E}\ (\mathrm{kg\,s^{-1}})$ & $3.17\times10^{-13}$\\
$D_0\ (\mathrm{m^2s^{-1}})$ & $1.31\times10^{-8}$\\
$\tau_p\ (\mathrm s)$ & $2.90\times10^{-5}$\\
$q$ & $1.50\times10^{-5}$\\
$\omega_{\rm rev}/(2\pi)\ (\mathrm{Hz})$ & $17.3$\\
$\omega_*/(2\pi)\ (\mathrm{Hz})$ & $4.21\times10^3$\\
$V_{ab}(\omega_*)\ (\mathrm{m\,s^{-1}})$ & $3.60\times10^{-9}$\\
$V_{ab}(2\omega_{\rm rev})\ (\mathrm{m\,s^{-1}})$ & $4.05\times10^{-11}$\\
$\ell_{\rm g}/R,\quad k\ell_{\rm g}$ & $68.0,\quad0.0427$\\
$\omega_*\tau_{\rm coll}$ & $3.84\times10^{-4}$\\
$\alpha_{\rm g}k^2\ (\mathrm{s^{-1}})$ & $8.90\times10^4$\\
$\sqrt{2\alpha_{\rm g}/\omega_*}\ (\mathrm m)$ & $4.13\times10^{-4}$\\
\end{tabular}
\end{ruledtabular}
\end{table}

The distinction between the particle and field Knudsen numbers is
essential. The viscosity-based mean free path
$\ell_{\rm g}=2\eta_{\rm g}/(\rho_{\rm g}\bar v_{\rm g})$
is $6.80\,\mu\mathrm m$. Thus $R\ll\ell_{\rm g}$ supports kinetic
particle drag, while $k\ell_{\rm g}=0.0427$ and
$\omega_*\tau_{\rm coll}=3.84\times10^{-4}$, with
$\tau_{\rm coll}=\ell_{\rm g}/\bar v_{\rm g}$, support a slowly varying
local gas distribution as scale-separation tests.
The conductive source amplitude is approximately
$5.4\times10^6\,\mathrm{W\,m^{-3}}$; its conversion to heater power
depends on the channel and substrate geometry.
Further weakening the damping is not cost free: lowering the pressure
to $10\,\mathrm{Pa}$ at fixed $R,L$ raises $q$ to $0.150$ but also
raises $k\ell_{\rm g}$ to $4.27$. The local temperature-field and
continuum heat-conduction approximations then fail.

Even the $1\,\mathrm{kPa}$ example does not justify a stationary
force-free bath. Its wave speed at the response maximum is
$c=4.21\,\mathrm{m\,s^{-1}}$, about $0.012$ of the gas sound speed,
so a nearly uniform pressure is a natural leading approximation.
In a constant-cross-section ring, mass conservation then gives
\begin{equation}
 \rho_{\rm g}=\rho_0[1-a\cos\zeta]+O(a^2),\qquad
 \partial_t\rho_{\rm g}+\partial_x(\rho_{\rm g}u_f)=0
 \quad\Longrightarrow\quad
 u_f=-ac\cos\zeta+O(a^2),
 \label{eq:gas_expansion_flow}
\end{equation}
choosing zero first-order mean flow.
Its amplitude is $0.0702\,\mathrm{m\,s^{-1}}$.
Holding the gas density fixed instead produces a pressure wave and
requires its momentum balance to be solved. Neither choice supplies the
stationary medium assumed in Eq.~\eqref{eq:model}.

The free-molecular thermal force gives another independent scale.
Dividing the fully accommodating Waldmann limit by the same Epstein
drag yields \cite{Talbot1980}
\begin{equation}
 u_{\rm th}^{\rm qs}
 =-\frac{3}{4\delta_{\rm E}}\,\nu_{\rm g}\,\partial_x\ln T,
 \qquad \nu_{\rm g}=\eta_{\rm g}/\rho_{\rm g}.
 \label{eq:gas_thermal_force_scale}
\end{equation}
The superscript indicates a quasistatic force-to-drag ratio, not an
oscillatory mean velocity. Its amplitude is about
$0.0898\,\mathrm{m\,s^{-1}}$ in this example, far larger than both the
conditional net pump and the model's baseline flux scale
$D_0k\Delta T/T_0=1.37\times10^{-6}\,\mathrm{m\,s^{-1}}$.
The thermal force must enter a new kinetic calculation; adding its local
amplitude to a predicted net current would be incorrect.

Surface equilibration is also relevant. The collision-based estimate in
Eq.~\eqref{eq:gas_surface_thermal_time} below, with an assumed particle heat
capacity $700\,\mathrm{J\,kg^{-1}K^{-1}}$, gives
$\tau_T=4.39\times10^{-5}\,\mathrm s$ and
$\omega_*\tau_T=1.16$. The single-temperature approximation
$T_p=T_{\rm gas}$ is therefore not self-consistent at the largest
response frequency. Full accommodation can still hold for molecules
emerging at the lagged particle temperature.
When impinging and emerging gas molecules have different temperatures,
their damping and noise contributions must be distinguished
\cite{Millen2014}. The particle also has a gravitational length
$\kb T_0/(mg)=45.8\,\mu\mathrm m$ and a settling scale
$g\tau_p=2.85\times10^{-4}\,\mathrm{m\,s^{-1}}$.
Any confinement or levitation must preserve a flat longitudinal
landscape and account for walls, thermal creep, and changes to the
particle's temperature.

For the gas estimate, the number of molecules striking a sphere per
unit time is $\dot N_{\rm hit}=\pi R^2n_{\rm g}\bar v_{\rm g}$.
Under full energy accommodation, an ideal diatomic gas with equilibrated
rotation transports $3\kb(T_p-T)$ per collision, to first order in
the surface--gas temperature difference. The factor is $2\kb$ from
the translational energy of an effusive molecular flux plus $\kb$
from rotation. A spatially uniform particle surface therefore obeys
\begin{equation}
 m c_{p,p}\dot T_p
 =-G_T(T_p-T),\qquad
 G_T=3\kb\pi R^2n_{\rm g}\bar v_{\rm g},\qquad
 \tau_T=\frac{m c_{p,p}}{G_T}.
 \label{eq:gas_surface_thermal_time}
\end{equation}
This estimate assumes negligible internal thermal gradients and no
optical absorption or radiative cooling. Partial accommodation increases
the relaxation time. The assumed $c_{p,p}=700\,\mathrm{J\,kg^{-1}K^{-1}}$
is an illustrative input, not a fitted value.
For the $1\,\mathrm{kPa}$ case,
$G_T=1.47\times10^{-10}\,\mathrm{W\,K^{-1}}$ and
$\omega_{\rm rev}\tau_T=0.00477$; surface lag is small at the crossover
but becomes order unity near the larger downstream response.
The latter invalidates the identification of a single instantaneous
temperature in both the Epstein damping and the force covariance.
For example, the impinging/emerging-gas description has
$\gamma_{\rm em}/\gamma_{\rm imp}
=(\pi/8)\sqrt{T_{\rm em}/T_{\rm imp}}$ and noise temperature
$(\gamma_{\rm imp}T_{\rm imp}+\gamma_{\rm em}T_{\rm em})/
(\gamma_{\rm imp}+\gamma_{\rm em})$ \cite{Millen2014}.

The local thermal-force scale in
Eq.~\eqref{eq:gas_thermal_force_scale} follows from the
free-molecular expression
$F_{\rm th}=-(32/15)R^2\kappa_{\rm tr}\partial_xT/\bar v_{\rm g}$
and the translational conductivity
$\kappa_{\rm tr}=(15/4)\eta_{\rm g}R_{\rm g}$
\cite{Talbot1980}. Combining these with
$\bar v_{\rm g}^2=8R_{\rm g}T/\pi$ and
Eq.~\eqref{eq:epstein_realization} gives the stated coefficient.
It is a force scale under the kinetic assumptions, not a replacement
for a solution of the driven particle equation.

The pressure limitation can also be expressed without choosing a
particular pressure. The same formulas imply
\begin{equation}
 \frac{q}{(k\ell_{\rm g})^2}
 =\frac{3\rho_p\kb T_0}
 {16\pi\delta_{\rm E}^2\eta_{\rm g}^2R}.
 \label{eq:gas_pressure_tradeoff}
\end{equation}
For the chosen $100\,\mathrm{nm}$ sphere this ratio is $0.00819$.
Thus decreasing pressure cannot make $q$ of order $0.1$ while retaining
$k\ell_{\rm g}\ll1$ in this example. Both $q\propto p_{\rm g}^{-2}$
and $(k\ell_{\rm g})^2\propto p_{\rm g}^{-2}$ grow together.
The $10\,\mathrm{Pa}$ row in the supplied data is deliberately marked
as outside the local-temperature regime; its formal current is not a
gas-realization prediction.

A hydrodynamic extension requires more than the equilibrium drag in
Eq.~\eqref{eq:hydro_drag}. One must specify the channel shape,
the thermal boundary conditions and sources, the temperature dependence
of the viscosity, the solvent velocity, and the particle boundary and
accommodation conditions. The random stress is locally weighted by
the temperature and dissipation. Eliminating these fluctuating fluid
degrees of freedom produces correlated particle forces; even for a
stationary inhomogeneous temperature field their spectrum samples the
temperature over the dissipating fluid volume \cite{Falasco2016}.
For the time-periodic field, a schematic reduced equation is
\begin{equation}
 m\dot v(t)=-\int_{-\infty}^{t}
 K[t,s;\mathbf x]\,\bigl[v(s)-u_f(s)\bigr]\,\dd s
 +\eta_H(t)+F_{\rm surf}(t),
 \qquad
 \langle\eta_H(t)\eta_H(s)\rangle=C[t,s;\mathbf x].
 \label{eq:nonstationary_memory_requirement}
\end{equation}
Here $\mathbf x$ denotes the relevant trajectory and spatial geometry,
and the equation is a statement of the additional objects to be
derived, not a closed phenomenological prescription.
In the uniform equilibrium limit the kernel becomes a convolution and
its covariance must reduce to Eq.~\eqref{eq:colored_fdt_check}.
Under traveling modulation, neither $K$ nor $C$ is fixed by the
instantaneous pair $(T,\gamma)$ in the present model. A choice of a
colored-noise covariance independent of the chosen memory kernel would
therefore define a different bath, and the current and entropy results
would need to be derived again.

Our heat and entropy rates concern one velocity component. A physical
channel may require transverse confinement and other thermal degrees
of freedom. Their contributions must be included when these rates are
compared with an experimental apparatus.

\bibliographystyle{apsrev4-2}
\bibliography{references}
\end{document}